\documentclass[10pt]{article}
\usepackage[T1]{fontenc}
\usepackage{amsmath,amssymb,amsthm}
\usepackage[margin=1in]{geometry}
\usepackage{booktabs,array}
\usepackage[hidelinks]{hyperref}
\usepackage[most]{tcolorbox}
\usepackage{comment}
\usepackage{tikz}
\usetikzlibrary{arrows.meta,positioning,calc,backgrounds,shapes.geometric}
\usepackage{empheq}
\usepackage{enumitem}
\setlist[enumerate]{
    itemsep=3pt plus 2pt minus 1pt,
    topsep=5pt plus 2pt minus 3pt,
    parsep=3pt plus 2pt minus 1pt,
    partopsep=1pt plus 1pt minus 1pt
}
\setlist[itemize]{
    itemsep=3pt plus 2pt minus 1pt,
    topsep=5pt plus 2pt minus 3pt,
    parsep=3pt plus 2pt minus 1pt,
    partopsep=1pt plus 1pt minus 1pt
}
\newtheorem{theorem}{Theorem}[section]
\newtheorem{lemma}[theorem]{Lemma}
\newtheorem{proposition}[theorem]{Proposition}

\theoremstyle{definition}
\newtheorem{definition}[theorem]{Definition}

\hypersetup{
  colorlinks=true,
  linkcolor=purple,    
  citecolor=purple,    
  urlcolor=purple  
}

\usepackage{booktabs}
\usepackage[table]{xcolor}

\newtheorem{claim}{Claim}
\newenvironment{claimproof}{%
  
  \begin{proof}[Proof of claim]%
}{
  \end{proof}
}

\DeclareMathOperator{\tw}{tw}
\DeclareMathOperator{\vc}{vc}
\DeclareMathOperator{\vi}{vi}
\DeclareMathOperator{\dist}{dist}
\DeclareMathOperator{\amod}{\alpha\text{-}mod}
\DeclareMathOperator{\alw}{\alpha\text{-}lw}

\DeclareMathOperator{\ta}{tree\text{-}\alpha}
\DeclareMathOperator{\torso}{torso}
\newcommand{\cc}{\mathcal C}

\newcommand{\problemdef}[3]{
	
    \begin{tcolorbox}[
        enhanced,
        title={\large \color{black}\textsc{#1}},
        colback=white,
        boxrule=0.3pt,
        attach boxed title to top left={xshift=1cm, yshift*=-2.5mm},
        boxed title style={size=small, frame hidden, colback=white}
    ]
    \textbf{Input:} \hspace*{2mm} #2 \\
    \textbf{Output:} \hspace*{2mm} #3
    \end{tcolorbox}

}

\newcommand{\paraproblemdef}[4]{
	
    \begin{tcolorbox}[
        enhanced,
        title={\large\color{black}\textsc{#1}},
        colback=white,
        boxrule=0.3pt,
        attach boxed title to top left={
            xshift=1cm,
            yshift*=-2.5mm
        },
        boxed title style={
            size=small,
            frame hidden,
            colback=white
        },
        overlay={
            \node[
                anchor=east,
                fill=white,
                inner xsep=3mm,
                inner ysep=1mm,
                font=\normalsize
            ] at ([xshift=-5mm]frame.north east)
            {\textbf{Parameter:} #2};
        }
    ]
        \textbf{Input:}\hspace*{2mm} #3\\
        \textbf{Output:}\hspace*{2mm} #4
    \end{tcolorbox}

}

\title{Small Independent Sets versus Small Separators:
       $\alpha$-leaf width}

\author{Malory Marin\\
    \small Univ. Grenoble Alpes, CNRS, Grenoble INP, LIG, 38000 Grenoble, France}
    
\date{\today}
\begin{document}
\maketitle

\begin{abstract}
We introduce $\alpha$-leaf width, a graph parameter combining bounded treewidth and bounded independence number. A graph has $\alpha$-leaf width at most $k$ if it admits a tree decomposition whose internal bags contain at most $k$ vertices and whose leaf bags induce subgraphs of independence number at most $k$. The parameter lies between treewidth and tree-independence number and generalizes, up to a constant factor, $\alpha$-modulator number.

Although $\alpha$-leaf width can be computed in XP time, we show that even approximating it within any constant factor is unlikely to be fixed-parameter tractable. Our main contribution is a general algorithmic framework that overcomes this obstacle by constructing a decomposition and solving the underlying problem simultaneously.
Using this framework, we obtain fixed-parameter tractable algorithms for \textsc{2-Subcoloring}, \textsc{Steiner Tree}, \textsc{Hamiltonian Path} and \textsc{Hamiltonian Cycle}, all of which are paraNP-hard when parameterized by tree-independence number. As a geometric application, we obtain a robust subexponential-time algorithm for \textsc{2-Subcoloring} on intersection graphs of similarly sized fat objects, resolving an open question of Marin and Watrigant.

We also establish that computing the $\alpha$-leaf width, the tree-independence number and the $\alpha$-modulator number are \(\Sigma_2^P\)-complete problems. The tree-independence number case answers an open question of Dallard, Fomin, Golovach, Korhonen and Milanič. 

Finally, we establish further algorithmic separations between these parameters through domination, covering, independent cutsets and reconfiguration problems.
\end{abstract}

\paragraph{Acknowledgments.} The author would like to thank all the people who participated in discussions on the subject. In particular, the author thanks Clara Marcille, Blair D.\ Sullivan and Rémi Watrigant for their contributions to the development of the XP algorithm for computing the $\alpha$-leaf width. In addition, the author would like to thank Julien Duron for his significant contributions to the NP-hardness reduction for the independent set reconfiguration problem studied at the end of this paper. 

\paragraph{Funding.}
The author was partially supported by the French National
Research Agency (ANR) under the project SPAWN
(ANR-25-CE48-1750).

\newpage
\tableofcontents
\newpage

\section{Introduction}

\subsection{Width parameters of graphs}
Tree decompositions are a fundamental tool for designing graph algorithms by organizing the vertices of a graph into bags indexed by a tree.
More formally, a \emph{tree decomposition} of a graph $G$ is a pair $(T,\{X_t\}_{t\in V(T)})$ where $T$ is a tree such that (i) for each edge $uv\in E(G)$, there is at least one bag $X_t$ containing both $u$ and $v$ and (ii) for each $v\in V(G)$, the set of nodes $\{t\mid v\in X_t\}$ forms a non-empty subtree of $T$.
The \emph{treewidth} of a graph $G$, denoted by $\tw(G)$, is the minimum, over all tree decompositions of $G$, of the maximum bag cardinality minus one.
Developed by Robertson and Seymour as part of their Graph Minors project~\cite{RobertsonSeymour1986}, treewidth provides a structural explanation for the tractability of many graph problems.
Indeed, numerous classical problems are \emph{fixed-parameter tractable} (FPT) parameterized by treewidth: on an $n$-vertex graph of treewidth at most $k$, they admit algorithms running in time $f(k)n^{O(1)}$ for some computable function $f$~\cite{Cygan}.
These algorithms also have consequences beyond classes of bounded treewidth. Planar graphs are a celebrated example, they have treewidth $O(\sqrt{n})$ by the planar separator theorem of Lipton and Tarjan~\cite{LiptonTarjan1979}, so algorithms with a single-exponential dependence on treewidth yield subexponential algorithms on planar graphs.

However, bounded treewidth imposes a strong sparsity restriction, making treewidth unsuitable for capturing tractability on classes containing arbitrarily large cliques.
Yet large cliques do not necessarily make a problem difficult: \textsc{Maximum Independent Set} is polynomial-time solvable on chordal graphs, despite their potentially large cliques.
This motivates decomposition measures that accommodate dense regions.

One such measure is the \emph{tree-independence number}, denoted by $\ta(G)$ and studied systematically by Dallard, Milani\v{c}, and \v{S}torgel~\cite{Dallard}.
Writing $\alpha(G)$ for the independence number of $G$, the parameter $\ta(G)$ is the minimum, over all tree decompositions $(T,\{X_t\}_{t\in V(T)})$ of $G$, of $\max_{t\in V(T)}\alpha(G[X_t])$.
Thus, bags may be arbitrarily large, provided that their independence numbers remain small and chordal graphs are precisely those with tree-independence number one.
Given a decomposition whose bags have independence number at most $k$, \textsc{Maximum Weight Independent Set} and several related packing problems can be solved in time $n^{O(k)}$~\cite{Dallard}.
Problems with such running times form the class XP, meaning that they are polynomial for every fixed value of the parameter.

Allowing large bags nevertheless comes at a cost, and several classical problems that are FPT parameterized by treewidth remain NP-hard even on graphs of tree-independence number one. Therefore, a bound on the independence number of each bag does not retain all the algorithmic advantages of bounded treewidth. This raises the following question:
\begin{tcolorbox}[
    colback=purple!6,
    colframe=purple!65!black,
    boxrule=0.8pt,
    arc=2mm,
    left=3mm,
    right=3mm,
    top=2mm,
    bottom=2mm
]
Can a decomposition accommodate large dense regions while retaining sufficiently small interfaces to support FPT/XP algorithms?
\end{tcolorbox}

A first step in this direction was taken by Marin and Watrigant~\cite{MW}, who introduced the \emph{$\alpha$-modulator number}, denoted by $\amod(G)$.
This is the smallest integer $k$ for which there exists a set $S\subseteq V(G)$ with $|S|\leq k$ such that every connected component $C$ of $G-S$ satisfies $\alpha(G[C])\leq k$.
The parameter combines a cardinality bound on a separator with an independence-number bound on the remaining components.
Marin and Watrigant exploited this structure to obtain algorithms for problems including \textsc{2-Subcoloring} and \textsc{Two Sets Cut-Uncut}.
In particular, they proved that \textsc{2-Subcoloring} is FPT parameterized by $\amod(G)$ when a corresponding modulator is supplied.

\paragraph{\texorpdfstring{$\alpha$-leaf width}{alpha-leaf width}.} We extend this mixed approach to tree decompositions.
The guiding idea is to distinguish solving a problem within a region from combining solutions across regions.
We allow regions of bounded independence number to be arbitrarily large, while requiring the interfaces through which they interact to remain small.
This leads to our new parameter, the \emph{$\alpha$-leaf width}, denoted by $\alw(G)$. A graph $G$ satisfies $\alw(G)\leq k$ if it admits a tree decomposition in which every internal bag has cardinality at most $k$, while every leaf bag induces a subgraph of independence number at most $k$.
Leaves and internal nodes are determined by their degrees in the underlying unrooted tree, which we require to contain at least one internal node.
In particular, each large leaf bag is attached to the rest of the decomposition through a small internal bag. 

\begin{definition}[$\alpha$-leaf width]\label{def:width}
For a tree $T$, let $L(T)=\{t\in V(T):\deg_T(t)\leq1\}$ and $I(T)=V(T)\setminus L(T)$. The \emph{$\alpha$-leaf width} of a tree decomposition $\mathcal T$ is
$$
\alw(\mathcal T)=\max\left\{
\max_{t\in L(T)}\alpha(G[X_t]),\quad
\max_{t\in I(T)}|X_t|\right\}.
$$
The \emph{$\alpha$-leaf width} of a graph $G$ is the minimum $\alpha$-leaf width of a tree decomposition of $G$ whose tree has at least one internal node.
\end{definition}

For every nonempty graph $G$, this parameter satisfies
$$
    \ta(G)\leq\alw(G)\leq
    \min\{\tw(G)+1,\alpha(G)\},
    \qquad
    \alw(G)\leq 2\amod(G).
$$
The last inequality follows by turning an $\alpha$-modulator into the central bag of a star-shaped tree decomposition.
Thus, $\alpha$-leaf width combines features of treewidth, independence number, and $\alpha$-modulator number, while remaining more restrictive than tree-independence number.
Our objective is to determine the algorithmic consequences of these relationships and the limits of the resulting tractability.

\paragraph{Context and geometric motivation.}
Replacing cardinality bounds by independence-number bounds is part of a broader approach to graph parameters.
Be\v{s}ter \v{S}torgel, Dallard, Lozin, Milani\v{c}, and Zamaraev~\cite{BesterStorgelEtAl2025} studied such $\alpha$-variants in their framework of awesome and awful parameters.
Our parameter does not fit into these classical $\alpha$-variants: we combine the two types of bounds (cardinality and independence number) within a single decomposition.

Geometric intersection graphs provide a natural motivation for these measures.
They may contain arbitrarily large cliques while still admitting useful separators and decompositions.
Galby, Munaro, and Yang~\cite{GalbyMunaroYang2023} exploit bounded tree-independence number in a framework for polynomial-time approximation schemes, extending Baker-type techniques to several classes of dense geometric intersection graphs.
For exact algorithms, the framework of de Berg et al.~\cite{deBergEtAl2020} yields running times of $2^{O(n^{1-1/d})}$ for several classical problems on intersection graphs of similarly sized fat objects in $\mathbb{R}^d$, for fixed dimension and geometric constants.
Their decompositions also imply a tree-independence-number bound of $O(n^{1-1/d})$.
Marin and Watrigant~\cite{MW} established a bound of $O(n^{1-1/(d+1)})$ on the $\alpha$-modulator number of these graphs, leading to subexponential algorithms for further problems.
These connections make algorithms parameterized by $\alpha$-modulator number and $\alpha$-leaf width relevant even when the parameters are not bounded by a constant.

\subsection{Results}

In this paper, we study the complexity of computing $\alpha$-leaf width and $\alpha$-modulator number, and establish a parameterized complexity landscape for problems parameterized by these measures.
Our results identify $\alpha$-leaf width as a natural intermediate parameter between treewidth and tree-independence number, retaining FPT and XP complexities for several problems that are NP-hard on graphs of bounded tree-independence number.
We give complexity results for computing the parameters (both upper and lower bounds), as well as complexity results for problems with
respect to parameters (also upper and lower bounds).

Most of the problems studied in this paper are classical and are recalled in their respective sections. Nevertheless, for a comprehensive list of all problems mentioned in this paper, we refer the reader to Appendix~\ref{app:problems}. In addition, we describe our use of AI in Appendix~\ref{app:AI}.

\paragraph{Definitions, structural properties, and torsos.}
In Section~\ref{sec:structure}, we establish the basic structural properties of the parameters.
In particular, we give torso-based characterizations of $\alpha$-modulator number and $\alpha$-leaf width, up to linear factors.
We also prove that $\alpha$-leaf width is nonincreasing under taking induced minors.

\paragraph{The complexity of computing the parameters.}
In Section~\ref{sec:Complexity}, we investigate the recognition problems underlying these parameters.
Theorem~\ref{thm:XP-recognition} gives an algorithm that, on an $n$-vertex graph $G$ and an integer $k$ as input, decides whether $\alw(G)\leq k$ in time $n^{O(k)}$ and outputs a corresponding tree decomposition whenever one exists.
However, we prove that this decision problem is coW[1]-hard parameterized by $k$, ruling out an FPT algorithm unless $\mathrm{FPT}=\mathrm{coW[1]}$.
Thus, deciding if the $\alpha$-leaf width is at most $k$ is polynomial-time solvable for every fixed $k$, unlike recognition of bounded tree-independence number, which is NP-complete already for $k=4$~\cite{dallard2025computing}.

When the threshold $k$ is part of the input, we establish $\Sigma_2^P$-completeness for deciding whether $\amod(G)\leq k$ and whether $\alw(G)\leq k$.
We also prove that deciding whether $\ta(G)\leq k$ is $\Sigma_2^P$-complete.
This resolves the question of Dallard, Fomin, Golovach, Korhonen, and Milani\v{c}~\cite{dallard2025computing} concerning the location of tree-independence-number recognition in the polynomial hierarchy. The complexity results are summarized in Theorem~\ref{thm:intro-recognition}.

\begin{theorem}[Computing the parameters]\label{thm:intro-recognition}
The following statements hold:
\begin{enumerate}
    \item
    Given an $n$-vertex graph $G$ and an integer $k\geq 1$, one can decide whether $\alw(G)\leq k$ in time $n^{O(k)}$ and, if so, construct a corresponding tree decomposition.

    \item
    Deciding whether $\alw(G)\leq k$ is coW[1]-hard parameterized by $k$.

    \item
    For each $\rho\in\{\amod,\alw,\ta\}$, deciding whether $\rho(G)\leq k$ is $\Sigma_2^P$-complete when $k$ is part of the input.
\end{enumerate}
\end{theorem}

\paragraph{XP algorithms.} In Section~\ref{sec:domination}, we exhibit problems which separate the $\alpha$-modulator number, the $\alpha$-leaf width and the tree independence number through the lens of XP algorithms.  

We prove that \textsc{Minimum $r$-Dominating Set} can be solved in time $n^{O(\alw(G))}$, even when $r$ is part of the input.
An FPT algorithm is unlikely: already for $r=1$, we prove W[2]-hardness parameterized by the independence number, and hence also by $\alpha$-leaf width.
Moreover, since \textsc{Minimum Dominating Set} is NP-complete on chordal graphs, the XP result cannot extend to tree-independence number unless $\mathrm{P}=\mathrm{NP}$.
Allowing nonuniform radii changes the situation.
We prove that \textsc{Non-Uniform $k$-Center} can be solved in time $n^{O(\amod(G))}$, while it is W[2]-hard parameterized by $\amod(G)$.
In contrast, the problem is NP-hard even on trees, since it generalizes the decision version of \textsc{Graph Burning}~\cite{BessyBJRR2017}.
As trees have bounded $\alpha$-leaf width, this separates $\alpha$-modulator number from $\alpha$-leaf width.
The results are summarized in Theorem~\ref{thm:intro-covering}.

\begin{theorem}[Domination and covering]\label{thm:intro-covering}
The following statements hold:
\begin{enumerate}
    \item
    \textsc{Minimum $r$-Dominating Set} can be solved in time
    $n^{O(\alw(G))}$, even when $r$ is part of the input.
    Already for $r=1$, the problem is W[2]-hard parameterized by $\alpha(G)$.

    \item
    \textsc{Non-Uniform $k$-Center} can be solved in time
    $n^{O(\amod(G))}$.
    The problem is W[2]-hard parameterized by $\amod(G)$ and is NP-hard even on trees.
\end{enumerate}
\end{theorem}

\paragraph{A decompose-and-solve framework to obtain FPT algorithms.}
Our main algorithmic contribution is a framework that solves problems without first computing a decomposition of bounded $\alpha$-leaf width.
Instead, it constructs a decomposition and computes the required dynamic programming tables simultaneously.
This distinction is essential since $\alpha$-leaf width can be computed only in XP time, and not in FPT time unless FPT=W[1]. 

The framework relies on a structural dichotomy.
Given a current region and a small boundary, either the boundary admits a small balanced separator, or a substantial part of it can be absorbed into a region of bounded independence number with a small attachment set.
In the first case, we recurse on smaller regions and combine their tables.
In the second case, a suitable local algorithm computes the table for the extracted region, which becomes a leaf of the decomposition.
This gives a recursive procedure $\texttt{DecomposeAndSolve}(W,S)$, where $S\subset W\subseteq V(G)$ is the boundary of the current region.
The procedure extends the balanced-separator approach underlying classical treewidth algorithms~\cite{RobertsonSeymour1986,Cygan} with the possibility of solving a large leaf region directly.

The local algorithms used by the framework have a win-win guarantee: they either compute a complete, correct boundary table or certify that the independence number exceeds a prescribed threshold.
Such guarantees are closely related to the algorithms developed by Fomin et al.~\cite{FGSS} for problems parameterized by independence number.
For a trial value $k$, our procedure either solves the problem within the prescribed parameterized running time or correctly concludes that $\alw(G)>k$.
It therefore yields an FPT algorithm without requiring a decomposition as part of the input.

We apply the framework in Section~\ref{sec:FPT} to obtain FPT algorithms parameterized by $\alpha$-leaf width for \textsc{2-Subcoloring} and \textsc{Steiner Tree}.
We also obtain an FPT algorithm for \textsc{Maximum List TM-Embedding} parameterized jointly by $\alpha$-leaf width and the size of the pattern graph.
The latter result includes FPT algorithms parameterized by $\alpha$-leaf width for \textsc{Hamiltonian Path} and \textsc{Hamiltonian Cycle}, as well as an FPT algorithm for \textsc{Path Cover} when the requested number of paths is included in the parameter. These problems remain NP-hard on graphs of bounded tree-independence number.
 
Beyond the problems that are FPT in $\alw$ but paraNP-hard in $\ta$, we consider \textsc{Stable Vertex $(s,t)$-Cutset} in Section~\ref{sec:StableVertexCutset}.
We prove that this problem is FPT parameterized by $\alpha$-leaf width and W[1]-hard parameterized by tree-independence number, for which an XP algorithm is already known. The different algorithms are summarized in Theorem~\ref{thm:intro-FPT}.

\begin{theorem}[FPT algorithms]\label{thm:intro-FPT}
Let $G$ be an $n$-vertex graph and let $a=\alw(G)$.
The following statements hold:
\begin{enumerate}
    \item
    \textsc{2-Subcoloring} can be solved in time
    $2^{O(a)}n^{O(1)}$.

    \item
    \textsc{Steiner Tree} can be solved in time
    $2^{O(a\log(a+2))}n^{O(1)}$.

    \item
    \textsc{Maximum List TM-Embedding}, with pattern graph $F$, can be solved in time
    $f(a+h)n^{O(1)}$, where
    $h=|V(F)|+|E(F)|$ and $f$ is a computable function.
    In particular, \textsc{Hamiltonian Path} and
    \textsc{Hamiltonian Cycle} are FPT parameterized by $a$.

    \item
    \textsc{Stable Vertex $(s,t)$-Cutset} can be solved in time
    $2^{O(a)}n^{O(1)}$.
\end{enumerate}
None of these algorithms requires a tree decomposition as part of the input.
\end{theorem}

Our \textsc{2-Subcoloring} algorithm also yields a \emph{robust} geometric algorithm.
For fixed dimension $d\geq 2$, its running time on intersection graphs of similarly sized fat objects in $\mathbb{R}^d$ is $2^{O(n^{1-1/(d+1)})}$.
The algorithm takes only the graph as input.
This addresses the question raised by Marin and Watrigant~\cite{MW} about removing the need for a geometric representation.

\paragraph{A separation through reconfiguration.}
Finally, Appendix~\ref{sec:Reconfig} shows that the algorithmic advantages of bounded independence number do not always extend to bounded $\alpha$-modulator number.
We consider \textsc{Shortest-ISReconf-TJ}, which asks whether two independent sets can be transformed into one another by at most $\ell$ token jumps, where $\ell$ is encoded in unary.
We prove that the problem is NP-complete even on graphs of $\alpha$-modulator number at most four, and hence paraNP-complete parameterized by $\alpha$-modulator number.

In contrast, the problem is XP parameterized by the independence number.
Indeed, its reconfiguration graph has at most $n^{O(\alpha(G))}$ vertices, and a shortest reconfiguration sequence can be found by an explicit shortest-path computation.
The problem is also FPT parameterized by the vertex cover number~\cite{GimaIKO2024}.

\section{Technical overview}
In this section, we present the main technical ideas underlying our results. We first explain how the structure of $\alpha$-leaf decompositions leads to an XP recognition algorithm, and why computing such decompositions in FPT time is unlikely. We then show how to circumvent this difficulty through a framework that simultaneously constructs a decomposition and solves the problem under consideration. We illustrate how algorithms parameterized by the independence number can be adapted to fit this framework, thereby extending their tractability to $\alpha$-leaf width. Finally, we outline the reductions establishing the $\Sigma_2^P$-completeness of the recognition problems and discuss the main ideas behind our further algorithmic separations.

\subsection{Computing and exploiting $\alpha$-leaf width}

The first step towards exploiting a graph decomposition is usually to compute it. For $\alpha$-leaf width, the cardinality bound on internal bags allows us to adapt the classical dynamic programming algorithm for computing treewidth of Arnborg~\emph{et~al.}~\cite{arnborg1987complexity}. The main difference is that we may terminate the decomposition of a region as soon as its independence number is sufficiently small.

More precisely, given a threshold $k$, we consider states $(S,C)$, where $C$ is a connected component of $G-S$ and $S=N_G(C)$ has cardinality at most $k$. The objective is to determine whether $G[S\cup C]$ admits an $\alpha$-leaf decomposition of width at most $k$ with an internal bag containing $S$. There are two possibilities. If $\alpha(G[S\cup C])\leq k$, the whole region can be placed in a single leaf bag attached to a bag containing $S$. Otherwise, we show that any such decomposition must contain an internal bag containing $S$ and at least one vertex $v\in C$. We can therefore try every such vertex $v$ and recursively solve the subproblems associated with the connected components of $G[C\setminus\{v\}]$ and their respective neighborhoods. Since there are $n^{O(k)}$ possible states and each transition can be evaluated in time $n^{O(k)}$, we obtain an XP algorithm that computes an optimal $\alpha$-leaf decomposition.

However, unlike treewidth, $\alpha$-leaf width cannot be computed or even approximated within a constant factor in FPT time unless $\mathrm{FPT}=\mathrm{W[1]}$. This follows from a simple observation: writing $G+G$ for the complete join of two disjoint copies of a graph $G$, every tree decomposition of $G+G$ contains a bag containing one entire copy of $G$. Consequently, $\alw(G+G)=\alpha(G)$.
The parameterized inapproximability of the independence number thus transfers directly to $\alpha$-leaf width.

This constitutes a major obstacle to designing FPT algorithms parameterized by $\alpha$-leaf width: the classical approach of first computing a decomposition and then performing dynamic programming on it is unlikely to yield the desired running time. Instead, we investigate how to exploit the existence of a decomposition of bounded $\alpha$-leaf width without explicitly computing one of bounded width.

\subsection{The decompose-and-solve framework}
\label{subsec:overview-decompose-and-solve}

When an $\alpha$-leaf decomposition is supplied, a natural approach to designing FPT algorithms is to combine algorithms parameterized by treewidth with algorithms parameterized by the independence number. More precisely, the latter can be adapted to compute dynamic programming tables at the leaves, while standard dynamic programming handles the internal bags. As discussed above, however, computing such a decomposition in FPT time is unlikely. To circumvent this difficulty, we propose a framework in which the decomposition is constructed and the dynamic programming tables are computed simultaneously.

\paragraph{A structural dichotomy.}
Our approach builds on the recursive treewidth approximation algorithm originating in the work of Robertson and Seymour \cite{RobertsonSeymour1986} and presented in \cite{Cygan}. A central ingredient of this algorithm is that, in a graph of bounded treewidth, any set of vertices admits a small balanced separator. For graphs of bounded $\alpha$-leaf width, such a separator need not exist, since a large proportion of these vertices may belong to a single leaf bag of arbitrarily large cardinality.
Nevertheless, we establish the following alternative (Lemma~\ref{lemma:SmallSepVersusLeaf}).
Given a graph $H$ such that $\alw(H)\leq k$ and a nonempty set $S\subseteq V(H)$, at least one of the following holds:
\begin{enumerate}
    \item There exists a set $Z\subseteq V(H)$ of size at most $k$
    such that every connected component of $H-Z$ contains at most
    $|S|/2$ vertices of $S$.
    
    \item There exists a separation $(A,B)$ of $H$ such that
    $$
        |A\cap B|\leq k,\qquad
        \alpha(H[A])\leq k,\qquad
        |S\cap(B\setminus A)|\leq |S|/2,
    $$
    and $H[A\setminus B]$ is connected.
\end{enumerate}

This dichotomy follows from a weighted centroid argument on an $\alpha$-leaf decomposition of $H$: depending on whether the selected node is internal or a leaf, we obtain the first or the second outcome.

A separator satisfying the first outcome can be found, whenever one exists, in time $2^{O(k+|S|)}n^{O(1)}$ by guessing a partition of $S$ and solving instances of \textsc{Node Multiway Cut}. Finding a separation satisfying the second outcome is more challenging, since even checking whether a candidate region has independence number at most $k$ is unlikely to be possible in FPT time.

\paragraph{Table-or-obstruction oracles.}
The key observation is that we do not actually need to certify that a leaf bag has bounded independence number, provided that we can compute its dynamic programming table efficiently. For a graph problem $\Pi$, we therefore require an algorithm $\mathcal{A}_{\Pi}$ that, given a graph $J$, a boundary $T\subseteq V(J)$, and an integer $a$, either computes the complete, correct dynamic programming table for $J$ on $T$, or correctly certifies that $\alpha(J)>a$. We require this algorithm to run in time $f(a,|T|)|V(J)|^{O(1)}$ for some computable function $f$.

Importantly, the algorithm is allowed to compute the table even when $\alpha(J)>a$. Thus, such an oracle does not solve the recognition problem for bounded independence number.
In the following subsection, we explain how algorithms parameterized by the independence number can be adapted to obtain oracles of this form.

\paragraph{Finding a solvable leaf region.}
Suppose that no separator of size at most $k$ balances $S$. Assuming that $\alw(H)\leq k$, the second outcome of our structural dichotomy guarantees the existence of a separation $(A,B)$ with the properties described above. Write $C=A\setminus B$ and $Z=A\cap B$. Since $Z$ is not a balanced separator and every connected component of $H-Z$ other than $C$ contains at most $|S|/2$ vertices of $S$, we have $|C\cap S|>|S|/2$. Our objective is to locate a region with similar separation properties for which the oracle successfully computes the table.

To this end, we use the random separation technique of Cai, Chan, and Chan \cite{CaiCC2006}.
Since $H[C]$ is connected and has independence number at most $k$, it admits a connected dominating set $D$ of size at most $2k-1$. Consider a uniformly random red-blue coloring of $V(H)$. With probability $2^{-O(k+|S|)}$, all vertices of $D\cup(C\cap S)$ are red, while all vertices of $Z$ are blue.
For such a coloring, the red connected component $K$ containing $D$ is contained in $C$ and contains every vertex of $C\cap S$.
In particular, $K$ is the unique red connected component containing more than half of the vertices of $S$, and can therefore be identified in polynomial time.
Moreover, since $D$ dominates $C$, we have
$$
    C\subseteq N_H[K]\subseteq C\cup Z.
$$
In particular, $\alpha(H[N_H[K]])\leq k$.
Set $U=N_H[K]$. Using a minimum vertex cut computation, we seek a set $Z'\subseteq V(H)\setminus K$ of size at most $k$ such that no vertex outside $U$ is reachable from $K$ in $H-Z'$. Such a set necessarily exists for the coloring described above, since $Z$ is a feasible candidate.
Let $R$ be the set of vertices reachable from $K$ in $H-Z'$, and define $A'=R\cup Z'$ and $B'=V(H)\setminus R$.
Since $R\subseteq U$, we have
$$
    \alpha(H[A'])
    \leq \alpha(H[U])+|Z'|
    \leq 2k.
$$
Furthermore, since $K\subseteq R$, the separation $(A',B')$ satisfies $|A'\cap B'|\leq k$ and $|S\cap(B'\setminus A')|<|S|/2$.
Consequently, when called on $H[A']$ with threshold $2k$ and boundary $T=(S\cap A')\cup Z'$, the oracle necessarily computes the required table.

The crucial point is that we can perform these operations for any coloring, without knowing whether it satisfies the prescribed color constraints. If the oracle returns a table, we have obtained a region that can be solved directly. Otherwise, we discard the candidate and continue our search.
Since the success of the procedure only requires prescribing the colors of $O(k+|S|)$ vertices, we can derandomize it using universal sets \cite{NaorSS1995}.
This yields an algorithm running in time
$$
    2^{O(k+|S|)}f(2k,|S|+k)n^{O(1)}
$$
that either finds a suitable separation together with its complete dynamic programming table, or correctly concludes that $\alw(H)>k$ (Lemma~\ref{lemma:leafseparationfpt}).

\begin{figure}[p]
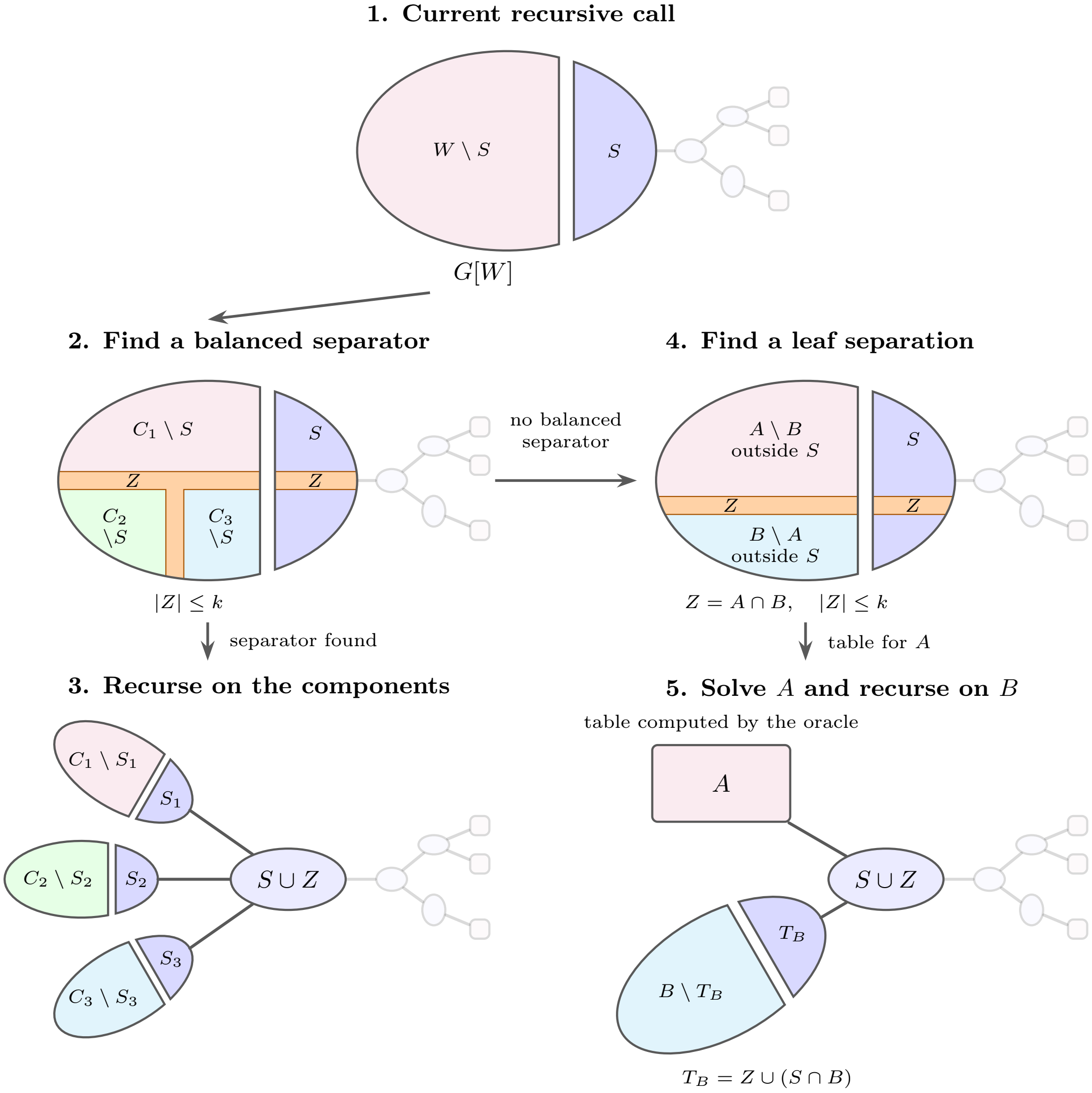

    \centering
    \include{Figures/DecomposeAndSolve}
    \caption{Illustration of the recursive step of the \texttt{DecomposeAndSolve} procedure.
    Lemma~\ref{lemma:SmallSepVersusLeaf} ensures that, whenever $\alw(G)\leq k$, there exists either a small balanced separator $Z$ or a separation $(A,B)$ with a small separator $A\cap B$ and bounded independence number on the $A$-side.
    Lemma~\ref{lemma:separatorfpt} and Lemma~\ref{lemma:leafseparationfpt} provide algorithms for handling these two cases.
    In the first case, the procedure recurses on the regions associated with the components.
    In the second case, it computes the table for $A$ using the oracle and recurses on $B$.
    Orange regions represent the separator $Z$, blue regions represent the boundaries, and faded bags represent the previously constructed part of the decomposition.}
    \label{fig:DecomposeAndSolve}
\end{figure}

\paragraph{Putting everything together.}
We design a recursive procedure \texttt{DecomposeAndSolve}($W$,$S$) for a trial value $k$, where $S\subseteq W\subseteq V(G)$, maintaining $|S|\leq 3k$ and $N_G(W\setminus S)\subseteq S$. The procedure either computes the complete table for $G[W]$ on boundary $S$, or correctly concludes that $\alw(G)>k$.
The different steps of the procedure are illustrated in Figure~\ref{fig:DecomposeAndSolve}.

Small regions are solved directly. Otherwise, we enlarge the boundary until it contains $3k$ vertices and search for a balanced separator of size at most $k$. If such a separator is found, we recursively process the resulting regions and combine their tables.
If no such separator exists, we apply the procedure described above to extract a region together with its table, and recursively process the remaining region.
In both cases, the boundaries of the resulting recursive calls have size strictly smaller than $3k$, and the tables can be combined on bags of size at most $4k$.
Finally, we forget the auxiliary boundary vertices to obtain the table on the original boundary.

By trying successive values of $k$, starting from $1$, we obtain an algorithm that necessarily succeeds by $k=\alw(G)$.
Provided that the boundary tables have size bounded by a function of the boundary size, and that the dynamic programming transitions and the table-or-obstruction oracle have the required parameterized running times, this approach yields an FPT algorithm parameterized by $\alpha$-leaf width.

Note that the decomposition constructed by the procedure does not necessarily have bounded $\alpha$-leaf width: some leaf bags may have large independence number. However, all internal bags have bounded cardinality, and the tables associated with the leaf bags have already been computed. This is precisely what allows us to exploit the algorithmic advantages of bounded $\alpha$-leaf width without solving its recognition problem.

\paragraph{Applications.}
We illustrate the versatility of our framework through three applications, each involving a different approach to the construction of a table-or-obstruction oracle. For \textsc{2-Subcoloring}, we adapt the branching algorithm of Kanj et al.~\cite{Kanj} to accommodate boundary conditions and return an independent set whenever too many monochromatic clusters are created.
For \textsc{Steiner Tree}, we relax the connectivity requirements of the classical dynamic programming states, allowing us to compute the table entries by solving \textsc{Steiner Forest} instances with a bounded number of terminals.
Finally, for \textsc{Maximum List TM-Embedding}, we encode partial solutions as bounded-size pattern graphs and exploit singleton lists to prescribe the images of boundary vertices, allowing us to directly apply the algorithm of Fomin et al.~\cite{FGSS}.
In particular, the latter application yields FPT algorithms for \textsc{Hamiltonian Path} and \textsc{Hamiltonian Cycle} parameterized by $\alpha$-leaf width.

\subsection{Recognition in the polynomial hierarchy}

We now turn to the classical complexity of computing the $\alpha$-modulator number, the $\alpha$-leaf width and the tree independence number. For each of them, membership in $\Sigma_2^P$ follows from the same principle: we existentially guess a structural witness of polynomial size (a modulator or a tree decomposition)
and use an NP oracle to verify that the relevant induced subgraphs contain no independent set of size $k+1$.

For hardness, our starting point is the $\Sigma_2^P$-complete problem \textsc{Clique-Free Vertex Deletion}~\cite{GrueneWulf2026}.
By taking the complement of the input graph, we obtain an equivalent problem, which we call \textsc{Stable-Free Exact Vertex Deletion}: given a graph $G$ and two integers $s$ and $r$, determine whether there exists a set $S\subseteq V(G)$ such that $|S|=s$ and $\alpha(G[S])\leq r$.
The main difficulty is to encode the choice of such a set into a tree decomposition. We illustrate our approach through the recognition problem for tree-independence number.

\paragraph{Encoding vertex selection into a tree decomposition.}
Let $(G,s,r)$ be an instance of \textsc{Stable-Free Exact Vertex Deletion}, and let
$\ell=|V(G)|-s$ and $K=\ell+r$.
We construct a graph $H$ by adding to $G$ a private neighbor $p_v$ for each vertex $v\in V(G)$, an independent set $I$ of size $K+1$ complete to $V(G)$, and an independent set $Y$ of size $\ell$ complete to the set
$R=\{p_v\mid v\in V(G)\}$.
We show that $\ta(H)\leq K$ if and only if the original instance is positive.

The key observation is that if two disjoint vertex sets are complete to each other, then every tree decomposition contains a bag containing one of these sets in its entirety.
Consequently, in any tree decomposition of $H$ of independence number at most $K$, some bag contains $V(G)$.
Similarly, assuming $r<s$, some bag must contain $Y$, since $R$ is an independent set of size greater than $K$.

By combining the Helly property of subtrees of a tree with the connectedness axiom of tree decompositions, we show that there exists a bag $X$ containing $Y$ and at least one vertex of each pair $\{v,p_v\}$, for every $v\in V(G)$.
Let $S_0=X\cap V(G)$.
Since $Y$ is an independent set anticomplete to $S_0$, and since the vertices $p_v$ for $v\notin S_0$ also form an independent set anticomplete to $S_0$, we obtain
$$
    \alpha(H[X])\geq \alpha(G[S_0])+ \max\{\ell,|V(G)|-|S_0|\}.
$$
Using $\alpha(H[X])\leq K$, we deduce that
$$
    \alpha(G[S_0])\leq \min\{r,r-s+|S_0|\}.
$$
This inequality allows us to obtain a set of exactly $s$ vertices and independence number at most $r$ by either shrinking or extending $S_0$.
Conversely, any such set directly yields a tree decomposition of $H$ of independence number at most $K$.

For $\alpha$-leaf width, we use a similar construction based on private neighbors, but replace the independent set $I$ by a large clique, thereby forcing a particular bag to be a leaf. The cardinality constraint on its neighboring internal
bag then controls the number of selected vertices. For the $\alpha$-modulator number, a more direct reduction from \textsc{Clique-Free Vertex Deletion} suffices.

\subsection{Further algorithmic separations}

Beyond the FPT algorithms obtained through our framework, we investigate the extent to which the algorithmic advantages of bounded independence number are preserved by the $\alpha$-modulator number and $\alpha$-leaf width.

\smallskip 

For \textsc{Minimum $r$-Dominating Set}, the main observation is that any minimum solution $D$ satisfies
$$
    |D\cap L|\leq \alpha(G[L])+|B|
$$
for every region $L$ separated from the rest of the graph by a boundary $B\subseteq L$.
Indeed, selecting all vertices of $B$ together with a maximal independent set of $G[L\setminus B]$ is sufficient to replace the vertices of $D\cap L$ without losing coverage.
This observation allows us to compute the dynamic programming tables at the leaves of an $\alpha$-leaf decomposition by enumeration, while using classical distance-labeling techniques on the internal bags.

\smallskip 

For \textsc{Non-Uniform $k$-Center}, an additional difficulty arises from the need to distribute balls of different radii among the regions of the graph.
We show that, given an $\alpha$-modulator $S$, it suffices to guess, for each vertex of $S$, the ball that maximizes its remaining coverage radius from that vertex.
Once these balls have been selected, the remaining coverage requirements can be handled independently inside the components of $G-S$.
Furthermore, the bounded independence number of these components implies that only a bounded number of distinct radii need to be considered.
We can therefore allocate the remaining balls among the components by dynamic programming over resource vectors.

\section{Definitions and structural relationships}
\label{sec:structure}
All graphs are finite, simple, and undirected. We write $\cc(H)$ for the collection of vertex sets of the connected components of a graph $H$. For $U\subseteq V(G)$, the external neighborhood $N_G(U)$ consists of the vertices in $V(G)\setminus U$ having a neighbor in $U$. We put $\alpha(\emptyset)=0$ and $\tw(\emptyset)=-1$, and interpret a maximum over an empty collection of nonnegative quantities as zero.

A \emph{tree decomposition} of $G$ is a pair $\mathcal T=(T,(X_t)_{t\in V(T)})$, where $T$ is a nonempty tree and each $X_t\subseteq V(G)$ is a \emph{bag}, such that every vertex belongs to a bag, every edge has both endpoints in a common bag, and the nodes whose bags contain any fixed vertex induce a connected subtree. Empty bags are allowed. The treewidth $\tw(G)$ is the minimum of $\max_t|X_t|-1$ over all tree decompositions. The tree-independence number $\ta(G)$ is the minimum of $\max_t\alpha(G[X_t])$ over the same collection.

\subsection{The two parameters}
The definition of the $\alpha$-leaf width is given in Definition~\ref{def:width}. We require the decomposition tree to contain at least one internal node, and determine leaves by their degrees in the underlying unrooted tree. This requirement ensures that every tree edge has an internal endpoint, so the intersection of its endpoint bags has cardinality at most the $\alpha$-leaf width. Without this requirement, two adjacent leaf bags could have an arbitrarily large intersection, introducing an exceptional case in both normalization and recognition. The restriction changes the parameter by at most a factor of two: a decomposition with at most two bags and width $k$ satisfies $\alpha(G)\leq 2k$, and can be replaced by a leaf bag $V(G)$ attached to an empty internal bag with an additional empty leaf. Choosing a root for an algorithm does not change the width. Empty bags are allowed. We recall the definition of the $\alpha$-modulator number. 

\begin{definition}[$\alpha$-modulator number]
The \emph{$\alpha$-modulator number}, introduced by Marin and Watrigant~\cite{MW}, is
$$
\amod(G)=\min_{S\subseteq V(G)}\max\left(\{|S|\}\cup
\{\alpha(G[C]):C\in\cc(G-S)\}\right).
$$
A set $S$ witnesses a bound $k$ if $|S|\leq k$ and $\alpha(G[C])\leq k$ for every $C\in\cc(G-S)$.
\end{definition}

\begin{proposition}\label{prop:bounds}
For every graph $G$,
\begin{align}
\ta(G)&\leq\alw(G)\leq\min\{\alpha(G),\tw(G)+1,2\amod(G)\},\label{eq:leaf-bounds}\\
\amod(G)&\leq\min\{\alpha(G),\max\{1,\vc(G)\},\vi(G)\}.\label{eq:mod-bounds}
\end{align}
Here $\vc(G)$ is the vertex cover number and
$$
\vi(G)=\min_{S\subseteq V(G)}\left(|S|+\max_{C\in\cc(G-S)}|C|\right)
$$
is the vertex integrity. 
\end{proposition}
\begin{proof}
Every bag has independence number at most its contribution to the $\alpha$-leaf width, proving $\ta(G)\leq\alw(G)$. An internal empty bag with two leaves, one empty and one leaf bag $V(G)$ proves $\alw(G)\leq\alpha(G)$. A tree decomposition of ordinary width $t$ has all bags of size at most $t+1$, proving the treewidth bound.

Let $S$ witness $\amod(G)\leq k$. Take a central bag $S$ and, for each $C\in\cc(G-S)$, attach the bag $S\cup C$. This is a tree decomposition: different components have no edges between them, and all vertices of $S$ occur at the center. Each attached bag has independence number at most $|S|+\alpha(G[C])\leq2k$. If the center is internal, its size is at most $k$; if it is a leaf, its independence number is at most $k$. This proves $\alw(G)\leq2\amod(G)$.

The empty modulator proves $\amod(G)\leq\alpha(G)$. Deleting a vertex cover leaves isolated vertices, proving the bound $\max\{1,\vc(G)\}$. For every $S$, its vertex-integrity cost bounds both $|S|$ and the independence number of every remaining component. Minimizing gives $\amod(G)\leq\vi(G)$.

\end{proof}

An \emph{induced minor} of a graph $G$ is a graph obtained by taking an induced subgraph of $G$, and \emph{contracting} edges. An edge contraction consists in replacing two adjacent vertices $u,v\in V(G)$ by a single vertex $w$ with neighbors $(N_G(u)\cup N_G(v)) \setminus \{u,v\}$.

\begin{proposition}\label{prop:hereditary}
Both $\amod$ and $\alw$ are nonincreasing under taking induced minors.
\end{proposition}
\begin{proof}
It suffices to consider vertex deletions and edge contractions.

For a vertex deletion, replace a modulator $S$ by its intersection
with the remaining vertex set. Every remaining component is contained
in a component of $G-S$. Similarly, intersect every bag of a tree
decomposition with the remaining vertex set, keeping the entire tree,
including empty bags. Neither bag cardinalities nor independence
numbers increase, and node degrees remain unchanged.

Now let $H$ be obtained from $G$ by contracting an edge $uv$ into
a vertex $z$, and let $\pi:V(G)\to V(H)$ be the contraction map.
For every $W\subseteq V(G)$, we have
\[
|\pi(W)|\leq |W|
\qquad\text{and}\qquad
\alpha(H[\pi(W)])\leq\alpha(G[W]).
\]
Indeed, an independent set containing $z$ can be lifted by replacing
$z$ with either endpoint belonging to $W$: every other vertex of
the independent set is adjacent to neither $u$ nor $v$.

Let $S$ witness $\amod(G)\leq k$, and put $S'=\pi(S)$.
Then $|S'|\leq |S|\leq k$.
If $S$ meets $\{u,v\}$, the graph $H-S'$ is isomorphic to an
induced subgraph of $G-S$. Otherwise, the contraction takes place
within one component of $G-S$. In either case, every component
of $H-S'$ has independence number at most $k$.
Thus $\amod(H)\leq\amod(G)$.

Finally, let $(T,(X_t)_{t\in V(T)})$ be a tree decomposition of $G$
of $\alpha$-leaf width $k$, and replace each bag $X_t$ by $\pi(X_t)$.
Vertex and edge coverage are preserved. The occurrence nodes of
$z$ are the union of the occurrence subtrees of $u$ and $v$.
These subtrees intersect because some bag contains the edge $uv$,
so their union is connected. All other occurrence subtrees remain
unchanged. The resulting decomposition is therefore valid, and
the inequalities above show that its $\alpha$-leaf width is at
most $k$. Its underlying tree is unchanged, so it still contains
an internal node. Hence $\alw(H)\leq\alw(G)$.
\end{proof}

\subsection{A torso interpretation}
For $X\subseteq V(G)$, the \emph{torso} $\torso(G,X)$ is obtained from $G[X]$ by making $N_G(C)$ a clique for every $C\in\cc(G-X)$. Define the auxiliary parameter
$$
\mu(G)=\min\left\{k\in\mathbb Z_{\geq0}:\begin{array}{l}
\text{there exists }X\subseteq V(G)\text{ with }\tw(\torso(G,X))\leq k,\\
\alpha(G[C])\leq k\text{ for every }C\in\cc(G-X)
\end{array}\right\}.
$$
Thus $\mu$ replaces the cardinality condition on a modulator by a treewidth condition on its torso.

\begin{proposition}\label{prop:torso}
For every graph $G$,
\begin{align}
\mu(G)&\leq\amod(G),\label{eq:mu-amod}\\
\mu(G)&\leq2\alw(G), \label{eq:mu-alw} \\
\alw(G)&\leq2\mu(G)+1. \label{eq:alw-mu}
\end{align}
\end{proposition}
\begin{proof}
A modulator $S$ of bound $k$ has at most $k$ vertices, so its torso has treewidth at most $k$; its components already satisfy the required bound. Thus $\mu(G)\leq\amod(G)$.

Consider a decomposition of $\alpha$-leaf width $k$. Let $X$ be the union of its internal bags. The internal nodes induce a nonempty tree. A vertex outside $X$ occurs in exactly one leaf bag. Adjacent vertices outside $X$ must occur in the same leaf bag, so each component $C$ of $G-X$ is contained in one such bag $X_\ell$. Let $p$ be the neighbor of $\ell$, which is internal. If $v\in N_G(C)$, an edge from $v$ to $C$ forces $v\in X_\ell$, and its occurrence in an internal bag forces $v\in X_p$. Hence $N_G(C)\subseteq X_p$. The internal bags therefore cover every edge added to the torso. They also cover every original edge of $G[X]$: an edge covered only at a leaf has both endpoints in its neighbor bag, by connectedness of occurrences. Restricting to the internal tree gives a decomposition of the torso with bag sizes at most $k$. Each component $C$ has independence number at most $k$. Consequently $\mu(G)\leq k$ in this case, and the stated bound follows in all cases.

Conversely, let $X$ witness $\mu(G)\leq k$. If $X=\emptyset$, use an empty central bag and one leaf bag for each component. Otherwise take a width-$k$ decomposition of $\torso(G,X)$. Each $N_G(C)$ is a clique in the torso, and hence is contained in one of its bags: the occurrence subtrees of the vertices of a clique pairwise intersect, and subtrees of a tree satisfy the Helly property. Attach a new leaf bag $C\cup N_G(C)$ to such a bag. This gives a tree decomposition of $G$. All original bags have size at most $k+1$, and each added bag satisfies
\[
\alpha(G[C\cup N_G(C)])\leq\alpha(G[C])+|N_G(C)|\leq2k+1.
\]
The resulting $\alpha$-leaf width is at most $2k+1$.
\end{proof}

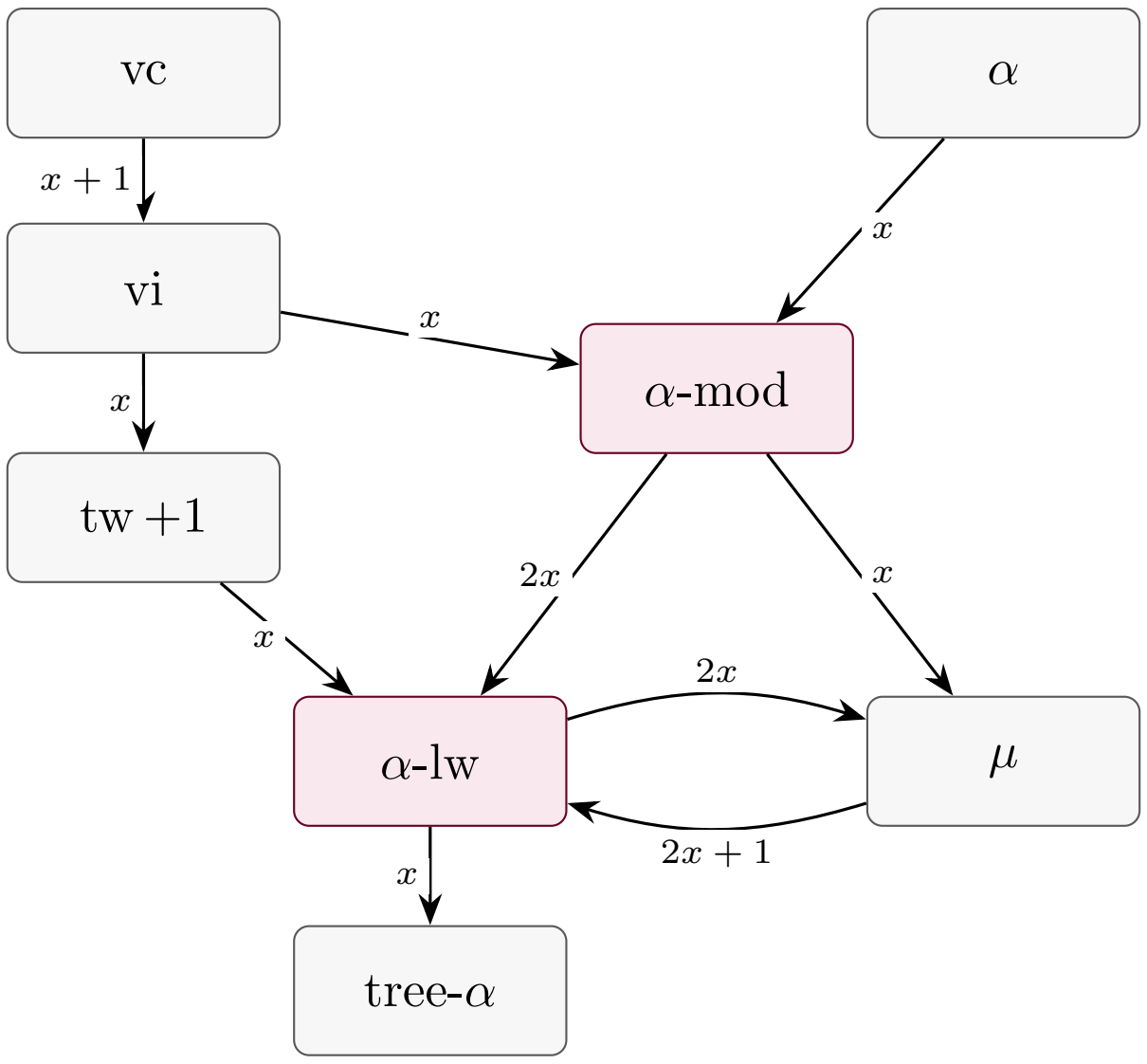
\begin{figure}[tbp]
\centering
\begin{tikzpicture}[
 param/.style={draw=black!65,rounded corners=3pt,fill=black!3,minimum width=19mm,minimum height=9mm,font=\normalsize},
 focus/.style={param,fill=purple!9,draw=purple!55!black},
 arr/.style={-{Stealth[length=2.2mm]},semithick},
 lab/.style={font=\scriptsize,fill=white,inner sep=2pt}]
\node[param] (vc) at (-3,0) {$\vc$};
\node[param] (alpha) at (3,0) {$\alpha$};
\node[param] (vi) at (-3,-1.5) {$\vi$};
\node[param] (tw) at (-3,-3.1) {$\tw+1$};
\node[focus] (amod) at (1,-2.2) {$\amod$};
\node[focus] (alw) at (-1,-4.8) {$\alw$};
\node[param] (mu) at (3,-4.8) {$\mu$};
\node[param] (ta) at (-1,-6.4) {$\ta$};
\draw[arr] (vc)--node[lab,left] {$x+1$}(vi);
\draw[arr] (vi)--node[lab,left] {$x$}(tw);
\draw[arr] (vi)--node[lab,above] {$x$}(amod);
\draw[arr] (alpha)--node[lab,right] {$x$}(amod);
\draw[arr] (tw)--node[lab,left] {$x$}(alw);
\draw[arr] (amod)--node[lab,left] {$2x$}(alw);
\draw[arr] (amod)--node[lab,right] {$x$}(mu);
\draw[arr] (alw) to[bend left=17] node[lab,above] {$2x$} (mu);
\draw[arr] (mu) to[bend left=17] node[lab,below] {$2x+1$} (alw);
\draw[arr] (alw)--node[lab,left] {$x$}(ta);
\end{tikzpicture}
\caption{Structural comparisons. An arrow $p\xrightarrow{f(x)}q$ means $q(G)\leq f(p(G))$ for every graph $G$. The node $\tw+1$ denotes the shifted parameter $G\mapsto\tw(G)+1$. Only selected comparisons are drawn; in particular, the stronger direct bound $\alw\leq\alpha$ is given in Proposition~\ref{prop:bounds}. Colors identify the two main parameters.}
\label{fig:parameters}
\end{figure}

\paragraph{Connection with $\mathcal{H}$-treewidth.} The parameter $\mu$ is closely related to $\mathcal{H}$-treewidth, introduced by Eiben~\emph{et~al.}~\cite{eiben2021measuring} (see also~\cite{jansen20235,fomin2025h}). Given a hereditary graph class $\mathcal{H}$, the $\mathcal{H}$-treewidth of a graph $G$, denoted by $\operatorname{tw}_{\mathcal{H}}(G)$, is the minimum treewidth of $\operatorname{torso}(G,X)$ over all sets $X\subseteq V(G)$ such that every connected component of $G-X$ belongs to $\mathcal{H}$. For every integer $k\geq 0$, let $\mathcal{H}_k$ be the class of graphs of independence number at most $k$. By definition, we have
$$
\mu(G)=\min\{k\in\mathbb{Z}_{\geq 0}:\operatorname{tw}_{\mathcal{H}_k}(G)\leq k\}.
$$
Hence, by Proposition~\ref{prop:torso}, $\alpha$-leaf width can be interpreted, up to a constant factor and an additive constant, as a variant of $\mathcal{H}$-treewidth in which the graph class $\mathcal{H}$ is itself determined by the parameter.

\subsection{Rooted nice decompositions}
We use roots only to organize computations. The objective function remains Definition~\ref{def:width}. 

\begin{definition}[Nice $\alpha$-leaf decomposition]\label{def:nice}
A \emph{nice $\alpha$-leaf decomposition of bound $k$} is a rooted tree decomposition of $G$ with an empty root bag, in which every nonterminal node has a bag of size at most $k$, every terminal node has a bag of independence number at most $k$, and each nonterminal node is one of:
\begin{itemize}
\item an \emph{introduce node} $t$ with one child $u$ and $X_t=X_u\cup\{v\}$ for some $v\notin X_u$;
\item a \emph{forget node} $t$ with one child $u$ and $X_t=X_u\setminus\{v\}$ for some $v\in X_u$;
\item a \emph{join node} $t$ with two children $u_1,u_2$ and $X_t=X_{u_1}=X_{u_2}$;
\item a \emph{leaf-interface node} $t$ with one terminal child $u$ and $X_t\subseteq X_u$.
\end{itemize}
Here a terminal node means a node with no children. Every terminal node has a leaf-interface parent; introduce and forget nodes have nonterminal children.
\end{definition}

The only possible nonterminal node that is an unrooted leaf is the root, whose bag is empty.

\begin{lemma}[Normalization]\label{lem:nice}
Given a tree decomposition of $G$ of $\alpha$-leaf width at most $k$, one can construct a nice decomposition of bound $k$. If the input tree has $m$ nodes, the output has $O((k+1)m)$ nodes, and the construction is polynomial in the input encoding length.
\end{lemma}
\begin{proof}
Root the tree at an internal node. Every nonterminal bag then has size at most $k$, and every terminal bag has independence number at most $k$.

For a terminal bag $L$ with parent bag $P$, insert a bag $P\cap L$ between them. Connect $P$ to $P\cap L$ by deleting one vertex at a time; the last small bag is a leaf-interface node with child $L$. If $P\subseteq L$, the existing endpoint can serve as that interface, so no equal consecutive small bags are needed.

For an edge between internal bags $P,Q$, replace the edge by a path from $P$ down to $P\cap Q$ and then up to $Q$, changing one vertex at a time. All intermediate bags have size at most $\max\{|P|,|Q|\}\leq k$. Replace branching at an internal bag by a binary tree of copies of that bag, with each branch attached through a copy of the branching bag. These copies form join nodes; suppress unary edges with equal small bags. Add a path from an empty root to the old root, introducing its vertices one at a time when moving downward. If the old root is already empty, keep it as root.

Each edge subdivision preserves connectedness of vertex occurrences: vertices common to its endpoint bags remain throughout the inserted path, and other vertices occur only at the appropriate end. Duplicating branching bags also preserves this condition and edge coverage. Large terminal bags remain terminal throughout. Thus the result has the third form in Definition~\ref{def:nice}, with the same bound $k$. Each original edge introduces $O(k+1)$ nodes, and splitting branching nodes uses $O(m)$ additional copies. 
\end{proof}

\subsection{Separations from classical parameters}
The following elementary observation will be useful. A graph $G$ is \emph{$q$-connected} if, for every subset $Q$ of size at least $q$, $G- Q$ is non-empty and connected.

\begin{lemma}\label{lemma:connectivity}
Let $G$ be a $q$-connected graph and let $k<q$. If $G$ has a decomposition of $\alpha$-leaf width at most $k$, then $\alpha(G)\leq k$.
\end{lemma}
\begin{proof}
For every tree edge $tt'$, at least one endpoint is internal, so $|X_t\cap X_{t'}|\leq k$. Note that removing this intersection separates the vertices occurring on opposite sides of the tree edge. Since $G$ is $q$-connected, both exclusive sets cannot be nonempty. Orient the tree edge toward its side with a nonempty exclusive set if one exists, and arbitrarily otherwise. The resulting directed tree must have a sink $r$. We prove that $V(G)=X_r$. Suppose that $v\notin X_r$, and let $T_v$ be the connected subtree of $T-r$ consisting of bags containing $v$, and let $t$ be the unique node of $V(T)-r$ belonging to the same connected component of $T-r$ as  $T_v$.  Observe that $rt$ has to beoriented toward $t$ because of the presence of $v$, contradicting the fact that $r$ is a sink. It follows $V(G)=X_r$ and therefore $\alpha(G)\leq k$.
\end{proof}

\begin{proposition}\label{prop:separations}
The following families separate the parameters.
\begin{enumerate}
\item For $n\geq1$, $\amod(K_n)=\alw(K_n)=1$, whereas $\tw(K_n)=\vc(K_n)=n-1$ and $\vi(K_n)=n$.
\item For $n\geq1$, the path $P_n$ has $\alw(P_n)\leq2$ and
\[
\amod(P_n)=\min\{k\in\mathbb Z_{\geq1}:n\leq2k^2+3k\}.
\]
\item For $m\geq2$, let $J_m=K_m+\overline{K_m}$, where $+$ denotes the join. Then $\ta(J_m)=1$ and  $\alw(J_m)=m$.
\end{enumerate}
\end{proposition}
\begin{proof}
The first assertions follow from a single clique bag and the definitions. Every deletion set in $K_n$ has vertex-integrity cost $n$.

For paths, the usual sequence of edge bags has $\alpha$-leaf width at most two; use a single bag for $n=1$. Deleting $s\leq k$ vertices leaves at most $s+1$ path components. A path on $h$ vertices has independence number $\lceil h/2\rceil$, so each such component must have at most $2k$ vertices. Thus
$n\leq s+2k(s+1)\leq2k^2+3k$.
Conversely, if $n\leq k$, delete all vertices. If $k<n\leq2k^2+3k$, distribute the $n-k$ retained vertices into $k+1$ consecutive blocks of size at most $2k$, separated by $k$ deleted vertices. This witnesses $\amod(P_n)\leq k$.

Write $V(J_m)=C\mathbin{\dot\cup}I$, where $C$ is a clique and $I$ is independent, both of size $m$. The bags $C\cup\{v\}$ for $v\in I$, connected in a path, are cliques and form a tree decomposition. Hence $\ta(J_m)=1$ and $\alw(G)\leq m$.

For the reverse inequality, $J_m$ is $m$-vertex-connected and has independence number $m$. By Lemma~\ref{lemma:connectivity}, it holds $\alw(G)\geq m$.
\end{proof}

Consequently, bounded $\alpha$-modulator number implies bounded $\alpha$-leaf width, but the converse fails even on paths. Bounded $\alpha$-leaf width implies bounded tree-independence number, but the converse fails on the split graphs $J_m$. Cliques show that bounded $\alpha$-leaf width or bounded $\alpha$-modulator number does not imply bounded treewidth, vertex cover number, or vertex integrity. Paths and cliques also show that $\amod$ and treewidth are incomparable under bounds by functions of the other parameter. Finally, edgeless graphs have $\amod=\alw=1$ and unbounded independence number.

\section{Finding decompositions}\label{sec:Complexity}
This section is dedicated to the proof of Theorem~\ref{thm:intro-recognition}. In Section~\ref{subsec:recognition}, we exhibit an XP algorithm to compute the $\alpha$-leaf width. In Section~\ref{subsec:classical-recognition}, we prove $\Sigma_2^P$-completeness results for the computation of the parameters.

\subsection{Dynamic programming over small boundaries}
\label{subsec:recognition}
We give a dynamic program over states $(S,C)$, where $S$ is a small boundary and $C$ is a component of $G-S$. The algorithm is a natural extension of the algorithm of Arnborg, Corneil, and Proskurowski~\cite{arnborg1987complexity} which was the first algorithm to compute treewidth. Throughout this subsection, $k\geq1$ is fixed and $n=|V(G)|$. The empty graph and the case $k=0$ are immediate: $\alw(G)=0$ if and only if $V(G)=\emptyset$.  Empty bags are retained when restricting a decomposition.

\paragraph{States and their meaning.}
A \emph{state} is a pair $(S,C)$ such that $|S|\leq k$, $C$ is a nonempty component of $G-S$, and
$$
N_G(C)=S.
$$
Thus we store only the actual boundary of each component. We do not require $G-S$ to be disconnected. A state $(S,C)$ is \emph{good} if $G[S\cup C]$ has a tree decomposition of $\alpha$-leaf width at most $k$ with an internal bag containing $S$.


\paragraph{Transitions.}
Process states in increasing order of $|C|$. Declare $(S,C)$ \emph{accepting} if either of the following holds:
\begin{enumerate}
\item \textbf{Leaf case:} $\alpha(G[S\cup C])\leq k$.
\item \textbf{One-vertex extension:} $|S|<k$ and there exists $v\in C$ such that every component $D$ of $G[C\setminus\{v\}]$ has accepting state $(N_G(D),D)$.
\end{enumerate}
The conjunction over an empty collection of components is true. No state with empty interior is needed. The recurrence is well-defined. Since $N_G(C)=S$, every component $D$ of $G[C\setminus\{v\}]$ satisfies
\begin{equation}\label{eq:child-boundary}
N_G(D)\subseteq S\cup\{v\}.
\end{equation}
Moreover, $D$ is a component of $G-N_G(D)$: it is connected, and every neighbor outside $D$ has been deleted. Thus $|N_G(D)|\leq k$ in the recursive case, and $(N_G(D),D)$ is a state with $|D|<|C|$. The same sets $D$ are precisely the components of $G-(S\cup\{v\})$ contained in $C\setminus\{v\}$.

\begin{lemma}\label{lemma:EquivalenceGoodAccepting}
For every state $(S,C)$, the state is accepting if and only if it is good.
\end{lemma}
\begin{proof}
We use strong induction on the positive integer $|C|$. All recursive states have smaller nonempty interiors, so the arguments below also cover $|C|=1$.

\smallskip 

Suppose $(S,C)$ is accepting. In the leaf case, use a central bag $S$, a leaf bag $S\cup C$, and an additional empty leaf adjacent to the central bag. This is a valid decomposition of width at most $k$, and its central node is internal and contains $S$. 
In the recursive case, let $v$ witness acceptance and put $B=S\cup\{v\}$. We have $|B|\leq k$. Write $D_1,\ldots,D_q$ for the components of $G[C\setminus\{v\}]$, and put $R_i=N_G(D_i)$. By induction, each accepting state $(R_i,D_i)$ has a witnessing decomposition $\mathcal T_i$ with an internal node $r_i$ whose bag contains $R_i$.
Take disjoint copies of these trees and add a new node $r$ with bag $B$, adjacent to every $r_i$. Attach two additional empty leaves to $r$, ensuring that it is internal even when $q=0$ or $q=1$. The vertex sets of the child subgraphs are $R_i\cup D_i$, with $R_i\subseteq B$.
Every vertex is covered: vertices in $B$ occur at $r$, and every other vertex lies in one $D_i$. To check edge coverage, an edge with both endpoints in $B$ is covered at $r$; an edge with an endpoint in $D_i$ has its other endpoint in $D_i\cup R_i$, so is covered in $\mathcal T_i$. There are no edges between distinct $D_i$.
For connectedness, a vertex outside $B$ belongs to exactly one $D_i$, and all its occurrences lie in the corresponding child decomposition. A vertex $x\in B$ can occur in $\mathcal T_i$ only if $x\in R_i$, in which case it occurs at $r_i$ as well as at $r$. Thus all its occurrence subtrees are connected through $r$.
Finally, the new internal bag has size at most $k$. Each attachment node $r_i$ was already internal, so no large leaf is turned into an internal node. All other bags keep their previous status, and the new leaves are empty. The resulting decomposition witnesses that $(S,C)$ is good.

\smallskip 

Suppose $(S,C)$ is good. Let $\mathcal T$ be a witness and let $r_0$ be an internal node with $S\subseteq X_{r_0}$. Add a new node $r$ with bag exactly $S$, adjacent to $r_0$, and attach an empty leaf to $r$. Root the resulting tree at $r$. This preserves the width, since $r_0$ was internal and both new bags have size at most $k$. Every nonterminal node in this rooting is an unrooted internal node and consequently has bag size at most $k$.
For each $x\in C$, let $T_x$ be its occurrence subtree. The union
$$
U=\bigcup_{x\in C}V(T_x)
$$
induces a connected subtree: $G[C]$ is connected and the occurrence subtrees of the endpoints of an edge intersect. Let $t$ be the unique node of this subtree closest to the root. Then $X_t\cap C\neq\emptyset$.
We claim that $S\subseteq X_t$. For every $s\in S=N_G(C)$, choose a neighbor $x\in C$ and a bag covering $sx$. This bag belongs to $U$, and the path to it from $r$ passes through $t$. Since $s$ occurs at both ends of that path, it occurs at $t$.

If $t$ is a leaf, the connected subtree $U$, whose highest node is $t$, consists only of $t$. Hence $S\cup C\subseteq X_t$ and $\alpha(G[S\cup C])\leq k$. The leaf case accepts the state.

Otherwise $t$ is internal. Put $B=X_t$. Then $S\subseteq B$, $B\cap C\neq\emptyset$, and $|B|\leq k$. Choose any $v\in B\cap C$. In particular, $|S|<k$.
Let $D$ be any component of $G[C\setminus\{v\}]$, and put $R=N_G(D)$. By~\eqref{eq:child-boundary},
$$
R\subseteq S\cup\{v\}\subseteq B.
$$
Restrict every bag of the current decomposition to $R\cup D$, keeping the entire tree. This gives a tree decomposition of $G[R\cup D]$ of width at most $k$. The node $t$ remains internal, and its restricted bag contains $R$. Therefore $(R,D)$ is good. Since $|D|<|C|$, it is accepting by the induction hypothesis. This holds for every component $D$, so $v$ witnesses acceptance of $(S,C)$ in the recursive case.
\end{proof}

\paragraph{Acceptance of the input graph.}
The dynamic program accepts $G$ if $(\emptyset,C)$ is accepting for every $C\in\cc(G)$. Such a state $(\emptyset,C)$ is called an \emph{initial state}. These are valid states because a component of $G$ has empty external neighborhood.

\begin{theorem}\label{thm:XP-recognition}
In time $n^{O(k)}$, the dynamic program decides whether $G$ has a tree decomposition of $\alpha$-leaf width at most $k$. On acceptance, it constructs such a decomposition with $O(n+1)$ nodes. 
\end{theorem}
\begin{proof}
If all initial states are accepting, take their witnessing decompositions and connect a new empty central bag to an internal witness node in each. Attach two empty leaves to the center. Different graph components have disjoint vertex sets and no edges between them, so this is a valid decomposition. All attachment nodes were internal, and all new bags are empty. Its width is at most $k$ and it contains an internal node.

Conversely, suppose that a decomposition of $\alpha$-leaf width at most $k$ has an internal node $r$. For each component $C$ of $G$, intersect every bag with $C$, keeping the tree. The result witnesses that $(\emptyset,C)$ is good, with internal node $r$. Lemma~\ref{lemma:EquivalenceGoodAccepting} implies that every initial state is accepting. If $\alpha(G)\leq k$, every initial state is accepted by the leaf case; equivalently, a single bag can be attached to an empty center with an additional empty leaf without increasing the width.

There are at most
$$
n\sum_{i=0}^{\min\{k,n\}}\binom ni=n^{O(k)}
$$
states: enumerate each set $S$ and the components of $G-S$, retaining only those with neighborhood exactly $S$. For each state, test the leaf case by enumerating all $(k+1)$-subsets of $S\cup C$. For the recursive case, try every $v\in C$, compute the components of $G[C\setminus\{v\}]$ and their neighborhoods, and consult previously computed entries. Each trial requires polynomial time apart from table lookup, which can also be implemented in polynomial time per query. The total running time is $n^{O(k)}$ for $k\geq1$.

The tree decomposition can be obtained by storing one successful transition for each accepting state. 
\end{proof}

Although $\alpha$-leaf width can be computed in XP time, we show that even distinguishing $\alw(G)\leq k$ from $\alw(G)>ck$ for a fixed constant $c\geq1$ is not possible in FPT time unless $\mathrm{FPT}=\mathrm{W[1]}$.

\begin{theorem}\label{thm:alw-hardness}
Deciding whether $\alw(H)\leq k$ is coW[1]-hard parameterized by $k$.
Moreover, for every fixed constant $c\geq1$, unless $\mathrm{FPT}=\mathrm{W[1]}$, no algorithm running in time $f(k)|V(H)|^{O(1)}$, for any computable function $f$, distinguishes $\alw(H)\leq k$ from $\alw(H)>ck$.
\end{theorem}

\begin{proof}
Given a graph $G$, let $H=G+G$ be the complete join of two disjoint copies of $G$. Every tree decomposition of $H$ has a bag containing one entire copy of $G$, and hence $\alw(H)\geq\alpha(G)$. Conversely, $\alw(H)\leq\alpha(H)=\alpha(G)$. Therefore, $\alw(G+G)=\alpha(G)$.

In particular, $\alpha(G)\geq k$ if and only if $\alw(G+G)>k-1$.
The hardness statement follows from the W[1]-completeness of \textsc{Independent Set}.

The same identity transfers the constant-factor parameterized inapproximability of \textsc{Clique}, established by Lin~\cite{Lin2021}, to $\alpha$-leaf width by first taking the complement of the input graph.
Consequently, an FPT algorithm distinguishing $\alw(H)\leq k$ from $\alw(H)>ck$ would imply $\mathrm{FPT}=\mathrm{W[1]}$.
\end{proof}

\subsection{Classical recognition complexity}\label{subsec:classical-recognition}

We now determine the complexity of deciding whether the $\alpha$-modulator number or the $\alpha$-leaf width of a graph is at most a given threshold.
We prove $\Sigma_2^P$-completeness by a reduction from the following problem, known as \textsc{Clique-Free Vertex Deletion}, which is $\Sigma_2^P$-complete~\cite{GrueneWulf2026}.

\problemdef{Clique-Free Vertex Deletion}{
    A graph $G$ and two nonnegative integers $r$ and $\ell$.
}{
    Does there exist a set $W\subseteq V(G)$ with $|W|\leq\ell$ such that $\omega(G-W)\leq r$?
}

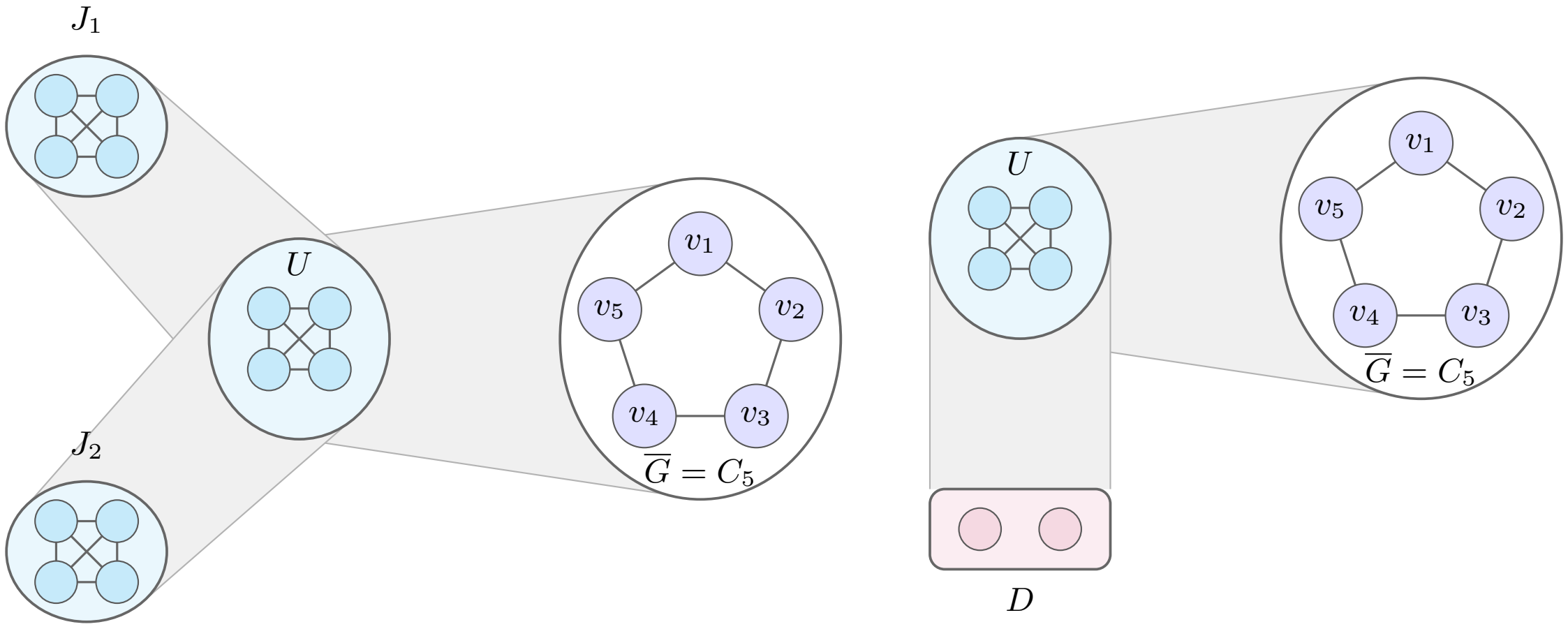
\begin{figure}[ht]
    \centering
    \begin{tikzpicture}[
        scale=0.95,
        font=\small,
        outline/.style={
            draw=black!60,
            line width=0.7pt
        },
        vertex/.style={
            circle,
            draw=black!65,
            fill=cyan!20,
            minimum size=4mm,
            inner sep=0pt
        },
        edge/.style={
            draw=black!60,
            line width=0.6pt
        },
        completejoin/.style={
            fill=gray!12,
            draw=none
        }
    ]
        \coordinate (U) at (0,0);
        \coordinate (F) at (4,0);

        \begin{scope}[on background layer]
            \fill[completejoin]
                (0,1)
                -- (4,1.6)
                arc[start angle=90, end angle=270,
                    x radius=1.4, y radius=1.6]
                -- (0,-1)
                arc[start angle=270, end angle=450,
                    x radius=0.9, y radius=1]
                -- cycle;

            \draw[gray!60] (0,1) -- (4,1.6);
            \draw[gray!60] (0,-1) -- (4,-1.6);
        \end{scope}

        \foreach \i/\angle in {1/135,2/225}{
            \coordinate (J-\i) at (\angle:3);

            \coordinate (u-plus) at
                ({0.9*cos(\angle+90)},
                 {sin(\angle+90)});
            \coordinate (u-minus) at
                ({0.9*cos(\angle-90)},
                 {sin(\angle-90)});
            \coordinate (j-plus) at
                ($(J-\i)+({0.8*cos(\angle+90)},
                           {0.7*sin(\angle+90)})$);
            \coordinate (j-minus) at
                ($(J-\i)+({0.8*cos(\angle-90)},
                           {0.7*sin(\angle-90)})$);

            \begin{scope}[on background layer]
                \fill[completejoin]
                    (u-plus)
                    -- (j-plus)
                    arc[start angle={\angle+90},
                        end angle={\angle+270},
                        x radius=0.8, y radius=0.7]
                    -- (u-minus)
                    arc[start angle={\angle-90},
                        end angle={\angle+90},
                        x radius=0.9, y radius=1]
                    -- cycle;

                \draw[gray!60] (u-plus) -- (j-plus);
                \draw[gray!60] (u-minus) -- (j-minus);
            \end{scope}

            \draw[outline, fill=cyan!7]
                (J-\i) ellipse[
                    x radius=0.8, y radius=0.7
                ];
            \node[anchor=south]
                at ($(J-\i)+(0,0.8)$) {$J_{\i}$};
        }

        \draw[outline, fill=cyan!7]
            (U) ellipse[x radius=0.9, y radius=1];
        \node at (0,0.75) {$U$};

        \foreach \name in {U,J-1,J-2}{
            \foreach \i in {1,...,4}{
                \edef\vertexname{\name-v-\i}
                \coordinate (\vertexname) at
                    ($(\name)+({0.43*cos(45+90*(\i-1))},
                               {0.43*sin(45+90*(\i-1))})$);
            }
        
            \foreach \i/\j in {1/2,1/3,1/4,2/3,2/4,3/4}{
                \edef\firstvertex{\name-v-\i}
                \edef\secondvertex{\name-v-\j}
                \draw[edge] (\firstvertex) -- (\secondvertex);
            }
        
            \foreach \i in {1,...,4}{
                \edef\vertexname{\name-v-\i}
                \node[vertex] at (\vertexname) {};
            }
        }

        \draw[outline, fill=white]
            (F) ellipse[x radius=1.4, y radius=1.6];

        \foreach \i in {1,...,5}{
            \coordinate (v-\i) at
                ({4+0.95*cos(90-72*(\i-1))},
                 {0.95*sin(90-72*(\i-1))});
        }

        \foreach \i/\j in {1/2,2/3,3/4,4/5,5/1}{
            \draw[edge] (v-\i) -- (v-\j);
        }

        \foreach \i in {1,...,5}{
            \node[
                vertex,
                fill=blue!12,
                minimum size=6mm
            ] at (v-\i) {$v_{\i}$};
        }

        \node at (4,-1.3) {$\overline{G}=C_5$};

    \end{tikzpicture}
    \qquad
    \begin{tikzpicture}[
        scale=0.95,
        font=\small,
        outline/.style={
            draw=black!60,
            line width=0.7pt
        },
        vertex/.style={
            circle,
            draw=black!65,
            fill=cyan!20,
            minimum size=4mm,
            inner sep=0pt
        },
        edge/.style={
            draw=black!60,
            line width=0.6pt
        },
        completejoin/.style={
            fill=gray!12,
            draw=none
        }
    ]
        \fill[completejoin]
            (0,1)
            -- (4,1.6)
            arc[start angle=90, end angle=270,
                x radius=1.4, y radius=1.6]
            -- (0,-1)
            arc[start angle=270, end angle=450,
                x radius=0.9, y radius=1]
            -- cycle;

        \draw[gray!60] (0,1) -- (4,1.6);
        \draw[gray!60] (0,-1) -- (4,-1.6);

        \fill[completejoin]
            (-0.9,0)
            -- (-0.9,-2.5)
            -- (0.9,-2.5)
            -- (0.9,0)
            arc[start angle=0, end angle=-180,
                x radius=0.9, y radius=1]
            -- cycle;

        \draw[gray!60] (-0.9,0) -- (-0.9,-2.5);
        \draw[gray!60] (0.9,0) -- (0.9,-2.5);

        \draw[outline, fill=cyan!7]
            (0,0) ellipse[x radius=0.9, y radius=1];
        \node at (0,0.75) {$U$};

        \foreach \i in {1,...,4}{
            \coordinate (u\i) at
                ({0.43*cos(45+90*(\i-1))},
                 {0.43*sin(45+90*(\i-1))});
        }

        \foreach \i/\j in {1/2,1/3,1/4,2/3,2/4,3/4}{
            \draw[edge] (u\i) -- (u\j);
        }

        \foreach \i in {1,...,4}{
            \node[vertex] at (u\i) {};
        }

        \draw[outline, fill=purple!7, rounded corners=4pt]
            (-0.9,-3.3) rectangle (0.9,-2.5);

        \node[vertex, fill=purple!15] at (-0.4,-2.9) {};
        \node[vertex, fill=purple!15] at (0.4,-2.9) {};
        \node at (0,-3.6) {$D$};

        \draw[outline, fill=white]
            (4,0) ellipse[x radius=1.4, y radius=1.6];

        \foreach \i in {1,...,5}{
            \coordinate (v\i) at
                ({4+0.95*cos(90-72*(\i-1))},
                 {0.95*sin(90-72*(\i-1))});
        }

        \foreach \i/\j in {1/2,2/3,3/4,4/5,5/1}{
            \draw[edge] (v\i) -- (v\j);
        }

        \foreach \i in {1,...,5}{
            \node[
                vertex,
                fill=blue!12,
                minimum size=6mm
            ] at (v\i) {$v_{\i}$};
        }

        \node at (4,-1.3) {$\overline{G}=C_5$};

    \end{tikzpicture}

    \caption{The construction in the proof of Theorem~\ref{thm:amod-Sigma2}, illustrated with $\overline{G}=C_5$.
    Left: $r=1$ and $\ell=3$, so $K=3$, the sets $U,J_1,J_2$ each induce a clique on four vertices, and $D=\emptyset$.
    Right: $r=3$ and $\ell=1$, so $K=3$, the set $U$ induces a clique on four vertices, $D$ contains two independent vertices, and there are no cliques $J_i$.
    Shaded regions indicate complete adjacency between the corresponding sets.
    All other edges are drawn explicitly.}\label{fig:amod-Sigma2}
\end{figure}

\begin{theorem}\label{thm:amod-Sigma2}
Given a graph $H$ and an integer $k$, deciding whether $\amod(H)\leq k$ is $\Sigma_2^P$-complete.
\end{theorem}

\begin{proof}
We first prove membership in $\Sigma_2^P=\mathrm{NP}^{\mathrm{NP}}$.
Nondeterministically guess a set $S\subseteq V(H)$ with $|S|\leq k$ and compute the connected components of $H-S$.
For each component $C$, use an NP oracle to determine whether $H[C]$ contains an independent set of size $k+1$.
Accept if and only if every oracle answer is negative.
This procedure accepts precisely when $\amod(H)\leq k$.

For hardness, we reduce from \textsc{Clique-Free Vertex Deletion}.
Let $(G,r,\ell)$ be an instance, and write $n=|V(G)|$.
We may assume that $1\leq r\leq n$ and $0\leq\ell\leq n$, since instances outside these bounds can be decided directly.
Fix $K=\max\{r,\ell\}$.

Construct a graph $H$ from the following pairwise disjoint vertex sets:
\begin{itemize}
    \item a copy of $\overline{G}$, whose vertex set we identify with $V(G)$;
    \item a clique $U$ of size $K+1$;
    \item cliques $J_1,\ldots,J_{K-r}$, each of size $K+1$;
    \item an independent set $D$ of size $K-\ell$.
\end{itemize}
Make $U$ complete to every other vertex of $H$, and add no further edges. In particular, $V(G)$, $D$, and the cliques $J_i$ are pairwise anticomplete. The construction is illustrated in Figure~\ref{fig:amod-Sigma2}.
For every set $S\subseteq V(H)$ with $|S|\leq K$, at least one vertex of $U$ remains.
Such a vertex is universal in $H-S$, so $H-S$ is nonempty and connected.
Moreover, each clique $J_i$ retains at least one vertex.

We prove that $(G,r,\ell)$ is a positive instance if and only if $\amod(H)\leq K$.

Suppose first that there exists $W\subseteq V(G)$ such that $|W|\leq\ell$ and $\omega(G-W)\leq r$.
Set $S=W\cup D$.
Then $|S|\leq\ell+(K-\ell)=K$.
Since $D\subseteq S$, the construction gives
$$
    \alpha(H-S)
    =
    \max\left\{
        1,\,
        \alpha(\overline{G}-W)+(K-r)
    \right\}
    \leq K,
$$
where we use $\alpha(\overline{G}-W)=\omega(G-W)\leq r$ and $K\geq 1$.
Thus, $S$ witnesses that $\amod(H)\leq K$.

Conversely, suppose that $\amod(H)\leq K$.
Let $S\subseteq V(H)$ be a witnessing set with $|S|\leq K$.
Since $H-S$ is connected, we have $\alpha(H-S)\leq K$. Write $W=S\cap V(G)$ and $d=|D\setminus S|$.
As every clique $J_i$ retains a vertex, an independent set of $\overline{G}-W$ can be extended by all $d$ remaining vertices of $D$ and one vertex from each $J_i$.
Therefore,
$$
    \alpha(\overline{G}-W)+d+(K-r)\leq \alpha(H-S)\leq K,
$$
and hence $\alpha(\overline{G}-W)\leq r-d$. Furthermore, $|S\cap D|=|D|-|D\setminus S| = K-\ell-d$, and thus
$$
    |W|+(K-\ell-d)\leq |S|\leq K,
$$
so $|W|\leq\ell+d$.
If $|W|\leq\ell$, then $W$ is already a valid solution, since $\omega(G-W)=\alpha(\overline{G}-W)\leq r$.
Otherwise, choose any subset $W_0\subseteq W$ of size $\ell$.
Passing from $\overline{G}-W$ to $\overline{G}-W_0$ restores $|W|-\ell\leq d$ vertices, and restoring one vertex increases the independence number by at most one.
It follows that
\[
    \omega(G-W_0)
    =
    \alpha(\overline{G}-W_0)
    \leq
    \alpha(\overline{G}-W)+|W|-\ell
    \leq
    (r-d)+d
    =
    r.
\]
Thus, $W_0$ is a valid solution to the original instance.

Finally, $K\leq n$, and the constructed graph has $O(n^2)$ vertices.
The construction can therefore be performed in polynomial time.
This proves $\Sigma_2^P$-hardness and completes the proof.
\end{proof}

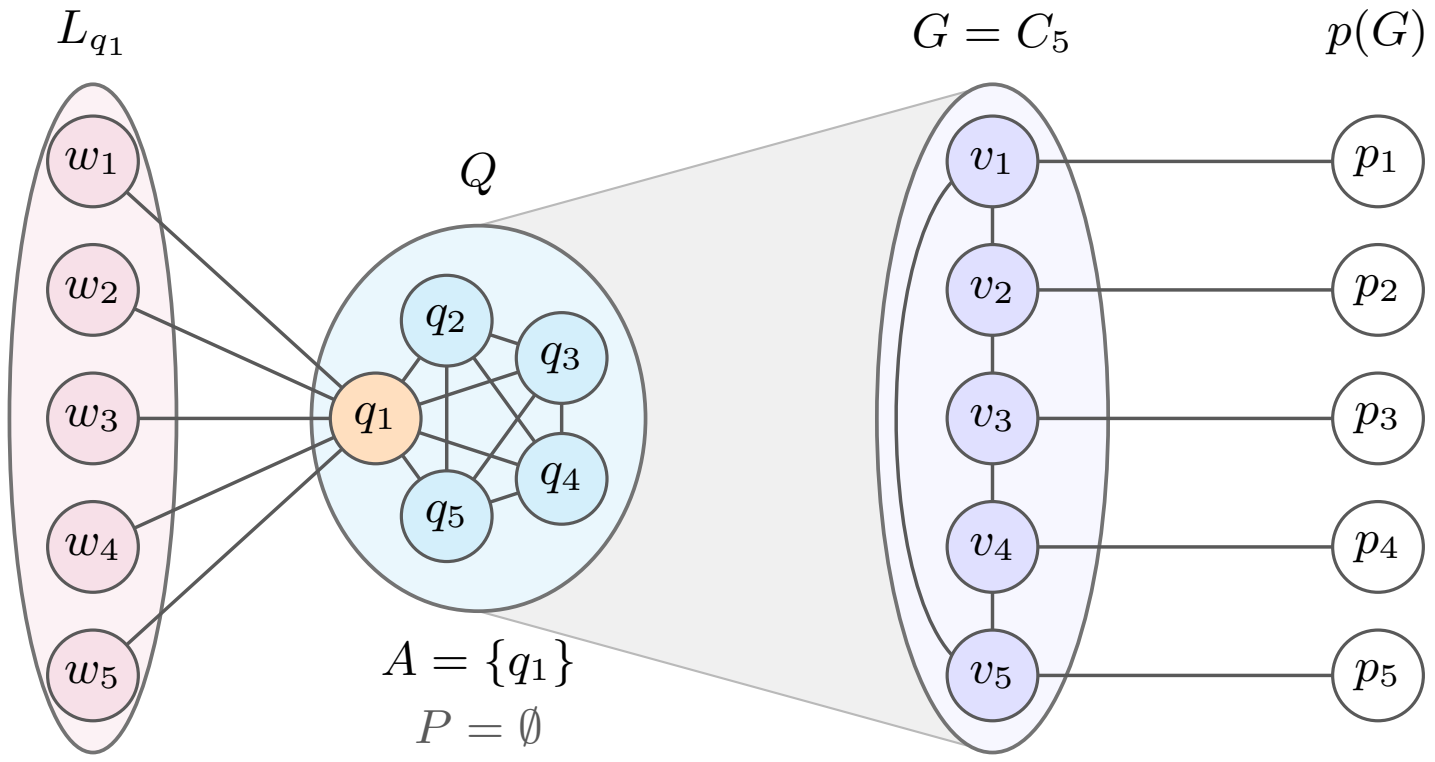
\begin{figure}[ht]
    \centering
    \begin{tikzpicture}[
        scale=0.85,
        font=\small,
        vertex/.style={
            circle,
            draw=black!65,
            fill=white,
            minimum size=6mm,
            inner sep=0pt,
            line width=0.6pt
        },
        outline/.style={
            draw=black!55,
            line width=0.7pt
        },
        edge/.style={
            draw=black!65,
            line width=0.65pt
        },
        completejoin/.style={
            fill=gray!12,
            draw=none
        }
    ]
        \fill[completejoin]
            (0,1.5)
            -- (4,2.6)
            arc[start angle=90, end angle=270,
                x radius=0.9, y radius=2.6]
            -- (0,-1.5)
            arc[start angle=270, end angle=450,
                x radius=1.3, y radius=1.5]
            -- cycle;

        \draw[gray!55] (0,1.5) -- (4,2.6);
        \draw[gray!55] (0,-1.5) -- (4,-2.6);

        \draw[outline, fill=purple!5]
            (-3,0) ellipse[x radius=0.65, y radius=2.6];
        \draw[outline, fill=cyan!7]
            (0,0) ellipse[x radius=1.3, y radius=1.5];
        \draw[outline, fill=blue!3]
            (4,0) ellipse[x radius=0.9, y radius=2.6];

        \coordinate (q1) at (180:0.8);
        \coordinate (q2) at (108:0.8);
        \coordinate (q3) at (36:0.8);
        \coordinate (q4) at (-36:0.8);
        \coordinate (q5) at (-108:0.8);

        \foreach \i in {1,...,5}{
            \coordinate (w\i) at (-3,{3-\i});
            \coordinate (v\i) at (4,{3-\i});
            \coordinate (p\i) at (7,{3-\i});
        }

        \draw[edge] (q1) -- (q2);
        \draw[edge] (q1) -- (q3);
        \draw[edge] (q1) -- (q4);
        \draw[edge] (q1) -- (q5);
        \draw[edge] (q2) -- (q3);
        \draw[edge] (q2) -- (q4);
        \draw[edge] (q2) -- (q5);
        \draw[edge] (q3) -- (q4);
        \draw[edge] (q3) -- (q5);
        \draw[edge] (q4) -- (q5);

        \foreach \i in {1,...,5}{
            \draw[edge] (q1) -- (w\i);
        }

        \foreach \i/\j in {1/2,2/3,3/4,4/5}{
            \draw[edge] (v\i) -- (v\j);
        }
        \draw[edge]
            (v1)
            .. controls (3,2) and (3,-2) ..
            (v5);

        \foreach \i in {1,...,5}{
            \draw[edge] (v\i) -- (p\i);
        }

        \foreach \i in {2,...,5}{
            \node[vertex, fill=cyan!15]
                at (q\i) {$q_{\i}$};
        }
        \node[vertex, fill=orange!25]
            at (q1) {$q_1$};

        \foreach \i in {1,...,5}{
            \node[vertex, fill=purple!12]
                at (w\i) {$w_{\i}$};
            \node[vertex, fill=blue!12]
                at (v\i) {$v_{\i}$};
            \node[vertex]
                at (p\i) {$p_{\i}$};
        }

        \node at (-3,3) {$L_{q_1}$};
        \node at (0,1.9) {$Q$};
        \node at (0,-1.9) {$A=\{q_1\}$};
        \node[text=black!65] at (0,-2.4) {$P=\emptyset$};
        \node at (4,3) {$G=C_5$};
        \node at (7,3) {$p(G)$};

    \end{tikzpicture}

    \caption{The construction in the proof of
    Theorem~\ref{thm:alw-Sigma2}, illustrated with
    $G=C_5$, $s=3$, and $\ell=r=2$.
    Here, $K=4$, $a=1$, and $b=0$.
    The set $Q$ induces a clique on five vertices,
    $A=\{q_1\}$, and $P=\emptyset$.
    The vertices of $L_{q_1}$ are pendant neighbors of $q_1$,
    and $p_i$ denotes the pendant neighbor $p_{v_i}$.
    The shaded region indicates complete adjacency
    between $Q$ and $V(G)$.
    All other edges are drawn explicitly.}
    \label{fig:alw-Sigma2}
\end{figure}

For the $\alpha$-leaf width and the tree independence number, we will reduce from a simplification of the \textsc{Clique-free vertex Deletion} problem which allows us to control the size of the set of vertices with bounded independence number. This problem, which we call \textsc{Stable-free Exact Vertex Deletion}, is also $\Sigma_2^P$-complete.

\problemdef{Stable-free Exact Vertex Deletion}{A graph $G$ and two nonnegative integers $r$ and $s$}{ Does there exist $S\subseteq V(G)$ such that $|S|=s$ and $\alpha(G[S])\leq r$?}

\begin{lemma}
   The \textsc{Stable-free Exact Vertex Deletion} problem is $\Sigma_2$-complete.
\end{lemma}

\begin{proof}
    Membership in $\Sigma_2^P$ is proved by an algorithm that nondeterministically guesses the set $S$, checks whether it has size $s$, and uses an NP oracle to verify $\alpha(G[S])\leq r$.

    We reduce from \textsc{Clique-Free Vertex Deletion}.
    Let $(G,r,\ell)$ be an instance, where $n=|V(G)|$.
    We may assume that $1\leq r\leq n$ and $0\leq\ell\leq n$, since instances outside these bounds can be decided directly.
    Write $F=\overline{G}$ and $s=n-\ell$.

    If the original instance is a yes-instance, there exists a set $W\subseteq V(G)$ such that $|W|\leq \ell$ and $\alpha(F-W)\leq r$. Let $W_0$ be any vertex set such that $|W_0|=\ell$ and $W\subseteq W_0$.
    Consider $S=V(F)\setminus W_0$ and observe that $|S|=n-\ell=s$ and $\alpha(F[S])\leq \alpha(F-W)\leq r$.
    The reverse direction is straightforward.
\end{proof}

\begin{theorem}\label{thm:alw-Sigma2}
Given a graph $H$ and an integer $k$, deciding whether $\alw(H)\leq k$ is $\Sigma_2^P$-complete.
\end{theorem}

\begin{proof}
We first prove membership in $\Sigma_2^P$.
Nondeterministically guess a tree decomposition $\mathcal{T}=(T, \{X_t\}_{t\in V(T)})$ of $H$ with at most $O(n)$ bags. For each internal node $t\in V(T)$, check whether $|X_t|\leq k$. For each leaf $t$, use an NP oracle to determine whether $H[X_t]$ contains an independent set of size $k+1$.
Accept if and only if every oracle answer is negative.
This procedure accepts precisely when $\alw(H)\leq k$.

\smallskip
For hardness, we reduce from \textsc{Stable-free Exact Vertex Deletion}.

Let $(G,r,s)$ be an instance, where $n=|V(G)|$.
We may assume that $1\leq r\leq n$ and $0\leq s\leq n$, since instances outside these bounds can be decided directly.
Write $\ell=n-s$. Set $K=\max\{s,\ell+r\}$, and define $a=K-s$ and $b=K-\ell-r$.
Both $a$ and $b$ are nonnegative.
We construct a graph $H$ as follows:
\begin{enumerate}
    \item Take a copy of $G$ and, for every $v\in V(G)$, add a private pendant vertex $p_v$ adjacent only~to~$v$.
    \item Add a clique $Q$ of size $K+1$, and make $Q$ complete to $V(G)$.
    \item Add an independent set $P$ of size $b$, and make $P$ complete to $Q$.
    \item Choose a subset $A\subseteq Q$ of size $a$.
    For every $q\in A$, add an independent set $L_q$ of $K+1$ private pendant vertices, each adjacent only to $q$.
\end{enumerate}
No edges other than those specified above are added. In particular, $Q$ is anticomplete to $\{p_v:v\in V(G)\}$, and $P$ is anticomplete to both $V(G)$ and these pendant vertices. The construction is illustrated in Figure~\ref{fig:alw-Sigma2}.


Since $K\leq 2n$, the graph $H$ has $O(n^2)$ vertices and can be constructed in polynomial time.
We prove that
$$
    \alw(H)\leq K
    \quad\Longleftrightarrow\quad
    \exists S\subseteq V(G):
    |S|=s
    \text{ and }
    \alpha(G[S])\leq r.
$$

Suppose that there exists a set $S\subseteq V(G)$ such that $|S|=s$ and $\alpha(G[S])\leq r$.
We construct a tree decomposition of $H$.
Let $t$ be a node with bag $S\cup A$.
For each $v\in S$, add a leaf node $t_v$ adjacent to $t$ with bag $\{v,p_v\}$.
For each $q\in A$ and each $v\in L_q$, add a leaf node $t_v$ adjacent to $t$ with bag $\{q,v\}$.
Finally, create a leaf node $t'$ adjacent to $t$ with bag
$$
    L:=Q\cup P\cup V(G)\cup
    \{p_v:v\in V(G)\setminus S\}.
$$
It is straightforward to verify that this gives a tree decomposition of $H$.
The unique internal node is $t$, whose bag has cardinality $|A|+|S|=a+s=K$.
Indeed, since $K\geq 1$, at least one leaf other than $t'$ is attached to $t$.
Every leaf bag other than $L$ is a clique and therefore has independence number one. It remains to bound $\alpha(H[L])$.
Since $Q$ is a clique complete to $V(G)\cup P$, any independent set containing a vertex of $Q$ has size at most $1+n-s=1+\ell\leq K$, where we use $K\geq\ell+r$ and $r\geq 1$.
An independent set avoiding $Q$ has size at most
$$
    b+\alpha\bigl(H[V(G)\cup \{p_v:v\in V(G)\setminus S\}]\bigr)= b+\alpha(G[S])+n-s.
$$
For this equality, observe that an independent set contains at most one vertex from each pair $\{v,p_v\}$ with $v\notin S$, while a maximum independent set of $G[S]$ together with all these pendant vertices attains the bound.
Using $b=K-\ell-r$, $\alpha(G[S])\leq r$, and $n-s=\ell$, we obtain $\alpha(H[L])\leq K$.
Therefore, $\alw(H)\leq K$.

\smallskip 

Suppose now that $\alw(H)\leq K$, and let $\mathcal{T}=(T,\{X_t\}_{t\in V(T)})$ be a tree decomposition of $H$ of $\alpha$-leaf width at most $K$. Since $Q$ is a clique, there exists a node $t_Q$ such that $Q\subseteq X_{t_Q}$. Since $|Q|=K+1$, the node $t_Q$ is a leaf of $T$. Let $t'$ be its unique internal neighbor, and notice $|X_{t'}|\leq K$.

We first prove that $P\cup V(G)\subseteq X_{t_Q}$. Suppose for a contradiction that there exists $v\in P\cup V(G)$ such that $v\notin X_{t_Q}$. For every $q\in Q$, the edge $vq$ must be covered by a bag different from $X_{t_Q}$. Since $q\in X_{t_Q}$, the connectedness condition implies that $q\in X_{t'}$. Thus, $Q\subseteq X_{t'}$, contradicting $|Q|=K+1>|X_{t'}|$. Therefore, $P\cup V(G)\subseteq X_{t_Q}$.

Let $U=\{v\in V(G):p_v\in X_{t_Q}\}$, and set $S=V(G)\setminus U$.

We next prove that $A\cup S\subseteq X_{t'}$. Suppose for a contradiction that there exists $q\in A$ such that $q\notin X_{t'}$. Since $q\in Q\subseteq X_{t_Q}$, the connectedness condition implies that $q$ occurs only in $X_{t_Q}$. Consequently, every neighbor of $q$ belongs to $X_{t_Q}$. In particular, $L_q\subseteq X_{t_Q}$, contradicting $\alpha(H[L_q])=K+1>\alpha(H[X_{t_Q}])$. Hence, $A\subseteq X_{t'}$. Similarly, suppose that there exists $v\in S$ such that $v\notin X_{t'}$. Since $V(G)\subseteq X_{t_Q}$, the vertex $v$ occurs only in $X_{t_Q}$. Its pendant neighbor $p_v$ must therefore belong to $X_{t_Q}$. This implies that $v\in U$, contradicting $v\in S$. Thus, $S\subseteq X_{t'}$, and consequently $A\cup S\subseteq X_{t'}$.

We may now assume that $X_{t'}=A\cup S$. Indeed, replace the decomposition by the following one.
Keep the adjacent nodes $t'$ and $t_Q$, replace $X_{t'}$ by $A\cup S$, and remove all vertices of $\bigcup_{q\in A}L_q$ from $X_{t_Q}$. For every $q\in A$ and every $w\in L_q$, attach to $t'$ a leaf with bag $\{q,w\}$. For every $v\in S$, attach to $t'$ a leaf with bag $\{v,p_v\}$.
If necessary, attach an additional empty leaf to $t'$ so that it is internal. The resulting bags form a tree decomposition of $H$. Indeed, the edges incident with the pendant vertices are covered by the corresponding leaf bags or by $X_{t_Q}$, while all other edges are covered by $X_{t_Q}$. Moreover, every vertex appearing in more than one bag belongs to $A\cup S$, and its occurrence nodes induce a connected subtree. Since the two retained bags only shrink and every new leaf bag has independence number at most one, the $\alpha$-leaf width remains at most $K$.

We may also assume that $|S|=s$. First, observe that $|S|\leq s$. Indeed, $|X_{t'}|=|S|+|A|\leq K$, and hence $|S|\leq K-a=s$. If $|S|<s$, choose arbitrarily $s-|S|$ vertices $v_1,\ldots,v_{s-|S|}$ from $U$. For each chosen vertex $v_i$, remove $p_{v_i}$ from $X_{t_Q}$, add $v_i$ to $X_{t'}$, and attach to $t'$ a new leaf with bag $\{v_i,p_{v_i}\}$. Keep $v_i$ in $X_{t_Q}$, and add it to $S$. These modifications preserve the tree-decomposition axioms. The independence number of $X_{t_Q}$ cannot increase, and every new leaf bag has independence number one. Moreover, the enlarged bag $X_{t'}$ has cardinality $a+s=K$. Thus, the resulting decomposition still has $\alpha$-leaf width at most $K$, and the enlarged set $S$ satisfies $|S|=s$.

Finally, we prove that $\alpha(G[S])\leq r$. By the same reasoning as in the forward direction, we have
$$
    \alpha(H[X_{t_Q}])=\max\{1+n-s,\ b+\alpha(G[S])+n-s\}\leq K.
$$
Consequently, using $b=K-\ell-r$ and $n-s=\ell$, we obtain $\alpha(G[S]) \leq K-b-n+s=r$. Since $|S|=s$, this concludes the backward implication.
\end{proof}

\begin{figure}[ht]
    \centering
    \begin{tikzpicture}[
        font=\small,
        vertex/.style={
            circle,
            draw=black!65,
            fill=white,
            line width=0.6pt,
            minimum size=6.5mm,
            inner sep=0pt
        },
        corevertex/.style={vertex, fill=blue!12},
        outline/.style={draw=black!45, line width=0.65pt},
        completejoin/.style={fill=black!8, draw=none},
        edge/.style={draw=black!65, line width=0.65pt}
    ]

        \begin{scope}[on background layer]
            \fill[completejoin]
                (0,2.6)
                -- (3.5,2.6)
                arc[start angle=90, end angle=270,
                    x radius=1.1, y radius=2.6]
                -- (0,-2.6)
                arc[start angle=270, end angle=450,
                    x radius=0.65, y radius=2.6]
                -- cycle;

            \fill[completejoin]
                (7,2.6)
                -- (10,1.3)
                arc[start angle=90, end angle=270,
                    x radius=0.65, y radius=1.3]
                -- (7,-2.6)
                arc[start angle=270, end angle=450,
                    x radius=0.65, y radius=2.6]
                -- cycle;

            \draw[outline, fill=purple!8]
                (0,0) ellipse[
                    x radius=0.65, y radius=2.6
                ];
            \draw[outline, fill=blue!3]
                (3.5,0) ellipse[
                    x radius=1.1, y radius=2.6
                ];
            \draw[outline, fill=orange!5]
                (7,0) ellipse[
                    x radius=0.65, y radius=2.6
                ];
            \draw[outline, fill=purple!8]
                (10,0) ellipse[
                    x radius=0.65, y radius=1.3
                ];
        \end{scope}

        \foreach \i in {1,...,5}{
            \coordinate (v-\i) at (3.5,{3-\i});
            \coordinate (p-\i) at (7,{3-\i});
        }

        \foreach \i/\j in {1/2,2/3,3/4,4/5}{
            \draw[edge] (v-\i) -- (v-\j);
        }
        \draw[edge]
            (v-1)
            .. controls (2.3,2) and (2.3,-2) ..
            (v-5);

        \foreach \i in {1,...,5}{
            \draw[edge] (v-\i) -- (p-\i);
        }

        \foreach \i in {1,...,5}{
            \node[vertex, fill = purple!12] at (0,{3-\i}) {$i_{\i}$};
            \node[corevertex] at (v-\i) {$v_{\i}$};
            \node[vertex] at (p-\i) {$p_{\i}$};
        }
        \node[vertex, fill= purple!12] at (10,0.55) {$y_1$};
        \node[vertex, fill = purple!12] at (10,-0.55) {$y_2$};

        \node at (0,3) {$I$};
        \node at (3.5,3) {$V(G)$};
        \node at (7,3) {$R$};
        \node at (10,1.7) {$Y$};

    \end{tikzpicture}

    \caption{The construction in the proof of
    Theorem~\ref{thm:treealpha-Sigma2}, illustrated with
    $G=C_5$, $s=3$, and $r=2$, so that $\ell=2$ and $K=4$.
    Here, $p_i$ denotes $p_{v_i}$.
    Shaded regions indicate complete adjacency between
    $I$ and $V(G)$, and between $R$ and $Y$.
    All other edges are drawn explicitly.}
    \label{fig:treealpha-Sigma2}
\end{figure}
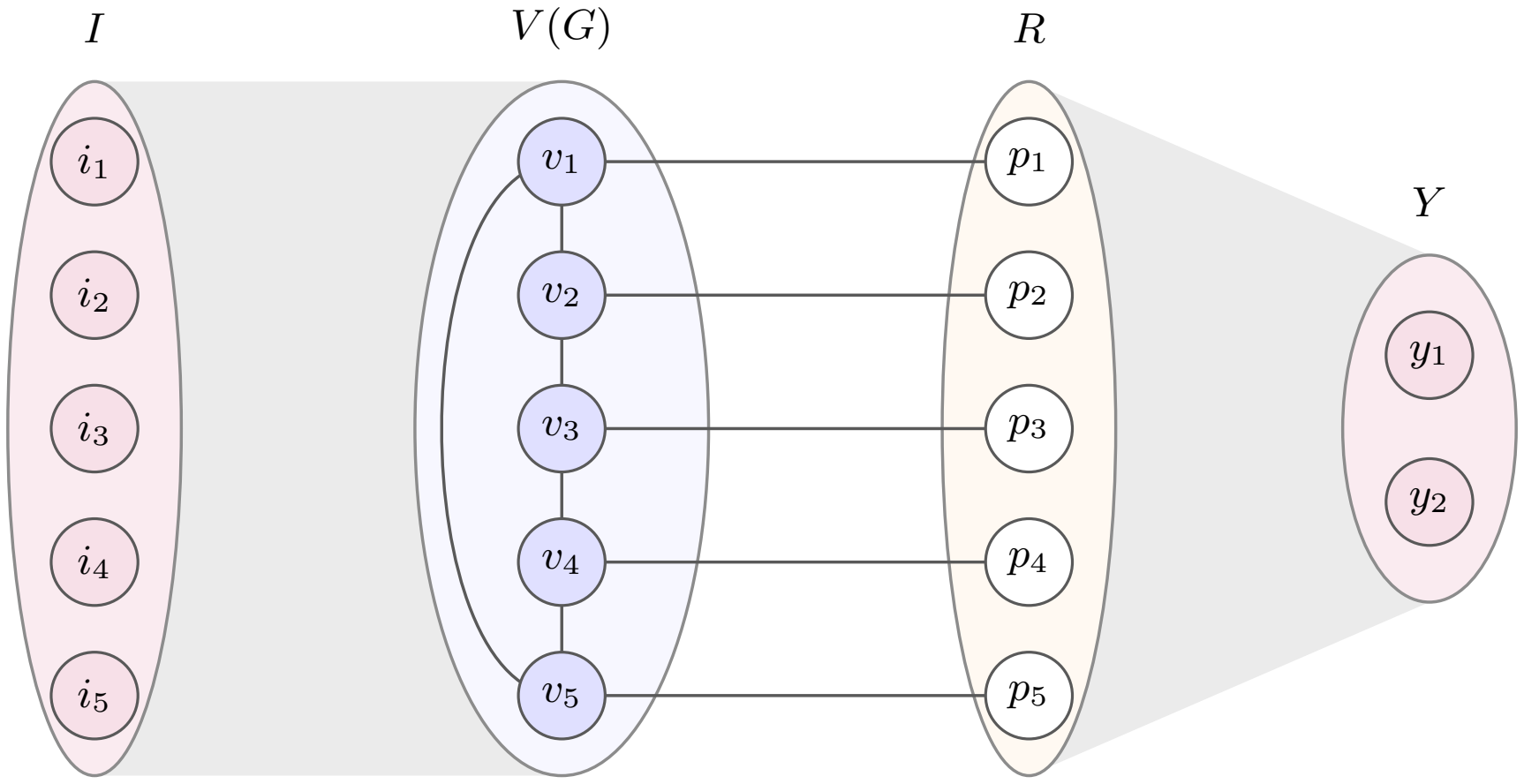

\begin{theorem}\label{thm:treealpha-Sigma2}
Given a graph $H$ and an integer $k$, deciding whether $\operatorname{tree}\text{-}\alpha(H)\leq k$ is $\Sigma_2^P$-complete.
\end{theorem}

\begin{proof}
We first prove membership in $\Sigma_2^P$. Every graph admitting a tree decomposition of independence number at most $k$ admits such a decomposition with a linear number of bags.
We can therefore guess a polynomial-size tree decomposition, verify its tree-decomposition axioms, and use an NP oracle to decide whether some bag contains an independent set of size $k+1$.
Accepting precisely when no such independent set exists proves membership in $\Sigma_2^P$.

For hardness, we reduce from \textsc{Stable-Free Exact Vertex Deletion}. Let $(G,s,r)$ be an instance. As previously, write $n=|V(G)|$, $\ell=n-s$, and assume that $1\leq r<s\leq n$, since the cases $r=0$ and $r\geq s$ are directly decidable. If $\ell=0$, construct $H$ as the complete join of two disjoint copies of $G$ and set $K=r$. Every tree decomposition of this graph has a bag containing one entire copy of $G$, while the single-bag decomposition has independence number $\alpha(G)$.
Thus, $\ta(H)=\alpha(G)$, giving the required equivalence in this case.

\smallskip
Henceforth, assume that $\ell\geq1$. Set $K=\ell+r$. We construct a graph $H$ as follows; see Figure~\ref{fig:treealpha-Sigma2}.
\begin{enumerate}
    \item Take a copy of $G$, and for every $v\in V(G)$ add a vertex $p_v$ adjacent to $v$.
    Write  $R=\{p_v:v\in V(G)\}$.
    \item Add an independent set $I$ of size $K+1$, complete to $V(G)$.
    \item Add an independent set $Y$ of size $\ell$, complete to $R$.
\end{enumerate}
There are no other edges.
In particular, $R$ is independent, and $Y$ is anticomplete to $V(G)$.
The construction has polynomial size.

We prove that 
$$
    \ta(H)\leq K
    \quad\Longleftrightarrow\quad
    \exists S\subseteq V(G):
    |S|=s
    \text{ and }
    \alpha(G[S])\leq r.
$$

Suppose that such a set $S$ exists. Set $W=V(G)\setminus S$ and $R_W=\{p_v:v\in W\}$, so that $|W|=|R_W|=\ell$. Create two adjacent nodes with bags $B_L=V(G)\cup R_W$ and $B_R=S\cup R_W\cup Y$.
For every $i\in I$, attach to the node with bag $B_L$ a leaf with bag $V(G)\cup\{i\}$.
For every $v\in S$, attach to the node with bag $B_R$ a leaf with bag $Y\cup\{v,p_v\}$.
These bags form a tree decomposition of $H$. Indeed, all edges of $G$ and all edges incident with a vertex of $I$ are covered by the corresponding bags. For $v\in W$, the edge $vp_v$ is covered by $B_L$, and the edges between $p_v$ and $Y$ are covered by $B_R$. For $v\in S$, all edges incident with $p_v$ are covered by its leaf bag.
The connectedness condition follows directly from the construction.

Since $B_L = V(G)\cup R_W$, an independent set in $B_L$ has size at most $\ell+\alpha(G[S])\leq \ell+r=K$.
Indeed, this bound is attained by taking $R_W$ together with a maximum independent set of $G[S]$. 
Since $Y$ and $R_W$ are complete to each other and both are anticomplete to $S$, we also have $\alpha(H[B_R])=\ell+\alpha(G[S])\leq K$.
Every leaf bag $V(G)\cup\{i\}$ has independence number $\max\{1,\alpha(G)\}$.
Since $\alpha(G)\leq |W|+\alpha(G[S])\leq K$, these bags have independence number at most $K$.
Finally, every leaf bag $Y\cup\{v,p_v\}$ has independence number $\ell+1\leq K$.
Therefore, the constructed decomposition has independence number at most $K$, and $\ta(H)\leq K$.

\smallskip 

Suppose that $\ta(H)\leq K$, and let $\mathcal{T}=(T,\{B_t\}_{t\in V(T)})$ be a tree decomposition of $H$ whose bags have independence number at most $K$.
For every vertex $v\in V(H)$, let $T_v$ denote its occurrence subtree.

We use the following standard property of tree decompositions: if two disjoint vertex sets are complete to each other, then some bag contains one of these sets in its entirety. Indeed, completing every bag into a clique yields a chordal completion.
In this chordal completion, at least one of the two sets must be a clique, since otherwise two nonadjacent vertices from each set would induce a cycle of length four.
Since every clique of the resulting completion is contained in a bag of the decomposition, the claim follows.

Since $I$ is complete to $V(G)$, some bag contains $I$ or $V(G)$. The former is impossible because $I$ is independent of size $K+1$. Thus, there exists a node $t_G$ such that $V(G)\subseteq B_{t_G}$.
Similarly, since $Y$ is complete to $R$, some bag contains $Y$ or $R$.
If a bag contains $R$, then $n=|R|\leq K=\ell+r$, and hence $s=n-\ell\leq r$.
In this case, any set of $s$ vertices of $G$ satisfies the required independence bound.
We may therefore assume that some bag contains $Y$.
The set of nodes
$$
    T_Y:=\bigcap_{y\in Y}V(T_y)
$$
is consequently nonempty and induces a connected subtree of $T$.
Let $t_0$ be its unique node closest to $t_G$.
In particular, $Y\subseteq B_{t_0}$.

For every $v\in V(G)$, the subtree $T_{p_v}$ intersects every $T_y$ with $y\in Y$, because $p_v$ is adjacent to every vertex of $Y$.
Since the subtrees $T_y$ have a common node, the Helly property implies that $T_{p_v}$ intersects $T_Y$.
Moreover, $T_v$ and $T_{p_v}$ intersect because $vp_v$ is an edge.
Their union is therefore connected, contains $t_G$, and intersects $T_Y$.
Consequently, this union contains $t_0$.
Thus, $B_{t_0}$ contains at least one of $v$ and $p_v$ for every $v\in V(G)$.

Set $S_0=B_{t_0}\cap V(G)$, and we prove that 
\begin{equation}\label{eq:ineqAlpha}
\alpha(G[S_0])\leq \min(r, r-s+|S_0|).
\end{equation}
Since $Y$ is independent and anticomplete to $V(G)$, we have $\alpha(H[B_{t_0}]) \geq \ell+\alpha(G[S_0])$. Combining this inequality with $\alpha(H[B_{t_0}])\leq K$ leads to $\alpha(G[S_0]) \leq r$.

For every $v\in V(G)\setminus S_0$, it holds $p_v\in B_{t_0}$ since we proved that $B_{t_0}$ must contain one vertex in $\{v,p_v\}$. These vertices form an independent set anticomplete to $S_0$, and hence $\alpha(H[B_{t_0}]) \geq n-|S_0|+\alpha(G[S_0])$. Combining again this inequality with $\alpha(H[B_{t_0}])\leq K$ leads to $\alpha(G[S_0]) \leq r-s+|S_0|$. It proves~(\ref{eq:ineqAlpha}).

We distinguish two cases.
\begin{itemize}
    \item If $|S_0|\geq s$, any $s$-vertex subset of $S_0$ has independence number at most $r$ since $\alpha(G[S_0])\leq r$ by~(\ref{eq:ineqAlpha}).
    \item Otherwise, extend $S_0$ arbitrarily to a set $S\subseteq V(G)$ of size $s$. Then, $\alpha(G[S]) \leq \alpha(G[S_0]) +(s-|S_0|) \leq r$ by~(\ref{eq:ineqAlpha}).
\end{itemize}
In either case, the source instance is positive.
This completes the proof.
\end{proof}

\section{Domination and covering by balls}
\label{sec:domination}

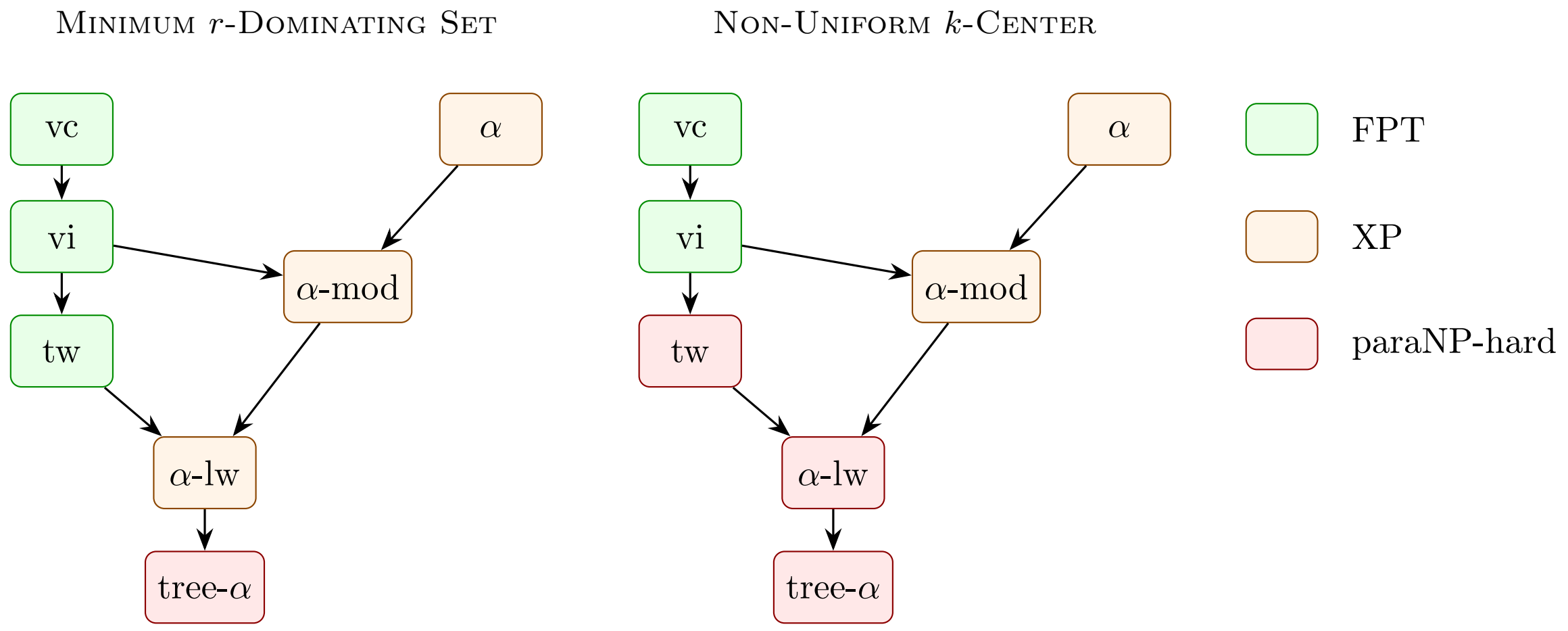
\begin{figure}[tbp]
\centering
\begin{tikzpicture}[
     param/.style={draw=black!65,rounded corners=3pt,fill=black!3,minimum width=10mm,minimum height=7mm,font=\normalsize},
     FPT/.style={param,fill=green!9,draw=green!55!black},
     XP/.style={param,fill=orange!9,draw=orange!55!black},
     NPHard/.style={param,fill=red!9,draw=red!55!black},
     arr/.style={-{Stealth[length=2.2mm]},semithick},
     lab/.style={font=\scriptsize,fill=white,inner sep=2pt},
     scale=0.7]
    \begin{scope}
        \node[FPT] (vc) at (-3,0) {$\vc$};
        \node[XP] (alpha) at (3,0) {$\alpha$};
        \node[FPT] (vi) at (-3,-1.5) {$\vi$};
        \node[FPT] (tw) at (-3,-3.1) {$\tw$};
        \node[XP] (amod) at (1,-2.2) {$\amod$};
        \node[XP] (alw) at (-1,-4.8) {$\alw$};
        \node[NPHard] (ta) at (-1,-6.4) {$\ta$};
        \draw[arr] (vc)-- (vi);
        \draw[arr] (vi)-- (tw);
        \draw[arr] (vi)--(amod);
        \draw[arr] (alpha)-- (amod);
        \draw[arr] (tw)-- (alw);
        \draw[arr] (amod)-- (alw);
        \draw[arr] (alw)-- (ta);
        
        \node[draw = none] at (0,1.5) {\small \textsc{Minimum $r$-Dominating Set}};
    \end{scope}

    \begin{scope}[xshift = 250]
        \node[FPT] (vc) at (-3,0) {$\vc$};
        \node[XP] (alpha) at (3,0) {$\alpha$};
        \node[FPT] (vi) at (-3,-1.5) {$\vi$};
        \node[NPHard] (tw) at (-3,-3.1) {$\tw$};
        \node[XP] (amod) at (1,-2.2) {$\amod$};
        \node[NPHard] (alw) at (-1,-4.8) {$\alw$};
        \node[NPHard] (ta) at (-1,-6.4) {$\ta$};
        \draw[arr] (vc)-- (vi);
        \draw[arr] (vi)-- (tw);
        \draw[arr] (vi)--(amod);
        \draw[arr] (alpha)-- (amod);
        \draw[arr] (tw)-- (alw);
        \draw[arr] (amod)-- (alw);
        \draw[arr] (alw)-- (ta);
        
        \node[draw = none] at (0,1.5) {\small \textsc{Non-Uniform $k$-Center}};
    \end{scope}

    \begin{scope}[xshift = 400]
        \node[FPT, minimum width=7mm,minimum height=5mm] () at (0,0) {};
        \node[anchor=west] () at (0.8,0) {FPT};
        \node[XP, minimum width=7mm,minimum height=5mm] () at (0,-1.5) {};
        \node[anchor=west] () at (0.8,-1.5) {XP};
        \node[NPHard, minimum width=7mm,minimum height=5mm] () at (0,-3) {};
        \node[anchor=west] () at (0.8,-3) {paraNP-hard};
    \end{scope}
\end{tikzpicture}
\caption{Parameterized complexity landscape for the \textsc{Minimum $r$-Dominating Set} and \textsc{Non-Uniform $k$-Center} problems.}
\label{fig:XPcomplexity}
\end{figure}

This section is dedicated to the proof of Theorem~\ref{thm:intro-covering}, which exhibits XP running times for domination problems parameterized by the $\alpha$-modulator number and the $\alpha$-leaf width. A dominating set covers a graph by balls of radius one. Allowing a common radius $r$ gives the distance-domination problem, while prescribing a collection of possibly different radii leads to \textnormal{\textsc{Non-Uniform $k$-Center}}. We first show that a common radius admits an XP algorithm parameterized by $\alpha$-leaf width, even when the radius is part of the input. We then turn to non-uniform radii, for which the available balls must additionally be distributed among the different parts of the graph. The complexity landscape is illustrated in Figure~\ref{fig:XPcomplexity}.

\smallskip

In this section, we use extensively the notion of \emph{distance} in a graph $G$. Given a graph $G$ and two vertices $u,v\in V(G)$, we denote by $\dist_G(u,v)$ the length (in number of edges) of a shortest path from $u$ to $v$ in $G$. Given a subset $U\subseteq V(G)$, we denote $\dist_G(v,U) = \min_{u\in U} d_G(v,u)$. For an integer $r\geq 0$ and a vertex $v\in V(G)$, we write $B_G(v,r)$ for the \emph{ball at radius $r$ around $v$ in $G$}, that is the set of vertices $u\in V(G)$ such that $\dist_G(v,u) \leq r$.

\subsection{\texorpdfstring{Minimum $r$-Dominating Set}{Minimum r-Dominating Set}}
\label{subsec:r-domination}
For a graph $G$, a set $D\subseteq V(G)$ is \emph{$r$-dominating} if every vertex of $G$ has distance at most $r$ from $D$. Distances between different connected components are infinite. We consider the following decision version.

\problemdef{Minimum $r$-Dominating Set}{
A graph $G$, a positive integer $r$, and a nonnegative integer $k$.
}{
Does there exist an $r$-dominating set $D\subseteq V(G)$ with $|D|\leq k$?
}

For $r=1$, this is \textnormal{\textsc{Minimum Dominating Set}}. For fixed $r$, distance domination is expressible in monadic second-order logic, and the optimization version of Courcelle's theorem gives fixed-parameter tractability with respect to treewidth. Borradaile and Le~\cite{BorradaileLe2017} give a more explicit distance-labeling dynamic program with running time $O^*((2r+1)^{\tw(G)})$. When $r$ is part of the input, its dependence on $r$ cannot be absorbed into a function of treewidth alone. We use the same distance-labeling principle on the small bags of an $\alpha$-leaf decomposition. The additional ingredient is an enumeration procedure at a leaf interface, which will use the following lemma.

\begin{lemma}\label{lem:leaf-r-centers}
Let $r\geq1$, and let $B\subseteq L\subseteq V(G)$ satisfy
$N_G(L\setminus B)\subseteq B$. Every minimum $r$-dominating set $D$ of $G$ satisfies $|D\cap L|\leq\alpha(G[L])+|B|$.
\end{lemma}
\begin{proof}
Put $I=L\setminus B$ and $D_L=D\cap L$. Let $S$ be any minimum $r$-dominating set of $G[I]$. Since every maximal independent set is also a dominating set, it holds $|S|\leq \alpha(G[I]) \leq \alpha(G[L])$. Consider the set $D' = (D\setminus L) \cup B \cup S$, and we prove that $D'$ is an $r$-dominating set of $G$.

Any vertex $v\in L$ is either in $B$, or dominated by $S$. Let $v\in V(G)\setminus L$ be a vertex. If $v$ is at distance at most $r$ from a vertex of $D\setminus L$, then it is still $r$-dominated by $D'$ since $D'\setminus L = D\setminus L$. Otherwise, there exists $u\in D\cap L$ such that $\dist_G(u,v) \leq r$. Since $B$ separates $I$ from $v$, it follows that there exists a vertex $b\in B$ at distance at most $r$ from $v$. Therefore $v$ is $r$-dominated by $B$, and therefore by $D'$ as well.

By minimality of $D$, we have $|D'|\geq |D|$, and since $D\setminus  L=D'\setminus L$ leads to $|D\cap L|\leq \alpha(G[L]) + |B|$.
\end{proof}

\begin{theorem}\label{thm:r-domination-alw}
\textnormal{\textsc{Minimum $r$-Dominating Set}} can be solved in time
$n^{O(\alw(G))}$ on $n$-vertex graphs, even when $r$ is part of the input. A minimum $r$-dominating set can be constructed within the same bound.
\end{theorem}
\begin{proof}
The empty graph is immediate. Suppose $G$ is nonempty, put $w=\alw(G)\geq1$, and compute a nice $\alpha$-leaf decomposition using the algorithm of Theorem~\ref{thm:XP-recognition} and Lemma~\ref{lem:nice}. Since every finite graph distance is at most $n-1$, we may replace $r$ by $\min\{r,n\}$.

We describe the dynamic program explicitly. An $r$-dominating set can be represented by a labeling $d:V(G)\to\{0,\ldots,r\}$ satisfying
\begin{empheq}[left=\empheqlbrace]{align}
    |d(x)-d(y)|
    \leq 1
    &&\text{for every }xy\in E(G),
    \label{eq:label-lipschitz}\\
    d(x)>0
    \implies \exists y\in N_G(x),d(y)=d(x)-1
    &&\text{for every }x\in V(G).
    \label{eq:label-support}
\end{empheq}

The vertices of label zero form an $r$-dominating set: repeatedly following a neighbor of smaller label reaches one within at most $r$ steps. Conversely, for any $r$-dominating set $D$, the labels $d(x)=\operatorname{dist}_G(x,D)$ satisfy both conditions and have zero set exactly $D$.

For an internal node $t$, let $V_t$ be the union of the bags in its rooted subtree and put $G_t=G[V_t]$. A \emph{state} is a pair $(d,Q)$, where $d:X_t\to\{0,\ldots,r\}$ and $Q\subseteq\{x\in X_t:d(x)>0\}$. Vertices in $Q$ are required to have a supporting neighbor of label one smaller in $G_t$. Vertices outside $Q$ may also have such a neighbor; their support is not required yet. The table entry $A_t[d,Q]$ is the minimum number of zero labels in a labeling $\widehat d:V_t\to\{0,\ldots,r\}$ extending $d$ such that:
\begin{enumerate}
\item condition~\eqref{eq:label-lipschitz} holds on every edge of $G_t$;
\item every positive-labeled vertex in $(V_t\setminus X_t)\cup Q$ has a neighbor of label one smaller in $G_t$;
\item for every leaf interface below or at $t$, at most $2w$ vertices of its interior have label zero.
\end{enumerate}
An infeasible entry has value $+\infty$. The third condition restricts the enumerated solutions, but Lemma~\ref{lem:leaf-r-centers} ensures that every global minimum solution satisfies it. Each boundary vertex has one zero-label state and two statuses for each positive label, giving at most $(2r+1)^{|X_t|}\leq(2n+1)^w$ states.

\paragraph{Transitions at internal bags.}
At an \emph{introduce node} $t$ with child $s$ and $X_t=X_s\cup\{v\}$, the vertex $v$ has no neighbor in $V_s\setminus X_s$. Check~\eqref{eq:label-lipschitz} on its edges to $X_s$. If $v\in Q$, require a neighbor $x\in X_s$ with $d(x)=d(v)-1$. Put
$$
Q'=(Q\cap X_s)\setminus
\{x\in X_s:xv\in E(G),\ d(v)=d(x)-1\}.
$$
Then $A_t[d,Q]=A_s[d|_{X_s},Q']+\mathbf 1_{\{d(v)=0\}}$, provided the checks succeed, and $+\infty$ otherwise.

At a \emph{forget node} $t$ with child $s$ and $X_s=X_t\cup\{v\}$, minimize over all labels $a\in\{0,\ldots,r\}$ for $v$, using the child state
$$
(d\cup\{v\mapsto a\},\ Q\cup Q_v),\qquad
Q_v=\begin{cases}\{v\},&a>0,\\ \emptyset,&a=0.\end{cases}
$$
No cost is added, because zero labels are already counted in the child. A vertex being forgotten has no neighbor outside $V_s$, so its support must already be present.

At a \emph{join node} $t$ with children $s_1,s_2$ and the same bag, use
$$
A_t[d,Q]=\min_{Q_1\cup Q_2=Q}
\left(A_{s_1}[d,Q_1]+A_{s_2}[d,Q_2]
-|d^{-1}(0)|\right).
$$
The interiors of the two child subgraphs are disjoint and nonadjacent. A required boundary vertex must obtain support in at least one child, and the subtraction corrects the double counting of selected boundary vertices.

These transitions preserve the stated invariant in both directions. Combining child labelings gives a feasible parent labeling because they agree on the shared boundary. Conversely, restricting any feasible parent labeling gives the required child labelings, assigning each required support at a join to a child containing a supporting neighbor. 

\paragraph{Leaf-interface initialization.}
Let $t$ be a leaf-interface node with $X_t=B$, leaf child bag $L$, and interior $I=L\setminus B$. Here $V_t=L$. For a state $(d,Q)$, enumerate all $U\subseteq I$ with $|U|\leq2w$, representing the zero-labeled interior vertices. We show that the existence of an extension with precisely these zeros can be checked in polynomial time.

For each $x\in L$, compute
\begin{equation}\label{eq:leaf-label-extension}
\delta(x)=\min\left\{
\operatorname{dist}_{G[L]}(x,U),\quad
\min_{b\in B}\bigl(d(b)+\operatorname{dist}_{G[L]}(x,b)\bigr)
\right\}.
\end{equation}
Accept this choice of $U$ precisely when
\begin{enumerate}
\item $\delta(x)\leq r$ for every $x\in L$;
\item $\delta(b)=d(b)$ for every $b\in B$;
\item every $b\in Q$ has a neighbor $y\in L$ with $\delta(y)=d(b)-1$.
\end{enumerate}
For an accepted choice, the cost is $|U|+|d^{-1}(0)|$. Minimize over these choices to obtain $A_t[d,Q]$.

For soundness, $\delta$ is the distance from (weighted) sources: each vertex of $U$ is a source of value zero, and each $b\in B$ is a source of value $d(b)$. It satisfies~\eqref{eq:label-lipschitz}. Every vertex $x\in I\setminus U$ with finite positive label has a neighbor of label one smaller along a minimizing path in~\eqref{eq:leaf-label-extension}. Its zero set is exactly $U\cup d^{-1}(0)$. The three checks therefore ensure the table invariant.

For completeness, suppose $\widehat d$ is any feasible extension with interior zero set $U$. Condition~(\ref{eq:label-lipschitz}) implies $\widehat d(x)\leq\delta(x)$ for every $x\in L$. For the reverse inequality, start at an interior vertex with positive label and follow supporting neighbors of decreasing label until reaching either a zero-labeled vertex or a boundary vertex. This supplies a path appearing in~\eqref{eq:leaf-label-extension} whose source value plus length equals $\widehat d(x)$. Thus $\delta(x)\leq\widehat d(x)$ on the interior. On the boundary, the source at $b$ gives $\delta(b)\leq d(b)=\widehat d(b)$. Hence $\delta=\widehat d$ everywhere, and all three checks succeed. This proves that initialization is exact for the restricted invariant.

\paragraph{Correctness and running time.}
At the empty root, the table entry gives the minimum size of an $r$-dominating set satisfying the leaf-interior restrictions. Every feasible root labeling yields an $r$-dominating set by~\eqref{eq:label-support}. Conversely, take a global minimum solution $D$ and label vertices by their distances to $D$. Lemma~\ref{lem:leaf-r-centers} gives at most $\alpha(G[L])+|B|\leq2w$ selected vertices in every leaf interior. Thus its labeling is allowed by the dynamic program, and the root value is the unrestricted optimum.

All small-bag tables have $n^{O(w)}$ entries. Enumerating compatible child states also takes $n^{O(w)}$ time per node. At an interface there are $n^{O(w)}$ choices of $U$ per state, and each choice is checked by polynomial-time shortest-path computations and the three tests above. The recognition and normalization procedures supply polynomially many nodes in $n^{O(w)}$ time. The total running time is therefore $n^{O(w)}$. Storing successful transitions and interface choices reconstructs a minimum solution.
\end{proof}

We next show that the XP dependence cannot be replaced by fixed-parameter tractability under the usual assumption $\mathrm{FPT}\neq\mathrm{W[2]}$. The obstruction already appears for radius one and for the stronger parameter $\alpha(G)$. We use the following version of \textnormal{\textsc{Red-Blue Dominating Set}}.

\paraproblemdef{Red-Blue Dominating Set}{k}{
A graph $G=(R\sqcup B,E)$, where both $R$ and $B$ induce cliques, and a nonnegative integer $k$.
}{
Does there exist $D\subseteq R$ with $|D|\leq k$ such that every vertex of $B$ has a neighbor in $D$?
}
This problem is W[2]-hard parameterized by $k$. Indeed, the bipartite version is the incidence formulation of \textnormal{\textsc{Set Cover}} parameterized by its solution size~\cite{Cygan}, and adding the edges within $R$ and $B$ does not change the answer.

\begin{theorem}\label{thm:domination-alpha-hard}
\textnormal{\textsc{Minimum Dominating Set}} is W[2]-hard parameterized by the independence number. Consequently, \textnormal{\textsc{Minimum $r$-Dominating Set}} is W[2]-hard parameterized by $\alpha(G)$, $\amod(G)$, or $\alw(G)$, even when $r=1$.
\end{theorem}
\begin{proof}
Reduce from \textnormal{\textsc{Red-Blue Dominating Set}}. We may assume $R,B\neq\emptyset$, $k\geq1$, and $k\leq|R|$: the excluded cases are polynomial-time decidable, and a larger budget can be capped at $|R|$.

Given $(G=(R\sqcup B,E),k)$, construct $H$ with one copy of $B$, $k$ copies $R_1,\ldots,R_k$ of $R$, and additional vertices $v_1,\ldots,v_k$. Keep $B$ and each $R_i$ as cliques. Between $R_i$ and $B$, reproduce the edges between $R$ and $B$ in $G$. Make $v_i$ adjacent exactly to all vertices of $R_i$. Add no other edges. The sets $B$ and $R_i\cup\{v_i\}$ for $1\leq i\leq k$ partition $V(H)$ into $k+1$ cliques. Hence $\alpha(H)\leq k+1$.

If $G$ has a red-blue dominating set of size at most $k$, list its vertices as $u_1,\ldots,u_k$, allowing repetitions. For each $i$, select the copy of $u_i$ in $R_i$. These $k$ vertices dominate every clique $R_i\cup\{v_i\}$, and they dominate $B$ by the source solution. Thus $H$ has a dominating set of size at most $k$.

Conversely, let $D'$ be a dominating set of $H$ with $|D'|\leq k$. Each $v_i$ must be dominated from its closed neighborhood $R_i\cup\{v_i\}$. These $k$ sets are pairwise disjoint, so $D'$ contains exactly one vertex from each and none from $B$. Let $D\subseteq R$ consist of the original vertices represented by $D'\cap\bigcup_iR_i$. Then $|D|\leq k$. Since the vertices $v_i$ have no neighbors in $B$, $D'$ ensures the domination of $B$ in $H$. Therefore $D$ dominates $B$ in $G$.

The construction is polynomial and its output parameter is at most $k+1$, proving W[2]-hardness parameterized by independence number. The same reduction gives the remaining claims because $\amod(H)\leq\alpha(H)$ and $\alw(H)\leq\alpha(H)$, and radius one is a special case.
\end{proof}

\subsection{\texorpdfstring{Non-Uniform $k$-Center}{Non-Uniform k-Center}}
\label{subsec:non-uniform-k-center}

We now consider a generalization of distance domination in which
the balls may have different radii. Whereas \textsc{Minimum
$r$-Dominating Set} asks whether a graph can be covered by a prescribed
number of balls of a common radius, the following problem allows
each ball to have its own radius.

\problemdef{Non-Uniform $k$-Center}{
    A graph $G$ and nonnegative integers $r_1,\ldots,r_k$.
}{
    Do there exist vertices $v_1,\ldots,v_k\in V(G)$ such that
    \[
        V(G)=\bigcup_{i=1}^{k} B_G(v_i,r_i)?
    \]
}

The optimization version of \textsc{Non-Uniform $k$-Center}, which asks to minimize a common dilation of the prescribed radii in a finite metric space, was introduced by Chakrabarty, Goyal, and Krishnaswamy~\cite{ChakrabartyGK2016}. Our formulation is its feasibility version on graph distances. It also includes \textsc{Graph Burning}: deciding whether the burning number of $G$ is at most $k$ is equivalent to covering $G$ with balls of radii $0,1,\ldots,k-1$. Bessy et al.~\cite{BessyBJRR2017} proved that this problem is NP-complete even on trees of maximum degree three. Consequently, \textsc{Non-Uniform $k$-Center} is NP-complete on this class and admits no XP algorithm parameterized by $\alw$, unless $\mathrm{P}=\mathrm{NP}$, since trees have $\alpha$-leaf width at most two.

We show that this problem admits an XP algorithm parameterized by
the $\alpha$-modulator number. The main observation is that, after
guessing at most one ball for each vertex of a modulator, the
remaining coverage requirements can be handled independently
inside the components outside the modulator. The balls available
to these components are then allocated by dynamic programming.

\begin{theorem}
\label{thm:non-uniform-k-center-amod}
    \textsc{Non-Uniform $k$-Center} can be solved in time
    $n^{O(\amod(G))}$ on nonempty $n$-vertex graphs.
\end{theorem}

\begin{proof}
Let $a=\amod(G)$. Let $S\subseteq V(G)$ be a set such that $|S|\leq a$ and $\alpha(G[C])\leq a$ for every component $C\in \cc (G-S)$.
Such a set can be found in time $n^{O(a)}$. We may assume that $1\leq k<n$, since the instance is negative when $k=0$ and positive when $k\geq n$. We may also replace every
radius by its minimum with $n$, since this does not change any ball in $G$.

We first establish a localization property: after guessing one ball for each vertex of $S$, the remaining coverage requirements can be handled separately within the components of $G-S$, each of which has bounded independence number. Distances between vertices in different connected components are understood to be infinite.

\begin{claim}
\label{claim:non-uniform-localization}
Suppose that $(v_i^*,r_i)_{i=1}^{k}$ is a solution. For each
$s\in S$, choose an index $i(s)$ maximizing $r_i-d_G(v_i^*,s)$, and let
$$
    B=\bigcup_{s\in S} B_G(v_{i(s)}^*,r_{i(s)}).
$$
Then $S\subseteq B$. Moreover, for every component $C \in \cc(G-S)$,
every vertex $v\in C\setminus B$, and every index $i$ such that
$v\in B_G(v_i^*,r_i)$, we have $v_i^*\in C$ and $d_{G[C]}(v_i^*,v)=d_G(v_i^*,v)\leq r_i$.
\end{claim}

\begin{claimproof}
Every vertex $s\in S$ is covered by some ball of the solution.
Hence the maximum defining $i(s)$ is nonnegative, and the chosen
ball covers $s$.

Let $v\in C\setminus B$ be covered by the ball with index $i$,
and let $P$ be a shortest path from $v_i^*$ to $v$. Suppose that
$P$ contains a vertex $s\in S$. Since $P$ is a shortest path,
$$
    d_G(v_i^*,s)+d_G(s,v)
    =d_G(v_i^*,v)
    \leq r_i.
$$
By the choice of $i(s)$,
$$
    r_{i(s)}-d_G(v_{i(s)}^*,s)
    \geq r_i-d_G(v_i^*,s)
    \geq d_G(s,v).
$$
The triangle inequality therefore gives
$$
    d_G(v_{i(s)}^*,v)
    \leq d_G(v_{i(s)}^*,s)+d_G(s,v)
    \leq r_{i(s)}.
$$
This contradicts $v\notin B$. Thus $P$ avoids $S$ and lies entirely in $C$. In particular, $v_i^*\in C$, and $P$ witnesses the asserted equality of distances.
\end{claimproof}

We enumerate, for every $s\in S$, an index $i(s)\in[k]$ and a center for the corresponding ball. Whenever the same index is chosen more than once, we require its guessed center to be the same. There are at most $(nk)^{|S|}=n^{O(a)}$ such guesses.

Fix one guess. Let $I=\{i(s):s\in S\}$, and let $B$ be the union of the guessed balls, computed using distances in $G$. We discard the guess if $S\not\subseteq B$. Otherwise, we reserve the balls indexed by $I$ and remove their indices from the list of available balls.
Let $C_1,\ldots,C_T$ be the components of $G-S$, and consider $R_t=C_t\setminus B$ for every $1\leq t \leq T$. For each component, our remaining task is to cover $R_t$ using balls centered in $C_t$, with distances measured in $G[C_t]$. We retain all vertices of $C_t$, including those already covered by the guessed balls. Such vertices may still be used as centers or as internal vertices of paths.
For the guess supplied by Claim~\ref{claim:non-uniform-localization}, these local tasks admit a simultaneous solution using the remaining balls. Indeed, any ball covering a vertex outside $B$ has its center in the same component, and its coverage of that vertex is witnessed by a path inside the component. Conversely, any solution to the local tasks extends to a solution in $G$, because $B_{G[C_t]}(x,r)\subseteq B_G(x,r)$ for every $x\in C_t$ and every $r\geq 0$.

We next bound the number of relevant radius types. Since $\alpha(G[C_t])\leq a$, every shortest path in $G[C_t]$ has at most $2a$ vertices: a shortest path is induced, and an induced path on $2a+1$ vertices contains an independent set of size $a+1$. Consequently, $\operatorname{diam}(G[C_t])\leq 2a-1$.
Thus replacing each remaining radius $r_i$ by $\widehat r_i=\min\{r_i,2a\}$ does not change its possible coverage inside any component.
For $0\leq j\leq 2a$, let $m_j$ denote the number of remaining balls with capped radius $j$. The following observation bounds the number of positive-radius balls that must be considered in a component. 

\begin{claim}
\label{claim:non-uniform-few-local-balls}
If the local covering tasks admit a simultaneous solution, then they admit one using at most $a$ positive-radius balls in each component.
\end{claim}

\begin{claimproof}
Consider a component $C_t$ assigned more than $a$
positive-radius balls. Let $J_t$ be a maximal independent set of
$G[C_t]$. Then $|J_t|\leq a$, and $J_t$ is a dominating set of
$G[C_t]$.

Choose $|J_t|$ of the positive-radius balls assigned to $C_t$
and move their centers to the vertices of $J_t$. These balls
cover all of $C_t$, since each has radius at least one.
All other balls assigned to this component can be left unused.
\end{claimproof}

For every $t\in[T]$, we compute a set $\mathcal F_t$ of resource vectors $(b_0,b_1,\ldots,b_{2a})$. To construct $\mathcal F_t$, enumerate all lists of at most $a$ positive-radius balls with centers in $C_t$ and radii in $\{1,\ldots,2a\}$. Repeated centers are allowed. For each such list $\mathcal L$, let $b_j$ be the number of its balls of radius $j$, for $1\leq j\leq 2a$, and set
$$
    b_0=
    \left|
        R_t\setminus
        \bigcup_{(x,\rho)\in\mathcal L}
        B_{G[C_t]}(x,\rho)
    \right|.
$$
We insert $(b_0,\ldots,b_{2a})$ into $\mathcal F_t$, unless
$b_j>m_j$ for some $j$.

The interpretation is that the positive-radius balls in $\mathcal L$, together with one radius-zero ball centered at each uncovered vertex of $R_t$, cover all of $R_t$. The empty list is also considered. Since at most $a$ centers and their radii are enumerated, $\mathcal F_t$ can be computed in time $n^{O(a)}$, and its size is at most $n^{O(a)}$.

We use dynamic programming to allocate the available balls among the components. For $0\leq t\leq T$ and
$$
    \mathbf q=(q_0,\ldots,q_{2a})
    \in\prod_{j=0}^{2a}\{0,\ldots,m_j\},
$$
let $\mathrm{Tab}_t[\mathbf q]$ be true precisely when there exist vectors $\mathbf b^1\in\mathcal F_1,\ldots,\mathbf b^t\in\mathcal F_t$ whose sum is $\mathbf q$.

We initialize $\mathrm{Tab}_0[\mathbf 0]=\mathrm{true}$ and set all other entries to false. For $1\leq t\leq T$, the recurrence is
$$
    \mathrm{Tab}_t[\mathbf q]
    =
    \bigvee_{\substack{
        \mathbf b\in\mathcal F_t\\
        \mathbf b\leq\mathbf q
    }}
    \mathrm{Tab}_{t-1}[\mathbf q-\mathbf b],
$$
where inequalities between vectors are coordinatewise. We accept the guess if some entry of $\mathrm{Tab}_T$ is true, and accept the instance if some guess is accepted. We verify both directions of correctness.

\smallskip
\noindent\emph{Completeness.}
Suppose that the instance has a solution, and consider the guess specified in Claim~\ref{claim:non-uniform-localization}. The guessed balls cover $S$, so this guess is not discarded. Every vertex of $R_t$ is covered by an unreserved ball centered in $C_t$, using a path contained in $C_t$. Thus the remaining balls can be assigned to the components containing their centers to solve all the local tasks; balls centered in $S$ can be left unused.

Capping the remaining radii at $2a$ preserves this local coverage. By Claim~\ref{claim:non-uniform-few-local-balls}, we may assume that each component uses at most $a$ positive-radius balls. Fix these positive-radius balls in each component. Every target vertex that they fail to cover must be covered by a radius-zero ball. Hence the number of such vertices is at most the number of radius-zero balls assigned to that component.

The corresponding enumeration therefore produces a vector in $\mathcal F_t$ for every $t$, and the sum of these vectors is coordinatewise at most $(m_0,\ldots,m_{2a})$. The dynamic program accepts.

\smallskip
\noindent\emph{Soundness.}
Suppose that the dynamic program accepts a guess. Its accepting entry provides a vector from each $\mathcal F_t$ such that the total number of balls used of each capped radius $j$ is at most $m_j$. By construction of $\mathcal F_t$, these vectors have witnesses covering every $R_t$ inside $G[C_t]$.

Assign distinct available indices of each capped radius to the corresponding witness balls. Each original radius is at least its capped radius, and distances in $G$ are no larger than distances in $G[C_t]$. Consequently, the original balls with these centers cover all the sets $R_t$ in $G$.

Together with the reserved guessed balls, they cover
$$
    B\cup\bigcup_{t=1}^{T}R_t=V(G).
$$
Any unused indices can be assigned arbitrary centers. Thus the original instance is positive.

\smallskip
Finally, there are at most $n^{O(a)}$ guesses. For each guess, all sets $\mathcal F_t$ can be computed in time $n^{O(a)}$. Each layer of the dynamic program has at most
$$
    \prod_{j=0}^{2a}(m_j+1)
    \leq (n+1)^{2a+1}
$$
states. Enumerating the vectors of $\mathcal F_t$ for each transition still takes total time $n^{O(a)}$. Computing the required distances and reconstructing a solution incur only
polynomial overhead. The overall running time is therefore $n^{O(a)}$, as claimed.
\end{proof}

\section{FPT problems}\label{sec:FPT}

This section is devoted to the first three cases of Theorem~\ref{thm:intro-FPT}. To design FPT algorithms, a natural approach when an $\alpha$-leaf decomposition is supplied is to combine algorithms parameterized by treewidth~\cite{Cygan} with algorithms parameterized by the independence number~\cite{Kanj,FGSS}. More precisely, algorithms for bounded independence number can be adapted to compute the tables at the leaves, while standard dynamic programming handles the internal bags. When a decomposition is not supplied, however, computing one becomes an obstacle, since this preprocessing step does not suffice to obtain FPT algorithms.

We therefore develop a framework for designing FPT algorithms that construct a decomposition and solve the problem simultaneously. We establish such algorithms for \textsc{2-Subcoloring}, \textsc{Steiner Tree}, and \textsc{Maximum List TM-Embedding}, with the pattern size included as an additional parameter for the last problem. We present this technique in Subsection~\ref{subsec:DecomposeAndSolve} and apply it
to the three problems.
\smallskip 

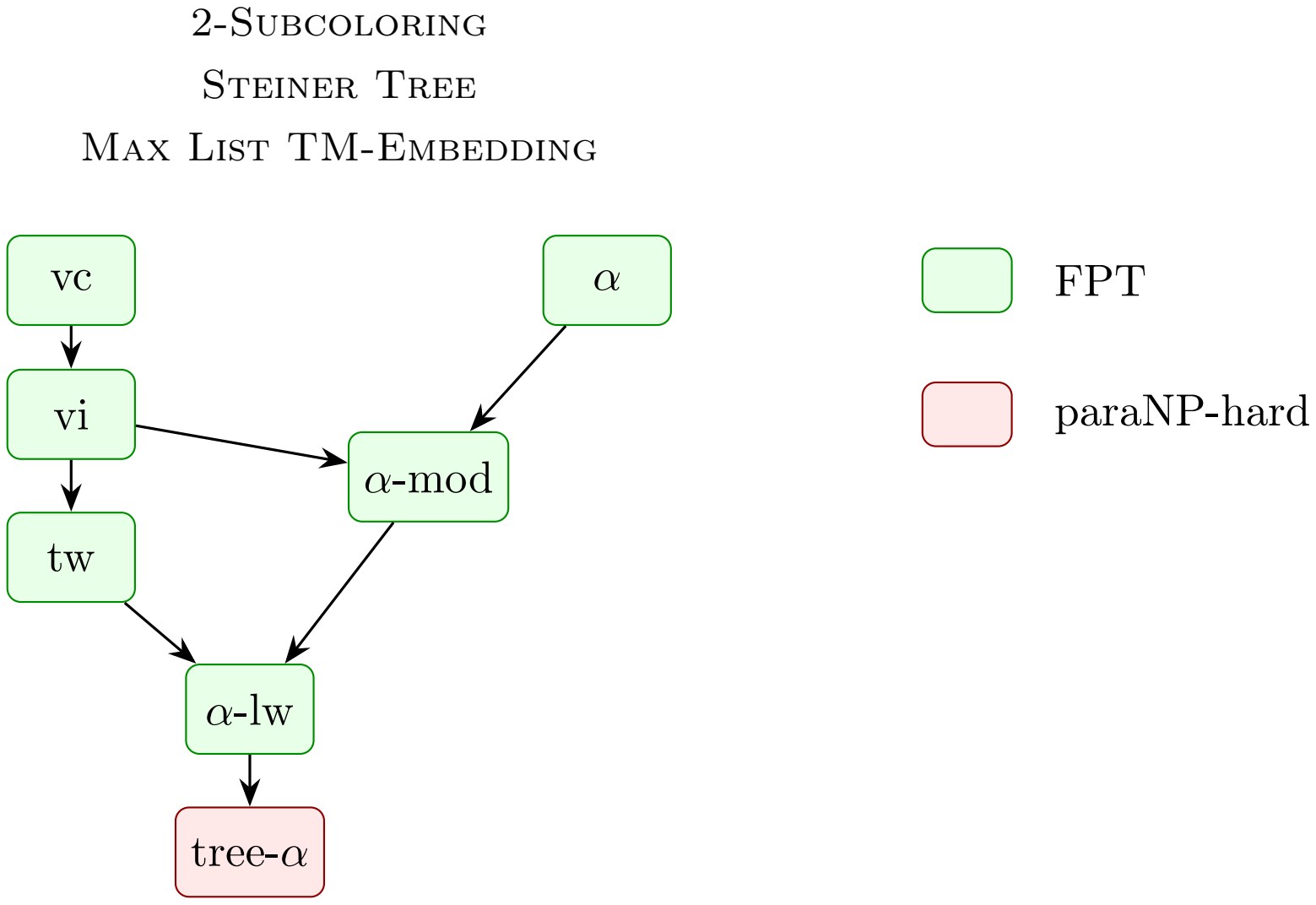
\begin{figure}[tbp]
\centering
\begin{tikzpicture}[
     param/.style={draw=black!65,rounded corners=3pt,fill=black!3,minimum width=10mm,minimum height=7mm,font=\normalsize},
     FPT/.style={param,fill=green!9,draw=green!55!black},
     XP/.style={param,fill=orange!9,draw=orange!55!black},
     NPHard/.style={param,fill=red!9,draw=red!55!black},
     arr/.style={-{Stealth[length=2.2mm]},semithick},
     lab/.style={font=\scriptsize,fill=white,inner sep=2pt},
     scale=0.7]
    \begin{scope}
        \node[FPT] (vc) at (-3,0) {$\vc$};
        \node[FPT] (alpha) at (3,0) {$\alpha$};
        \node[FPT] (vi) at (-3,-1.5) {$\vi$};
        \node[FPT] (tw) at (-3,-3.1) {$\tw$};
        \node[FPT] (amod) at (1,-2.2) {$\amod$};
        \node[FPT] (alw) at (-1,-4.8) {$\alw$};
        \node[NPHard] (ta) at (-1,-6.4) {$\ta$};
        \draw[arr] (vc)-- (vi);
        \draw[arr] (vi)-- (tw);
        \draw[arr] (vi)--(amod);
        \draw[arr] (alpha)-- (amod);
        \draw[arr] (tw)-- (alw);
        \draw[arr] (amod)-- (alw);
        \draw[arr] (alw)-- (ta);

        \node[draw = none] at (0,1.5) {\small \textsc{Max List TM-Embedding}};
        \node[draw = none] at (0,2.2) {\small \textsc{Steiner Tree}};
        \node[draw = none] at (0,2.9) {\small \textsc{2-Subcoloring}};

    \end{scope}
    \begin{scope}[xshift = 200]
        \node[FPT, minimum width=7mm,minimum height=5mm] () at (0,0) {};
        \node[anchor=west] () at (0.8,0) {FPT};
        \node[NPHard, minimum width=7mm,minimum height=5mm] () at (0,-1.5) {};
        \node[anchor=west] () at (0.8,-1.5) {paraNP-hard};
    \end{scope}
\end{tikzpicture}
\caption{Parameterized complexity landscape for \textsc{2-Subcoloring}, \textsc{Steiner Tree} and \textsc{Maximum List TM-Embedding}.}
\label{fig:FPTcomplexity}
\end{figure}

Marin and Watrigant~\cite{MW} previously established fixed-parameter tractability of \textsc{2-Subcoloring} parameterized by $\amod(G)$, assuming that a corresponding modulator is supplied as part of the input.
They also proved that \textsc{2-Subcoloring} remains NP-complete on unit disk graphs representable within a strip of bounded height~\cite{MW2025}.
Such graphs have bounded tree-independence number, as witnessed by a path decomposition obtained by sweeping the representation with a vertical line.
Moreover, \textsc{Steiner Tree} and \textsc{Hamiltonian Path} remain NP-complete on split graphs~\cite{WhiteFP1985,Muller1996}, which have tree-independence number at most one.
Since \textsc{Hamiltonian Path} is a special case of \textsc{Maximum List TM-Embedding} with a fixed pattern, the latter problem is also NP-hard on graphs of tree-independence number one.
Figure~\ref{fig:FPTcomplexity} summarizes the resulting complexity landscape.

\subsection{The decomposition and solve framework}\label{subsec:DecomposeAndSolve}

We now formalize the decompose-and-solve framework outlined in Subsection~\ref{subsec:overview-decompose-and-solve}.
We first describe the ingredients required to apply this framework to a graph problem $\Pi$, and then establish the structural and algorithmic lemmas underlying the recursive procedure.

\paragraph{High-level view.} The problems considered here share an algorithmic property that strengthens fixed-parameter tractability with respect to the independence number. More precisely, for each problem $\Pi$, we require an algorithm $\mathcal A_\Pi$ that, given an $n$-vertex graph $H$ and an integer $a$, runs in time $f(a)n^{O(1)}$ and either solves $\Pi$ on $H$, including correctly reporting that no solution exists, or certifies that $\alpha(H)>a$.
These algorithms will also help us construct a decomposition with small internal bags and correctly computed dynamic programming tables at the leaves.

Our approach builds on the recursive treewidth approximation algorithm originating in the work of Robertson and Seymour and presented in~\cite{Cygan}.
Its recursive procedure takes sets $\emptyset\neq S\subseteq W\subseteq V(H)$ and attempts to construct a tree decomposition of $H[W]$ whose root bag contains $S$. In graphs of bounded treewidth, a small separator always exists that balances the vertices of $S$. For graphs of bounded $\alpha$-leaf width, an additional possibility arises: a large proportion of $S$ may lie in a leaf bag, whose
independence number is bounded but whose cardinality may be arbitrarily large. 

To apply this strategy to a problem $\Pi$, we proceed as follows.
\begin{enumerate}
    \item \emph{Define the boundary tables.}
    Specify the information that a partial solution must retain on a boundary $S$ to allow its combination with solutions in other regions.
    The number of states must be bounded by a computable function of $|S|$ and any additional parameters of the problem.
    Establish the corresponding transitions, typically by adapting a dynamic programming algorithm for bounded treewidth.

    \item \emph{Construct a table-or-obstruction oracle.}
    Given a graph $H$, a boundary $S$, and an integer $a$, the oracle must either compute the complete boundary table or correctly certify that $\alpha(H)>a$.
    Its running time must be fixed-parameter tractable in $a+|S|$ and the additional problem parameters.
    In particular, an algorithm that merely decides $\Pi$ on graphs of bounded independence number is insufficient unless it can also handle the boundary conditions.

    \item\label{item:RecursiveProcedure} \emph{Design the recursive procedure.} Define a procedure $\texttt{DecompositionAndSolve}(W,S)$ that computes the table for the region $G[W]$ for a trial value of $k$, or correctly concludes that $\alw(G)>k$.
    Maintain a boundary of size $O(k)$ and the invariant $N_G(W\setminus S)\subseteq S$.
    The procedure follows these steps.
    \begin{enumerate}
        \item Handle regions of size $O(k)$ directly.
        Otherwise, enlarge the boundary until it reaches the chosen threshold.

        \item\label{item:SmallSeparator} Search for a small separator $Z$ balancing the boundary $S$ using Lemma~\ref{lemma:separatorfpt}.
        If one exists, recursively process the resulting regions and combine their tables on a bag containing the boundary and the separator. 

        \item\label{item:Leafcase} If no such separator exists, apply Lemma~\ref{lemma:leafseparationfpt} with the table-or-obstruction oracle.
        The lemma either certifies that $\alw(G)>k$, or extracts a region together with its complete table.
        Recursively process the remaining region and combine the two tables.

        \item Forget the auxiliary boundary vertices to obtain the table on the original boundary.
    \end{enumerate}
    Problem-specific conventions, such as retaining a distinguished vertex in every boundary or assigning shared edges to a unique subproblem, must be incorporated consistently into both the transitions and the oracle. The different steps are represented in Figure~\ref{fig:DecomposeAndSolve}.

    \item \emph{Prove correctness and bound the running time.}
    Show that the transitions preserve the meaning of the tables and that every conclusion $\alw(G)>k$ is justified.
    Bound the number of recursive calls polynomially and the work per call by a computable function of the parameters times a polynomial in the input size.
    A region returned by the oracle need not have certified bounded independence number: its complete, correct table is sufficient.

    \item \emph{Remove the need to know the parameter.}
    Try $k=1,2,\ldots$ until the procedure returns a root table, handling trivial instances separately.
    The procedure must succeed by $k=\alw(G)$, and the answer to $\Pi$ is then read from the appropriate root entry.
\end{enumerate}

\paragraph{The lemmas.} Step~\ref{item:RecursiveProcedure} relies on lemmas that allow us either to find a small balanced separator or to compute a dynamic programming table directly for a leaf region.
The next lemma establishes the structural dichotomy underlying these two outcomes in graphs of bounded $\alpha$-leaf width.

\begin{lemma}\label{lemma:SmallSepVersusLeaf}
    Let $H$ be a graph such that $\alw(H)\leq k$, and let $S\subseteq V(H)$ be nonempty. Then at least one of the following exists:
    \begin{enumerate}
        \item A set $Z\subseteq V(H)$ of size at most $k$ such
        that, for every $D\in\cc(H-Z)$, $|D\cap S|\leq |S|/2$.
        \item A separation $(A,B)$ of $H$ such that
        \begin{enumerate}
            \item $|A\cap B|\leq k$;
            \item $\alpha(H[A])\leq k$;
            \item $|S\cap(B\setminus A)|\leq |S|/2$;
            \item $A\setminus B$ is connected.
        \end{enumerate}
    \end{enumerate}
\end{lemma}

\begin{proof}
    Let $\mathcal{T}=(T,\{X_t\}_{t\in V(T)})$ be a tree decomposition of $H$ of $\alpha$-leaf width at most $k$. We may assume that every nonempty leaf bag induces a connected subgraph of $H$, even after removing the vertices of its parent bag. Indeed, let $\ell$ be a leaf whose bag is nonempty and let $p$ be its parent. Let $C_1,\ldots,C_r$ be the vertex sets of the connected components of $H[X_\ell\setminus X_p]$. Replace $\ell$ by $r$ leaves with bags $N_G[C_1],\ldots,N_G[C_r]$, each adjacent to $p$. This preserves the tree-decomposition properties and the bound of the $\alpha$-leaf width. For each vertex $v\in S$, choose an internal node $t_v$ whose bag contains $v$, if such a node exists. Otherwise, let $t_v$ be the unique leaf whose bag contains $v$. This leaf is unique by the connectedness of the bags
    containing $v$. Choose $c\in V(T)$ minimizing
    $$
        \Phi(c):=\sum_{v\in S}d_T(c,t_v).
    $$
    Thus, assigned nodes are counted with multiplicity when several vertices of $S$ are assigned to the same node. We distinguish whether $c$ is internal or a leaf.

    Suppose first that $c$ is internal, and let $Z=X_c$. Then $|Z|\leq k$. Root $T$ at $c$, and, for each node $t$, denote by $V_t$ the union of the bags in the subtree rooted at $t$, including $X_t$ itself. Suppose for a contradiction that some component $D\in\cc(H-Z)$ satisfies $|D\cap S|>|S|/2$. By the separation property of tree decompositions, there is a child $t_0$ of $c$ such that $D\subseteq V_{t_0}\setminus Z$. Every vertex of $D\cap S$ is assigned to a node in the subtree rooted at $t_0$. Hence, if $m$ denotes the number of vertices $v\in S$ whose assigned node $t_v$ lies in that subtree, then $m\geq |D\cap S|>|S|/2$. Moving from $c$ to $t_0$ decreases the distance to each
    of these $m$ assigned nodes by one and increases the
    distance to every other assigned node by one. Therefore,
    $$
        \Phi(t_0)-\Phi(c)
        =(|S|-m)-m
        =|S|-2m<0,
    $$
    contradicting the choice of $c$. Thus the first outcome holds.

    Now suppose that $c$ is a leaf, and let $p$ be its unique neighbor. Since the decomposition tree has an internal node, $p$ is internal. Set $A=X_c$ and $B=(V(H)\setminus X_c)\cup X_p$. Note that $A$ is connected since each leaf induces a connected subgraph of $H$. Every vertex of $X_c\setminus X_p$ occurs only in the bag $X_c$, and therefore has no neighbor outside $X_c$.
    Consequently, $(A,B)$ is a separation of $H$. Moreover, $A\cap B=X_c\cap X_p$, so $|A\cap B|\leq |X_p|\leq k$. Since $c$ is a leaf, we also have $\alpha(H[A])=\alpha(H[X_c])\leq k$.
    
    Suppose for a contradiction that $|S\cap(B\setminus A)|>|S|/2$.
    Since $B\setminus A=V(H)\setminus X_c$, every vertex counted on the left is assigned to a node different from $c$.
    Thus, writing $m=|\{v\in S:t_v\neq c\}|$, we have $m>|S|/2$.
    Moving from $c$ to $p$ decreases the distance to every assigned node different from $c$ by one and increases the distance to $c$ by one. Hence
    $$
        \Phi(p)-\Phi(c)=(|S|-m)-m=|S|-2m<0,
    $$
    contradicting the choice of $c$. Therefore the second outcome holds.
\end{proof}

In the next lemma, we prove that the first outcome of Lemma~\ref{lemma:SmallSepVersusLeaf} can be checked in time $2^{O(k+|S|)}\cdot n^{O(1)}$. Along the construction of the decomposition, $S$ will always have size $O(k)$, leading to a complexity of $2^{O(k)}\cdot n^{O(1)}$.

\begin{lemma}\label{lemma:separatorfpt}
    Given an $n$-vertex graph $H$, a nonempty set $S\subseteq V(H)$, and an integer $k\geq 0$, there is an algorithm running in time $2^{O(k+|S|)}n^{O(1)}$ that decides whether there exists a set $Z\subseteq V(H)$ of size at most $k$ such that $|D\cap S|\leq |S|/2$ for every $D\in\cc(H-Z)$, and returns such a set if one exists.
\end{lemma}

\begin{proof}
    The algorithm enumerates all partitions $S=S_Z\sqcup S_1\sqcup S_2\sqcup S_3$ such that $|S_Z|\leq k$ and $|S_i|\leq |S|/2$ for $i\in\{1,2,3\}$. Empty parts are allowed. Observe that, if a solution $Z$ exists, then one of these partitions satisfies $S_Z=S\cap Z$ and places vertices from different parts $S_i,S_j$ in different
    components of $H-Z$. 
    For each guessed partition, delete $S_Z$ and set $k'=k-|S_Z|$. In the resulting graph, identify all vertices of each nonempty part $S_i$ into a single vertex $s_i$. Let $H'$ be the graph obtained, and let $T=\{s_1,s_2,s_3\}$.

    Run the algorithm for \textsc{Node Multiway Cut} from~\cite{CyganPPW2013} on $H'$ with terminal set $T$ and budget $k'$. Here, the task is to delete at most $k'$ nonterminal vertices so that every component contains at most one terminal.
    If this algorithm returns a solution $Z'$, output $Z=S_Z\cup Z'$, identifying nonterminal vertices of $H'$ with their original vertices in $H$.
    Clearly, $|Z|\leq k$. Suppose that a component $D$ of $H-Z$ satisfies $|D\cap S|>|S|/2$. Since $D$ avoids $S_Z$ and each $S_i$ has size at most $|S|/2$, the component $D$ intersects two distinct parts, say $S_i$ and $S_j$. A path between these parts in $H-Z$ gives a walk between $s_i$ and $s_j$ in $H'-Z'$, contradicting the choice of $Z'$. Thus the returned set is a valid solution.

    Conversely, if a solution $Z$ exists, then for the corresponding partition, $Z\setminus S_Z$ is a feasible multiway cut in $H'$, so the algorithm accepts.

    Finally, there are at most $4^{|S|}$ guessed partitions. Each resulting graph has at most $n$ vertices, and \textsc{Node Multiway Cut} is solved in time $O^*(2^{k'})$ by~\cite{CyganPPW2013}. The total running time is therefore $4^{|S|}2^k n^{O(1)} =2^{O(k+|S|)}n^{O(1)}$.
\end{proof}

We now handle the second outcome using an oracle for detecting large independent sets. Our algorithm uses the random separation technique of Cai, Chan, and Chan~\cite{CaiCC2006}: we first describe a randomized procedure and then derandomize it using universal sets.

For integers $1\leq t\leq n$, a family $\mathcal U\subseteq\{0,1\}^n$ is \emph{$(n,t)$-universal} if, for every set $I\subseteq[n]$ of size $t$ and every assignment
$\sigma:I\rightarrow\{0,1\}$, there exists $u\in\mathcal U$ whose restriction to $I$ equals $\sigma$. Thus, viewing the vectors as red-blue colorings, the family realizes every prescribed coloring of any set of at most $t$ vertices. Naor, Schulman, and Srinivasan~\cite{NaorSS1995} gave a deterministic construction of such families of size $2^t t^{O(\log t)}\log n$, which can be enumerated in time $2^{O(t)}n^{O(1)}$. Consequently, when the success of a random coloring is guaranteed by prescribed colors on $O(k)$ vertices, we can replace random sampling by deterministic enumeration with a single-exponential dependence on $k$.

\begin{lemma}\label{lemma:leafseparationfpt}
Fix a graph problem $\Pi$ and a dynamic programming scheme with boundary tables.
Suppose that there is an algorithm $\mathcal A_\Pi$ which, given a graph $J$, a boundary $T\subseteq V(J)$, and an integer $a$, runs in time $f(a,|T|)|V(J)|^{O(1)}$ and either:
\begin{enumerate}
    \item computes the complete, correct table $\mathrm{Tab}_\Pi(J,T)$; or
    \item correctly certifies that $\alpha(J)>a$.
\end{enumerate}

Let $H$ be an $n$-vertex graph, let $k\geq 1$, and let $\emptyset\neq S\subseteq V(H)$.
Suppose that no set $Z\subseteq V(H)$ of size at most $k$ satisfies $|D\cap S|\leq |S|/2$ for every connected component $D$ of $H-Z$.

Then there is an algorithm running in time $2^{O(k+|S|)}f(2k,|S|+k)n^{O(1)}$ that either correctly concludes that $\alw(H)>k$, or returns a separation $(A,B)$ of $H$ such that:
\begin{enumerate}
    \item $|A\cap B|\leq k$;
    \item $|S\cap(B\setminus A)|\leq|S|/2$;
    \item $H[A\setminus B]$ is nonempty and connected;
\end{enumerate}
together with the complete, correct table $\mathrm{Tab}_\Pi(H[A],T)$, where $T=(S\cap A)\cup(A\cap B)$.
Here, $f$ is assumed to be nondecreasing in both arguments.
\end{lemma}
\begin{proof}
Suppose that $\alw(H)\leq k$.
By Lemma~\ref{lemma:SmallSepVersusLeaf}, there is a separation $(A,B)$ of $H$ such that $|A\cap B|\leq k$, $\alpha(H[A])\leq k$, $|S\cap(B\setminus A)|\leq |S|/2$ and $H[A\setminus B]$ is connected.
Let $Z=A\cap B$.
Since $Z$ is not a half-balanced separator of $S$, some connected component $C$ of $H-Z$ satisfies $|C\cap S|>|S|/2$.
Necessarily, $C\subseteq A\setminus B$, and since $A\setminus B$ is connected, it follows $C=A\setminus B$.
Thus, $N_H(C)\subseteq Z$ and $\alpha(H[C\cup Z])\leq k$.

We first observe that $H[C]$ has a connected dominating set $D$ of size at most $2k-1$.
Start with $D=I=\{v\}$ for an arbitrary vertex $v\in C$.
As long as $D$ does not dominate $C$, take a path $d,u,w$ in $H[C]$ with $d\in D$ and $w$ at distance two from $D$.
Add $u,w$ to $D$ and $w$ to $I$.
Throughout this construction, $D$ is connected, $I$ is independent, and $|D|=2|I|-1$.
Since $\alpha(H[C])\leq k$, the process terminates with $|D|\leq 2k-1$.

Consider a uniformly random red-blue coloring of $V(H)$.
With probability at least $2^{-(3k+|S|-1)}$, every vertex of $D\cup(C\cap S)$ is red and every vertex of $Z$ is blue.
Fix a coloring with these properties, and let $K$ be the red connected component containing $D$.
Since every vertex of $N_H(C)\subseteq Z$ is blue, we have $K\subseteq C$.
Moreover, every vertex of $C\cap S$ either belongs to $D$ or has a neighbor in $D$.
As all these vertices are red, $C\cap S\subseteq K$.
Consequently, $|K\cap S|>|S|/2$, and $K$ is the unique red connected component with this property.
Set $U=N_H[K]$.
Since $D\subseteq K$ dominates $C$, we have $C\subseteq U\subseteq C\cup Z$.
In particular, $\alpha(H[U])\leq k$.

The algorithm examines each coloring and, if there is a red connected component $K$ with $|K\cap S|>|S|/2$, sets $U=N_H[K]$.
It then seeks a set $Z'\subseteq V(H)\setminus K$ of size at most $k$ such that no vertex outside $U$ is reachable from $K$ in $H-Z'$.
Here, vertices of $K$ are undeletable, whereas vertices outside $U$ may be deleted.
This problem can be solved in polynomial time by a standard vertex-splitting maximum-flow construction.
Give the vertices of $K$ capacity $k+1$ and all other vertices capacity one.
Connect the source to the input copies of the vertices of $K$, and the output copies of the vertices outside $U$ to the sink.
All remaining arcs have capacity $k+1$.
If no separator of size at most $k$ exists, proceed to the next coloring.

For the coloring fixed above, $Z$ is a feasible separator: it is disjoint from $K$, and the component $C$ of $H-Z$ contains $K$ and is contained in $U$.
Thus, a suitable $Z'$ exists for this coloring.
Whenever such a separator $Z'$ is found, let $R$ be the set of vertices reachable from $K$ in $H-Z'$, and set $A'=R\cup Z'$ and $B'=V(H)\setminus R$.
Since $K$ is connected and disjoint from $Z'$, the graph $H[R]$ is nonempty and connected.
Moreover, $R\subseteq U$, and no edge joins $R$ to $V(H)\setminus(R\cup Z')$.
Hence $(A',B')$ is a separation satisfying:
\begin{enumerate}
    \item $A'\cap B'=Z'$, so $|A'\cap B'|\leq k$;
    \item since $K\subseteq R$ and $|K\cap S|>|S|/2$, we have $|S\cap(B'\setminus A')|\leq|S|/2$;
    \item $A'\setminus B'=R$ induces a nonempty connected graph.
\end{enumerate}
Set $T=(S\cap A')\cup Z'$, so that $|T|\leq |S|+k$.
We run $\mathcal A_\Pi$ on $(H[A'],T,2k)$.
If it computes the complete table $\mathrm{Tab}_\Pi(H[A'],T)$, we return this table together with $(A',B')$.
If it certifies that $\alpha(H[A'])>2k$, we proceed to the next coloring.

For the coloring fixed above, we have $\alpha(H[U])\leq k$.
Since $R\subseteq U$, it follows that $\alpha(H[A'])\leq\alpha(H[R])+|Z'|\leq 2k$.
Therefore, $\mathcal A_\Pi$ cannot return an independence-number certificate and must compute the complete table.
Notice that for other colorings, a returned table is still correct, even if $\alpha(H[A'])>2k$.

Finally, we derandomize the coloring step.
Let $t=\min\{n,3k+|S|\}$, and enumerate an $(n,t)$-universal family of red-blue colorings.
The prescribed colors concern only the vertices of $D\cup(C\cap S)\cup Z$, whose number is at most $3k+|S|-1$. 
If no coloring yields a separation together with its table, the preceding argument shows that $\alw(H)>k$.
Thus, the family contains a coloring with all the required properties, and such a family can be enumerated in time $2^{O(k+|S|)}n^{O(1)}$.
Each coloring requires a polynomial-time maximum-flow computation and at most one call to $\mathcal A_\Pi$, with threshold $2k$ and boundary size at most $|S|+k$.
The total running time is therefore $2^{O(k+|S|)}f(2k,|S|+k)n^{O(1)}$.

\end{proof}

\subsection{Application to \texorpdfstring{$2$-Subcoloring}{2-Subcoloring}}

We begin by defining of the considered problem.

\problemdef{2-Subcoloring}{
    A graph $G$.
}{
    Does there exist a coloring $\mu:V(G)\rightarrow\{0,1\}$ such that each color class induces a disjoint union of cliques?
}

We call the connected components of each color class its monochromatic clusters.

\paragraph{States and Oracle.} For a graph $H$ and a boundary $T\subseteq V(H)$, a state is a pair $(\mu,\mathrm{flag})$, where $\mu:T\rightarrow\{0,1\}$ is a $2$-subcoloring of $H[T]$ and $\mathrm{flag}:T\rightarrow\{0,1\}$ is constant on every monochromatic cluster of $\mu$.
A flag equal to zero forbids the corresponding cluster from containing vertices outside $T$, whereas a flag equal to one allows such vertices.
The entry $\mathrm{Tab}_{H,T}[\mu,\mathrm{flag}]$ is true if and only if $H$ admits a $2$-subcoloring extending $\mu$ in which every monochromatic cluster intersecting both $T$ and $V(H)\setminus T$ has flag one on its intersection with $T$.
There are at most $4^{|T|}$ states.

\begin{lemma}[Oracle for $2$-subcoloring]\label{lemma:OracleSubcoloring}
There exists an algorithm which, given an $n$-vertex graph $H$, a boundary $T\subseteq V(H)$, and an integer $a\geq 1$, runs in time $2^{O(a+|T|)}n^{O(1)}$ and either:
\begin{enumerate}
    \item computes the complete, correct table $\mathrm{Tab}_{H,T}$; or
    \item returns an independent set of size $a+1$ in $H$, certifying that $\alpha(H)>a$.
\end{enumerate}
In particular, if $\alpha(H)\leq a$, the algorithm necessarily computes the table.
\end{lemma}

\begin{proof}
We adapt the branching approach of Kanj et al.~\cite{Kanj} to accommodate the boundary states and to return an independent set whenever too many monochromatic clusters are created. First, greedily compute a maximal independent set $I$ of $H$. If $|I|>a$, return any $a+1$ vertices of $I$. Otherwise, $|I|\leq a$, and maximality ensures that every vertex outside $I$ has a neighbor in $I$. We process each boundary state $(\mu,\mathrm{flag})$ separately. There are at most $4^{|T|}$ such states. Fix one of them.

For every vertex $v\in V(H)\setminus T$ and every color $c\in\{0,1\}$, forbid color $c$ at $v$ if $v$ has a neighbor in a monochromatic cluster of $\mu$ of color $c$ whose flag is zero.
Together with the prescribed coloring $\mu$ on $T$, these restrictions express exactly the boundary conditions of the state.
Indeed, an interior vertex can belong to a cluster meeting $T$ only if it is adjacent to a vertex of that cluster.
Enumerate all colorings of $I\setminus T$, giving at most $2^a$ possibilities. For each possibility, start with the resulting coloring $\varphi$ of $T\cup I$. Reject this branch if $\varphi$ is not a $2$-subcoloring or violates a color restriction.

Throughout the algorithm, $\varphi$ is a $2$-subcoloring of the currently colored vertices. Whenever one color has more than $a$ monochromatic clusters, select one vertex from each of $a+1$ such clusters and return these vertices as an independent set of $H$. 
We repeatedly apply the following propagation rule. For each uncolored vertex $v$, test which colors respect its restrictions and preserve the $2$-subcoloring property when assigned to $v$. If neither color is possible, reject the branch. If exactly one color is possible, assign that color to $v$ and continue propagation.
Suppose that propagation has stopped, and let $U$ be the set of uncolored vertices. Every vertex of $U$ can receive either color. For each color $c$, such a vertex is either anticomplete to all currently colored vertices of color $c$, or complete to exactly one monochromatic cluster of color $c$ and anticomplete to the others. Moreover, every vertex of $U$ has a neighbor in the already colored set $I$. Consequently, each vertex of $U$ is adjacent either to exactly one colored cluster, or to exactly two colored clusters of different colors.
For a colored clique $Q$ of color $c$, let $U_Q$ consist of the uncolored vertices whose neighbors among the colored vertices are exactly the vertices of $Q$ (and no other clique). We apply the following branching rules, returning to propagation after every assignment.
\begin{enumerate}
    \item If some $U_Q$ contains two nonadjacent vertices $u,v$, branch by assigning color $1-c$ to $u$ or to $v$, where $c$ is the color of $Q$.
    \item If $Q$ and $Q'$ are distinct colored clusters of the same color $c$, and there are adjacent vertices $u\in U_Q$ and $v\in U_{Q'}$, branch by assigning color $1-c$ to $u$ or to $v$.
\end{enumerate}

Both rules are exhaustive. In the first rule, assigning color $c$ to both $u$ and $v$ would create a monochromatic induced path through any vertex of $Q$. In the second rule, assigning color $c$ to both vertices would create a monochromatic induced path consisting of a vertex of $Q$, followed by $u$ and $v$. Thus, every valid extension satisfies the assignment made in at least one branch.
Furthermore, each branch creates a new monochromatic cluster. Indeed, the vertex assigned color $1-c$ has no neighbor among the currently colored vertices of that color. Existing clusters cannot merge during a valid extension of the partial coloring.
Since more than $a$ clusters of either color yield an independent set certificate, the branching depth is at most $2a$. The search tree therefore has $2^{O(a)}$ nodes.

Consider a terminal branch in which neither branching rule applies.
Every set $U_Q$ is then a clique. Moreover, if $Q$ and $Q'$ have the same color and are distinct, then $U_Q$ and $U_{Q'}$ are anticomplete.
We now reduce the remaining extension problem to \textsc{2-Sat}. For each uncolored vertex $v\in U$, introduce a variable $x_v$, which is true if and only if $v$ receives color $1$.
For every pair of distinct vertices $u,v\in U$, add the following clauses:
\begin{enumerate}
    \item If $u$ and $v$ are nonadjacent and both are adjacent to the same colored cluster of color $0$, add $x_u\vee x_v$.
    If that cluster has color $1$, add $\neg x_u\vee\neg x_v$.
    \item If $u$ and $v$ are adjacent and are adjacent to distinct colored clusters of color $0$, or exactly one of them has a colored neighbor of color $0$, add $x_u\vee x_v$.
    Apply the symmetric rule for color $1$, adding $\neg x_u\vee\neg x_v$.
\end{enumerate}
Each clause forbids its two vertices from receiving the same specified color.
We claim that this formula is satisfiable if and only if $\varphi$ extends to a $2$-subcoloring satisfying the boundary conditions.

Consider a satisfying assignment and color the vertices of $U$ accordingly. Fix a color $c\in\{0,1\}$.
For every existing colored cluster $Q$ of color $c$, the vertices receiving color $c$ and adjacent to $Q$ form a clique by the first rule. Together with $Q$, they therefore form a clique.
The second rule ensures that this clique has no edge to another such clique or to a vertex of color $c$ having no colored neighbor of color $c$.
It remains to consider vertices receiving color $c$ that have no colored neighbor of color $c$. Each such vertex belongs to a set $U_Q$ for a colored cluster $Q$ of color $1-c$. Since neither branching rule applies, these sets are cliques and are pairwise anticomplete. Thus, these vertices also induce a disjoint union of cliques. Consequently, the resulting coloring is a $2$-subcoloring of $H$.
It respects the boundary conditions because all color restrictions were enforced during propagation.

Conversely, every valid extension satisfies the formula. Indeed, violating a clause of the first rule creates a monochromatic induced path through a vertex of the common colored cluster. Violating a clause of the second rule creates a monochromatic induced path consisting of $u$, $v$, and a colored vertex adjacent to exactly one of them. Therefore, the formula is satisfiable exactly when the partial coloring admits a valid extension.

If a terminal formula is satisfiable, set the table entry for $(\mu,\mathrm{flag})$ to true.
If every branch for this state is rejected or has an unsatisfiable terminal formula, set its entry to false.
If an independent set of size $a+1$ is found at any point, return it immediately instead of completing the table.

There are at most $4^{|T|}$ boundary states and at most $2^a$ initial colorings of $I\setminus T$ for each state.
Each initial coloring generates a search tree with $2^{O(a)}$ nodes.
Propagation, the search for an applicable branching rule, and the construction and solution of each \textsc{2-Sat} instance take polynomial time.
The total running time is therefore $2^{O(a+|T|)}n^{O(1)}$.
\end{proof}

\paragraph{The FPT algorithm.} We can now prove the main result using the decompose and solve technique.
\begin{theorem}
\textsc{2-Subcoloring} can be solved in time $2^{O(\alw(G))}n^{O(1)}$.
\end{theorem}

\begin{proof}
We use the decompose-and-solve approach described above, constructing a decomposition and computing its dynamic programming tables simultaneously.
When constructing a large leaf bag, we compute its table directly on its attachment set.
The algorithm does not need to certify a bound on the independence number of a leaf bag once its table has been computed correctly.

Fix an integer $k\geq 1$.
For $S\subseteq W\subseteq V(G)$, write $\mathrm{Tab}_{W,S}$ for the table $\mathrm{Tab}_{G[W],S}$.
We describe a recursive procedure $\texttt{DecomposeAndSolve}(W,S)$, maintaining $|S|\leq 3k$ and $N_G(W\setminus S)\subseteq S$.
The procedure either correctly concludes that $\alw(G)>k$, or returns a rooted tree decomposition of $G[W]$ whose root bag contains $S$, together with the complete table $\mathrm{Tab}_{W,S}$.
All internal bags have size at most $4k$, and tables for large leaf bags are maintained on attachment sets of size at most $4k$. 
If $|W|\leq 3k$, we return the single bag $W$ and compute $\mathrm{Tab}_{W,S}$ directly by enumerating all colorings of $W$ and all boundary states.
This takes time $2^{O(k)}n^{O(1)}$.
Otherwise, if $|S|<3k$, choose an arbitrary vertex $v\in W\setminus S$ and call $\texttt{DecomposeAndSolve}(W,S\cup\{v\})$.
If the recursive call reports that $\alw(G)>k$, we propagate this conclusion.
Otherwise, we retain the returned decomposition and obtain $\mathrm{Tab}_{W,S}$ by forgetting $v$ using the transition of~\cite{fiala2003graph}.

Now suppose that $|S|=3k$.
Apply Lemma~\ref{lemma:separatorfpt} to $G[W]$, $S$, and $k$, in time $2^{O(k)}n^{O(1)}$.

Suppose first that we find a set $Z\subseteq W$ of size at most $k$ such that every component $D$ of $G[W]-Z$ satisfies $|D\cap S|\leq |S|/2$.
Set $Q=S\cup Z$, and let $C_1,\ldots,C_p$ be the connected components of $G[W]-Q$.
For each $i$, put $S_i=N_G(C_i)$ and $W_i=C_i\cup S_i$.
The invariant $N_G(W\setminus S)\subseteq S$ ensures that $S_i\subseteq Q$.
Let $D_i$ be the component of $G[W]-Z$ containing $C_i$.
Then $S_i\subseteq Z\cup(S\cap D_i)$, and hence $|S_i|\leq k+3k/2<3k$.
Moreover, $N_G(W_i\setminus S_i)\subseteq S_i$, so we may recursively call $\texttt{DecomposeAndSolve}(W_i,S_i)$.
If any recursive call reports that $\alw(G)>k$, we propagate this conclusion.
Otherwise, create a root with bag $Q$ and attach the root of each returned decomposition to it.
This gives a tree decomposition of $G[W]$ whose root bag contains $S$ and has size at most $4k$.
We compute the table on $Q$ by combining the child tables using the transitions of~\cite{fiala2003graph} on tree decompositions of bounded width.

Now suppose that no such separator $Z$ exists.
Apply Lemma~\ref{lemma:leafseparationfpt} to $G[W]$ and $S$, using the table oracle of Lemma~\ref{lemma:OracleSubcoloring}.
This takes time $2^{O(k)}n^{O(1)}$.
If the lemma concludes that $\alw(G[W])>k$, then $\alw(G)>k$ by monotonicity under induced subgraphs, and we return this conclusion.
Otherwise, the lemma returns a separation $(A,B)$ of $G[W]$ such that $|A\cap B|\leq k$, $|S\cap(B\setminus A)|<|S|/2$, and $G[A\setminus B]$ is nonempty and connected.
It also returns the complete table $\mathrm{Tab}_{A,T_A}$, where $T_A=(S\cap A)\cup(A\cap B)$.
Set $Z=A\cap B$, $T_B=(S\cap B)\cup Z$, and $Q=S\cup Z$.
Then $T_A,T_B\subseteq Q$, $|Q|\leq 4k$, and $|T_B|=|S\cap(B\setminus A)|+|Z|<3k/2+k<3k$.
Moreover, $N_G(B\setminus T_B)\subseteq T_B$, because $(A,B)$ is a separation and the invariant holds for $(W,S)$.
We therefore call $\texttt{DecomposeAndSolve}(B,T_B)$.
If this call reports that $\alw(G)>k$, we propagate this conclusion.

Otherwise, create a node $r_A$ with bag $T_A$ and attach a leaf with bag $A$ to it.
The table at $r_A$ is precisely the table $\mathrm{Tab}_{A,T_A}$ returned by the lemma.
Create a new root with bag $Q$, adjacent to $r_A$ and to the root of the decomposition returned for $G[B]$.
This is a tree decomposition of $G[W]$.
Indeed, the two subgraphs cover $G[W]$, their intersection is $Z$, and every vertex shared with the root bag occurs in the corresponding attachment set.
The new internal bags have size at most $4k$.
The interiors $A\setminus T_A$ and $B\setminus T_B$ are disjoint and have no edges between them.
We can therefore combine their tables on $Q$ using again the transitions used in the bounded treewidth case.
Forgetting $Q\setminus S$ then gives $\mathrm{Tab}_{W,S}$ in time $2^{O(k)}n^{O(1)}$.

The correctness of the procedure follows by induction over the recursive calls.
Every returned table is complete and correct, and every conclusion that $\alw(G)>k$ is justified either by a recursive call or by Lemma~\ref{lemma:leafseparationfpt}.
The recursion has polynomially many calls.
Every call with $|S|=3k$ recurses on strictly smaller vertex sets, while a boundary-enlargement call increases $|S|$.
Furthermore, the interiors of distinct recursive children are disjoint subsets of their parent's interior.
Consequently, the recursion has polynomial depth and polynomially many leaves, and hence polynomially many nodes.
Since each call takes time $2^{O(k)}n^{O(1)}$, the total running time for a fixed $k$ is $2^{O(k)}n^{O(1)}$.

For a nonempty graph, run the procedure on $(V(G),\emptyset)$ for $k=1,2,\ldots$, stopping as soon as it returns a table.
The empty graph can be handled directly.
For $k=\alw(G)$, the procedure cannot report that $\alw(G)>k$, so it necessarily returns the table.
Its unique entry on the empty boundary is true if and only if $G$ admits a $2$-subcoloring.
Summing the running times over all attempted values of $k$ gives the claimed bound $2^{O(\alw(G))}n^{O(1)}$.
\end{proof}

\paragraph{Application to geometric intersection graphs.} A graph $G$ is an intersection graph of similarly sized $\beta$-fat objects in $\mathbb{R}^d$ if there exists a family of objects $\{O_v\}_{v\in V(G)}$ such that each $O_v$ contains a ball of radius $1$ and is contained in a ball of radius $\beta$, and two distinct objects $O_u$ and $O_v$ intersect if and only if $uv\in E(G)$. Marin and Watrigant proved that such graphs have $\alpha$-modulator number, and hence $\alpha$-leaf width, $O(n^{1-1/(d+1)})$~\cite{MW}. The existence of a \emph{robust} algorithm for the \textsc{2-Subcoloring} problem, that is, an algorithm that either correctly reports that the input graph does not belong to the desired class or solves the problem, remained open. Our algorithm can easily be adapted to obtain such a robust algorithm by choosing the appropriate trial value. If the $\alpha$-leaf width of the input graph exceeds the aforementioned bound, then the graph cannot belong to the class. Otherwise, the algorithm solves the problem.

\begin{theorem}
    There exists a robust algorithm for the \textsc{2-Subcoloring} problem on intersection graphs of similarly sized $\beta$-fat objects in $\mathbb{R}^d$ running in time $2^{O(n^{1-1/(d+1)})}$.
\end{theorem}

\subsection{Application to Steiner Tree}

\paragraph{States and Oracle.}
We consider the unweighted version of \textsc{Steiner Tree}.

\problemdef{Steiner Tree}{
    A graph $G$, a set of terminals $K\subseteq V(G)$, and a nonnegative integer $\ell$.
}{
    Does $G$ contain a tree spanning $K$ with at most $\ell$ edges?
}

We first show that the terminals can be assumed to form an independent set.

\begin{lemma}\label{lemma:IndependentTerminals}
Let $(G,K,\ell)$ be an instance of \textsc{Steiner Tree} with $K\neq\emptyset$, and let $q$ be the number of connected components of $G[K]$.
Contract each connected component of $G[K]$ into a single terminal, obtaining a graph $G'$ with terminal set $K'$.
Then $K'$ is independent, $\alw(G')\leq\alw(G)$, and $(G,K,\ell)$ is equivalent to $(G',K',\ell-|K|+q)$.
\end{lemma}

\begin{proof}
Distinct components of $G[K]$ have no edges between them, so $K'$ is independent.
Moreover, $G'$ is an induced minor of $G$, and hence $\alw(G')\leq\alw(G)$ by Proposition~\ref{prop:hereditary}.

For a connected vertex set containing all terminals, its image under the contractions is connected and contains $K'$.
Conversely, a connected vertex set containing $K'$ can be expanded by replacing each contracted terminal with its entire original component.
The resulting vertex set is connected and contains $K$.
These operations preserve the number of selected nonterminal vertices.

A tree spanning all terminals and using $s$ nonterminal vertices has $|K|+s-1$ edges.
In the contracted graph, the corresponding minimum number of edges is $q+s-1$.
Thus, the optimum decreases by exactly $|K|-q$, proving the equivalence.
\end{proof}

Instances with at most one terminal are trivial.
After applying Lemma~\ref{lemma:IndependentTerminals}, we therefore assume that $K$ is a nonempty independent set.
A negative adjusted budget immediately yields a negative answer.

We use the state indices from the Steiner Tree dynamic programming of Cygan et al.~\cite{Cygan}.
However, we relax the connectivity requirement: a partition specifies connections that must exist, while additional connections are permitted.

Let $H$ be a graph, let $K_H\subseteq V(H)$ be its terminal set, and let $T\subseteq V(H)$ be a boundary.
A state is a pair $(X,\mathcal P)$, where $X\subseteq T$ and $\mathcal P$ is a partition of $X$.
The entry $\mathrm{Tab}_{H,T}[X,\mathcal P]$ is the minimum number of edges of a forest $F$ in $H$ satisfying:
\begin{enumerate}
    \item $K_H\subseteq V(F)$;
    \item $V(F)\cap T=X$;
    \item every connected component of $F$ intersects $X$;
    \item for every block $P\in\mathcal P$, all vertices of $P$ belong to the same connected component of $F$.
\end{enumerate}
If no such forest exists, the entry is $+\infty$.
Unlike the exact connectivity states of Cygan et al., different blocks of $\mathcal P$ may belong to the same component.
Equivalently, the connectivity partition induced by $F$ on $X$ may be any coarsening of $\mathcal P$.
There are $2^{O(|T|\log(|T|+2))}$ states.

We recall that standard \textsc{Steiner Forest} permits different terminal groups to become connected.
With $d$ terminals, it can be solved in time $2^{O(d\log(d+2))}|V(H)|^{O(1)}$.
Indeed, enumerate all partitions of the terminals that respect the prescribed groups and compute a minimum Steiner tree for each block using the algorithm of Dreyfus and Wagner; see~\cite{Cygan}.
For each partition, take the union of these trees and remove cycles.
The partition induced by an optimal forest is considered, and intersections between independently computed trees do not invalidate the solution.

\begin{lemma}[Oracle for Steiner Tree]\label{lemma:OracleSteinerTree}
There exists an algorithm which, given an $n$-vertex graph $H$, an independent terminal set $K_H\subseteq V(H)$, a boundary $T\subseteq V(H)$, and an integer $a\geq 1$, runs in time
\[
    2^{O((a+|T|)\log(a+|T|+2))}n^{O(1)}
\]
and either:
\begin{enumerate}
    \item computes the complete, correct table $\mathrm{Tab}_{H,T}$; or
    \item returns $a+1$ terminals forming an independent set in $H$.
\end{enumerate}
In particular, if $\alpha(H)\leq a$, the algorithm necessarily computes the table.
\end{lemma}

\begin{proof}
If $|K_H|>a$, return any $a+1$ terminals. Henceforth, assume that $|K_H|\leq a$. Enumerate all states $(X,\mathcal P)$. If $K_H\cap T\not\subseteq X$, set the corresponding entry to $+\infty$.
If $X=\emptyset$, the entry is zero when $K_H=\emptyset$, and $+\infty$ otherwise. We may therefore assume that $X\neq\emptyset$.

Delete $T\setminus X$, since these vertices cannot be used by a realization of the state.
For every assignment $\rho:K_H\setminus T\rightarrow\mathcal P$, construct a Steiner Forest instance whose terminal groups are
$P\cup\rho^{-1}(P)$ for $P\in\mathcal P$.
Solve this instance and take the minimum value over all assignments.

Every resulting forest can be chosen to have no component containing none of its prescribed terminals.
Each remaining component contains an entire prescribed group, and therefore intersects $X$.
It contains all terminals of $K_H$, uses exactly the boundary vertices in $X$, and connects every block of $\mathcal P$.
Thus, it realizes the state.

Conversely, suppose that $F$ realizes the state $(X,\mathcal P)$.
Every component of $F$ intersects $X$ and therefore contains a block of $\mathcal P$.
Assign each interior terminal to any block contained in its component.
Then $F$ is feasible for the Steiner Forest instance associated with this assignment.
Consequently, the minimum over all assignments equals $\mathrm{Tab}_{H,T}[X,\mathcal P]$.

There are at most $|T|^a$ assignments for each nonempty state, and each resulting Steiner Forest instance has at most $a+|T|$ terminals.
Combining these bounds with the number of states gives the claimed running time.
\end{proof}

\paragraph{The FPT Algorithm.}

\begin{theorem}
\textsc{Steiner Tree} can be solved in time $2^{O(k\log(k+2))}n^{O(1)}$ on $n$-vertex graphs $G$ such that $\alw(G)\leq k$.
\end{theorem}

\begin{proof}
Apply Lemma~\ref{lemma:IndependentTerminals}, adjusting the budget accordingly.
This does not increase the $\alpha$-leaf width.
Handle instances with at most one terminal directly, and continue to denote the remaining graph and its independent terminal set by $G$ and $K$.
Choose a terminal $r\in K$.
Following Cygan et al.~\cite{Cygan}, we keep $r$ in every boundary.
This allows us to require every component of a partial solution to intersect the current boundary, while reading the optimum from the final table on $\{r\}$.

Fix a trial value $k\geq 1$.
We describe a recursive procedure $\texttt{DecompositionAndSolve}(W,S)$, maintaining $S\subseteq W\subseteq V(G)$, $|S|\leq 3k$, and $N_G(W\setminus S)\subseteq S$.
For every recursive pair, put $W^+=W\cup\{r\}$ and $S^+=S\cup\{r\}$.
The procedure either correctly concludes that $\alw(G)>k$, or returns a rooted tree decomposition of $G[W^+]$ whose root bag contains $S^+$, together with its complete boundary table.

We exclude edges with both endpoints in the current boundary from partial solutions.
Thus, the table returned for $(W,S)$ is computed on $G[W^+]-E(G[S^+])$, with terminal set $K\cap W^+$ and boundary $S^+$.
Boundary edges are considered explicitly when combining tables or forgetting vertices.
All internal bags constructed by the procedure have size at most $4k+1$.

If $|W|\leq 3k$, return the single bag $W^+$ and compute its table using Lemma~\ref{lemma:OracleSteinerTree} with threshold $3k+1$.
Since $|W^+|\leq 3k+1$, the oracle necessarily computes the table.
Otherwise, if $|S|<3k$, choose a vertex $v\in W\setminus S$ and call $\texttt{DecompositionAndSolve}(W,S\cup\{v\})$.
Propagate any conclusion that $\alw(G)>k$.
If a table is returned, retain the decomposition and obtain the required table by introducing the newly available boundary edges and forgetting $v$.
If $v=r$, the augmented boundaries coincide and no table transition is needed.

Now suppose that $|S|=3k$.
Apply Lemma~\ref{lemma:separatorfpt} to $G[W]$, $S$, and $k$.

Suppose first that a set $Z\subseteq W$ of size at most $k$ is found such that every component $D$ of $G[W]-Z$ satisfies $|D\cap S|\leq |S|/2$.
Set $R=S\cup Z$, and let $C_1,\ldots,C_p$ be the connected components of $G[W]-R$.
For each $i$, put $S_i=N_G(C_i)$ and $W_i=C_i\cup S_i$.
The recursive invariant ensures that $S_i\subseteq R$.
Let $D_i$ be the component of $G[W]-Z$ containing $C_i$.
Then $S_i\subseteq Z\cup(S\cap D_i)$, so $|S_i|\leq k+3k/2<3k$.
Moreover, $N_G(W_i\setminus S_i)\subseteq S_i$.
We may therefore recursively call $\texttt{DecompositionAndSolve}(W_i,S_i)$ for every $i$.
If any call concludes that $\alw(G)>k$, propagate this conclusion.
Otherwise, create a root with bag $R^+=R\cup\{r\}$ and attach the root of each returned decomposition to it.
This yields a tree decomposition of $G[W^+]$ whose root bag contains $S^+$ and has size at most $4k+1$.
Compute the table on $R^+$ and then forget $R^+\setminus S^+$ using the usual transitions for Steiner Tree on bounded-treewidth graphs~\cite{Cygan}, adapted to our interpretation of partitions.

Suppose now that no balanced separator of size at most $k$ exists.
Given an induced subgraph $J=G[Y]$, a boundary $T\subseteq Y$, and a threshold $a$, put $\widehat T=T\cup\{r\}$ and $\widehat J=G[Y\cup\{r\}]-E(G[\widehat T])$.
Apply Lemma~\ref{lemma:OracleSteinerTree} to $\widehat J$, with terminal set $K\cap(Y\cup\{r\})$, boundary $\widehat T$, and threshold $a+1$.
If the oracle returns a table, it is exactly the augmented table needed by the recursion and otherwise, it returns $a+2$ terminals.
Removing $r$, if present, leaves at least $a+1$ terminals in $Y$.
These form an independent set in $J$, since the global terminal set $K$ is independent.
Thus, this oracle either computes the required table or correctly certifies that $\alpha(J)>a$.
Lemma~\ref{lemma:leafseparationfpt} therefore either correctly concludes that $\alw(G[W])>k$, or returns a separation $(A,B)$ together with the table.
In the former case, conclude that $\alw(G)>k$ by monotonicity under induced subgraphs.
In the latter case, set $Z=A\cap B$, $T_A=(S\cap A)\cup Z$, and $T_B=(S\cap B)\cup Z$.
The lemma guarantees $|Z|\leq k$ and $|S\cap(B\setminus A)|<|S|/2$.
Consequently, $|T_B|<3k/2+k<3k$.
The separation property and the recursive invariant imply $N_G(B\setminus T_B)\subseteq T_B$.
We may therefore call $\texttt{DecompositionAndSolve}(B,T_B)$.
Propagate any conclusion that $\alw(G)>k$.
Otherwise, create a leaf with bag $A\cup\{r\}$ and an adjacent node with bag $T_A\cup\{r\}$.
Create a new root with bag $S\cup Z\cup\{r\}$, adjacent to this attachment node and to the root of the decomposition returned for $(B,T_B)$.
This gives a tree decomposition of $G[W^+]$ with a root bag of size at most $4k+1$.
The interiors $A\setminus(T_A\cup\{r\})$ and $B\setminus(T_B\cup\{r\})$ are disjoint and have no edges between them.
Combine their tables on the new root bag using the same bounded-treewidth transitions, and then forget the vertices outside $S^+$.
This computes the required table for $(W,S)$.

Correctness follows by induction over the recursive calls.
The base cases and the leaf oracle compute complete, correct tables, and the transitions are correct using the one from~\cite{Cygan}.
Conversely, every feasible parent forest restricts to child forests whose actual connectivity partitions are among the states considered.
Therefore, minimizing over compatible states computes the correct values for the relaxed tables.
Every conclusion that $\alw(G)>k$ is justified by a recursive call or by Lemma~\ref{lemma:leafseparationfpt}.

All table boundaries and oracle thresholds have size $O(k)$.
The number of states is $2^{O(k\log(k+2))}$, and the usual transitions can be performed within the same bound per child.
Lemma~\ref{lemma:OracleSteinerTree} gives an oracle running time of $2^{O(k\log(k+2))}n^{O(1)}$.
This also absorbs the additional $2^{O(k)}$ factor in Lemma~\ref{lemma:leafseparationfpt}. 
The underlying recursion is the same as in the preceding applications and has polynomially many calls.
Indeed, separator calls recurse on strictly smaller vertex sets, boundary-enlargement calls increase $|S|$, and distinct recursive children have disjoint interiors.
Adding $r$ to the regions and boundaries does not change this recursion.
Thus, the running time for a fixed trial value $k$ is $2^{O(k\log(k+2))}n^{O(1)}$.

Finally, run $\texttt{DecompositionAndSolve}(V(G),\emptyset)$ for $k=1,2,\ldots$, stopping as soon as a table is returned.
For a nonempty graph, the procedure succeeds no later than $k=\alw(G)$.
The augmented root boundary is $\{r\}$.
Its entry indexed by $(\{r\},\{\{r\}\})$ is the minimum number of edges of a Steiner tree spanning $K$, since every component must intersect $\{r\}$.
Comparing this value with the adjusted budget decides the original instance.
Summing the running times over the trial values of $k$ preserves the claimed bound.
\end{proof}

\subsection{Application to Maximum List TM-Embedding}

 We next consider the problem of finding a list topological minor embedding of maximum size.
Let $F$ be a pattern graph and $G$ a host graph.
A \emph{topological minor embedding}, or \emph{TM-embedding}, of $F$ in $G$ consists of an injective mapping $\eta:V(F)\rightarrow V(G)$ and, for every edge $uv\in E(F)$, a path $P_{uv}$ joining $\eta(u)$ and $\eta(v)$.
The internal vertices of these paths are pairwise disjoint and do not belong to $\eta(V(F))$.
The vertices of $\eta(V(F))$ are called the \emph{branch vertices} of the embedding.
The size of the embedding is the number of vertices in the union of its branch vertices and its paths.

Given a list assignment $L:V(F)\rightarrow 2^{V(G)}$, a \emph{list TM-embedding} additionally requires $\eta(v)\in L(v)$ for every $v\in V(F)$.
The lists constrain only the images of the branch vertices.

\problemdef{Maximum List TM-Embedding}{
    A host graph $G$, a pattern graph $F$, a list assignment $L:V(F)\rightarrow 2^{V(G)}$, and an integer~$\ell$.
}{
    Does $G$ contain a list TM-embedding of $F$ of size at least $\ell$?
}
\textsc{Maximum List TM-Embedding} captures several classical graph problems:
\begin{itemize}
    \item \textsc{Topological Minor Containment}: take an arbitrary pattern $F$, set $L(v)=V(G)$ for every $v\in V(F)$, and set $\ell=|V(F)|$.
    \item \textsc{Longest Path}: take $F=K_2$ and unrestricted lists.
    The embedding size is the number of vertices of the path.
    Setting $\ell=|V(G)|$ gives \textsc{Hamiltonian Path}.
    \item \textsc{Longest Cycle}: take $F=K_3$ and unrestricted lists.
    The embedding size is the number of vertices of the cycle.
    Setting $\ell=|V(G)|$ gives \textsc{Hamiltonian Cycle}.
    \item \textsc{Longest $(s,t)$-Path}: take $F=K_2$ and assign its two vertices the singleton lists $\{s\}$ and $\{t\}$, respectively.
    Setting $\ell=|V(G)|$ gives \textsc{Hamiltonian $(s,t)$-Path}.
    \item \textsc{Disjoint Paths}: for pairwise distinct terminals grouped into pairs $(s_1,t_1),\ldots,(s_q,t_q)$, take $F$ to be a matching of size $q$ and fix the images of its endpoints using singleton lists.
    Setting $\ell=2q$ asks for pairwise vertex-disjoint paths joining the prescribed pairs, while setting $\ell=|V(G)|$ additionally requires these paths to cover all vertices.
    \item \textsc{Path Cover}: take $F$ to be the disjoint union of $q$ copies of $K_2$ and $p$ isolated vertices, use unrestricted lists, and set $\ell=|V(G)|$.
    This asks for a spanning collection of $q$ nontrivial paths and $p$ singleton paths.
    Trying all $p,q\geq 0$ with $p+q\leq r$ decides whether $G$ admits a path cover with at most $r$ paths.
\end{itemize}
We write $h=|V(F)|+|E(F)|$ and include $h$ in the parameter.

\paragraph{Representing partial embeddings.}
Consider a list TM-embedding of $F$ in $G$ and a region $W\subseteq V(G)$
with boundary $T\subseteq W$ such that $N_G(W\setminus T)\subseteq T$.
We want to remember the embedding inside $W$ in order to complete it outside $W$.
A single path representing an edge of $F$ may enter and leave $W$ several times.
We must therefore record how its different segments connect the vertices of $T$.

Write $H=G[W]$. Throughout this subsection, the table for $(H,T)$ uses the graph
$$
    H^\circ_T := H-E(H[T]).
$$
We defer the choice of edges with both endpoints in $T$ until at least one endpoint
leaves the boundary. This ensures that two regions sharing a boundary cannot both
select the same edge.

\begin{figure}[htbp]
\centering
\begin{tikzpicture}[x=1cm,y=1cm,thick,
  tmvertex/.style={circle,draw=none,fill=gray},
  tmbranch/.style={tmvertex,fill=purple},
  tmlabel/.style={font=\small}]
  \draw (0,0)--(1.2,0);
  \node[tmbranch,label=above:$x$] at (0,0) {};
  \node[tmbranch,label=above:$y$] at (1.2,0) {};
  \node[tmlabel] at (.6,-1.47) {(a) Pattern $F$};
  \fill[black!7] (2.35,-1.06) rectangle (7.95,.05);
  \draw[thin,dotted] (2.35,.05)--(7.95,.05);
  \node[tmlabel] at (2.62,-.22) {$W$};
  \draw (2.9,-.73)--(3.55,-.73)--(4.2,.05);
  \draw[dashed] (4.2,.05)--(5.5,.05);
  \draw (5.5,.05)--(6.15,-.73)--(6.8,.05);
  \draw[dashed] (6.8,.05)--(7.68,.78);
  \node[tmbranch,label=left:$\eta(x)$] at (2.9,-.73) {};
  \node[tmbranch,label=right:$\eta(y)$] at (7.68,.78) {};
  \foreach \xx/\vv in {4.2/u,5.5/v,6.8/w}
    \node[tmvertex,label=above:$\vv$] at (\xx,.05) {};
  \foreach \xx in {3.55,6.15} \node[tmvertex] at (\xx,-.73) {};
  \node[tmlabel] at (5.15,-1.47) {(b) Embedding and region $W$};
  \draw (9,-.73)--(9.65,.05) (10.45,.05)--(11.45,.05);
  \node[tmbranch,label=left:$b_x$] at (9,-.73) {};
  \foreach \xx/\vv in {9.65/u,10.45/v,11.45/w}
    \node[tmvertex,label=above:$\vv$] at (\xx,.05) {};
  \node[tmlabel] at (10.25,-1.47) {(c) Graph $Q$};
\end{tikzpicture}
\caption{Restricting a single path to a region with boundary $T=\{u,v,w\}$.
In (b), the boundary edge $uv$ is deferred and the edge from $w$ to $\eta(y)$
leaves the region. Suppressing the two interior subdivision vertices on the solid
segments gives (c). The contribution to the table is three, including $\eta(x)$.}
\label{fig:tm-compression}
\end{figure}
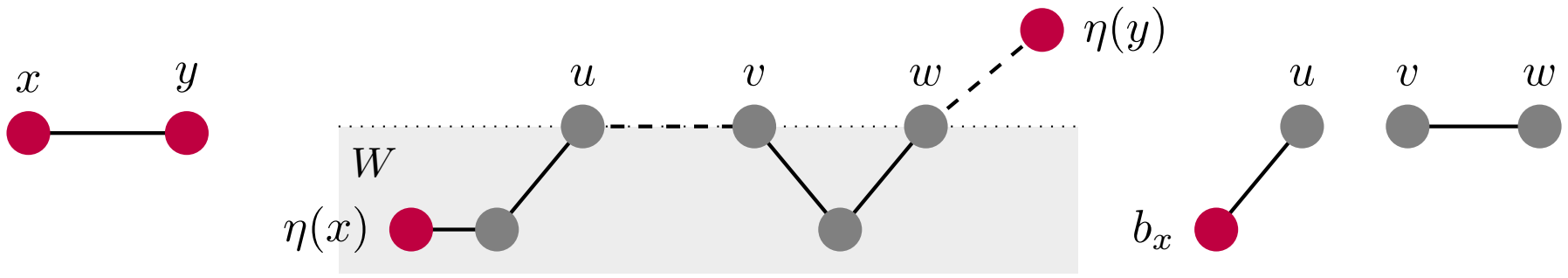

Restrict the embedding to $H^\circ_T$, keeping every used vertex of $W$, including
those that become isolated. Every subdivision vertex in $W\setminus T$ still has
degree two, since both its incident edges are retained. Suppress all such vertices.
The resulting graph $Q$ retains the used boundary vertices and the interior branch
vertices. We identify each interior branch vertex by its label in $F$.
Thus $Q$ has at most $|T|+|V(F)|$ vertices, regardless of the lengths of the paths.
We record the number of used interior vertices separately, since it contributes to
the objective. Figure~\ref{fig:tm-compression} illustrates this restriction.
 
\paragraph{Boundary states.}
Fix $F$ a pattern graph and $L$ a list assignment. In each host subgraph $H$, we implicitly intersect every list
with $V(H)$. For a boundary $T\subseteq V(H)$, a state $\sigma=(U,B,\beta,Q)$
consists of the following entries.
\begin{enumerate}
    \item $U\subseteq T$ is the set of used boundary vertices.
    \item $B\subseteq V(F)$ is the set of labels of interior branch vertices.
    \item An injection $\beta:U_{\mathrm{br}}\to V(F)\setminus B$, with
    $U_{\mathrm{br}}\subseteq U$, labels the boundary branch vertices.
    We require $u\in L(\beta(u))$ for each $u\in U_{\mathrm{br}}$.
    The vertices of $U\setminus U_{\mathrm{br}}$ are subdivision vertices.
    \item $Q$ is a graph on $U\sqcup\{b_v:v\in B\}$.
    The formal vertex $b_v$ represents the interior image of $v$.
\end{enumerate}
In Figure~\ref{fig:tm-compression}, $U=T$, $B=\{x\}$, $\beta$ is empty,
and $E(Q)=\{b_xu,vw\}$.

\medskip 

A state is \emph{valid} if $Q$ is a subgraph of a subdivision $J$ of $F$ respecting all the indicated roles and labels, and every edge of $J$ incident with a vertex $b_v$ of $Q$ already belongs to $Q$. In particular, $\deg_Q(b_v)=\deg_F(v)$ for $v\in B$.
Only boundary vertices can acquire further incident edges.
This condition concerns the abstract pattern. We do not require a completion in the host.

Put $t=|T|$, $r=|V(F)|$, and $p=t+r$. There are at most
$$
   2^t\,2^r\,(r+1)^t\,2^{\binom{p}{2}}=2^{O(p^2)}
$$
candidate states. 
To test validity, suppress in a witness $J$ all subdivision vertices outside $V(Q)$. This preserves $Q$ and the incidences at all $b_v$.
Since $F$ is simple, the resulting graph is still a subdivision of $F$.
It therefore suffices to add one vertex for each missing branch label and enumerate all graphs on the resulting set of at most $p$ vertices.
For each graph, check the containment and incidence requirements and trace the paths between labeled branch vertices. They must represent exactly the edges of $F$, with all unlabeled vertices of degree two and no component consisting only of unlabeled vertices. Hence all valid states can be enumerated in $2^{O(p^2)}|V(H)|^{O(1)}$ time for nonempty $H$, with empty hosts handled directly.

\medskip 

A \emph{realization} of a valid state $\sigma$ is a TM-embedding $M$ of $Q$ in $H^\circ_T$ that fixes every $u\in U$, maps each $b_v$ to a vertex of $L(v)\setminus T$, and uses no vertex of $T$ internally on any path.
In particular, $V(M)\cap T=U$. A boundary subdivision vertex of $F$ is a specified vertex of $Q$, so it too is fixed in the embedding of $Q$.
Define
$$
    \mathrm{Tab}^{F,L}_{H,T}[\sigma]
      =\max\bigl\{|V(M)\setminus T| : M\text{ realizes }\sigma\bigr\},
$$
where the maximum of the empty set is $-\infty$.
We abbreviate this table to $\mathrm{Tab}_{H,T}$.
At $T=\emptyset$, let $\sigma_F$ be the state with $B=V(F)$ and $Q$ the copy of $F$ on the vertices $b_v$. Its entry is the maximum size of a list TM-embedding of $F$ in $H$, or $-\infty$ if none exists.

\paragraph{Computing tables on graphs of bounded independence number.}
The key to computing a single entry is to use $Q$ itself as the pattern
in the following algorithm.
\begin{theorem}[Fomin \emph{et al.}~{\cite[Theorem~2]{FGSS}}]\label{thm:FominListTM}
There exists an algorithm which, given a pattern graph $F$, an $n$-vertex host graph $H$, a list assignment $L:V(F)\rightarrow 2^{V(H)}$, and an integer $k\geq 1$, runs in time $2^{|V(F)|^{O(k)}\cdot k^{O(k^2)}}n^{O(1)}$ and either:
\begin{enumerate}
    \item correctly reports that no list TM-embedding of $F$ in $H$ exists;
    \item computes a list TM-embedding of $F$ in $H$ of maximum size; or
    \item returns an independent set of size $k$ in $H$.
\end{enumerate}
\end{theorem}

\begin{lemma}[Oracle for List TM-Embedding]\label{lemma:OracleTMEmbedding}
Given an $n$-vertex graph $H$, a boundary $T$, a pattern $F$, lists $L$, and an integer $a\geq 1$, one can either compute $\mathrm{Tab}_{H,T}$ or
return an independent set of size $a+1$ in $H$. Writing $p=|T|+|V(F)|$ and $d=a+|T|+1$, the running time is
$$
    2^{(p+1)^{O(d)}d^{O(d^2)}}n^{O(1)}.
$$
\end{lemma}
\begin{proof}
For each valid state $\sigma=(U,B,\beta,Q)$, delete the unused boundary vertices and prescribe the images of the remaining ones. More precisely, put
$$
 H_\sigma=H^\circ_T-(T\setminus U),\qquad
 L_\sigma(u)=\{u\}\quad(u\in U),\qquad
 L_\sigma(b_v)=L(v)\setminus T\quad(v\in B).
$$
The list TM-embeddings of $Q$ in $(H_\sigma,L_\sigma)$ are exactly the realizations of $\sigma$. Indeed, each remaining boundary vertex is the prescribed image of a vertex of $Q$, so no path can use it internally. Conversely, every realization avoids the deleted vertices and respects these lists.

For $V(Q)=\emptyset$ the entry is zero. Otherwise apply Theorem~\ref{thm:FominListTM} to $(Q,H_\sigma,L_\sigma)$ with parameter $d$.
If there is no embedding, set the entry to $-\infty$.
For a maximum embedding $M$, set it to $|V(M)|-|U|$.
If the algorithm returns an independent set $I$ of size $d$, then $|I\setminus T|\geq a+1$. All edges of $H$ between vertices of $I\setminus T$ are preserved in $H_\sigma$, so we may return any $a+1$ of these vertices and stop.

If $\alpha(H)\leq a$, the last outcome is impossible.
The bound follows from $|V(Q)|\leq p$ and Theorem~\ref{thm:FominListTM}, since the factor $2^{O(p^2)}$ for enumerating and testing states is absorbed by the stated running time.
\end{proof}

\paragraph{Combining boundary tables.} Since the states are more involved for this problem, we explain them in a separate lemma. 

\begin{lemma}[Combining boundary tables]
\label{lemma:CombineTMEmbedding}
Let $H$ be an $n$-vertex graph, let $S\subseteq R\subseteq V(H)$, and let $C_1,\ldots,C_m$ be pairwise disjoint sets whose union is $V(H)\setminus R$.
For every $i\in[m]$, let $S_i\subseteq R$ satisfy $N_H(C_i)\subseteq S_i$, and put $H_i=H[C_i\cup S_i]$.

Given the tables $\mathrm{Tab}_{H_i,S_i}$ for all $i\in[m]$, one can compute $\mathrm{Tab}_{H,S}$ in time $2^{O((h+|R|)^2)}(n+m+1)^{O(1)}$.
\end{lemma}

\begin{proof}
We describe three elementary transitions, corresponding to
introduce, join, and forget nodes in a nice tree decomposition.
Throughout the proof, we discard every transition producing
an invalid state and retain the maximum value whenever
several transitions produce the same state.

\smallskip
\noindent\textbf{Introduce.}
Suppose that we are given the table
$\mathrm{Tab}_{J,T}$ and wish to introduce a vertex
$v\notin V(J)$ whose neighbors in $J$ all belong to $T$.
Since edges between boundary vertices are excluded,
$v$ is isolated in the graph underlying the new table.

For every state $\sigma=(U,B,\beta,Q)$, we either leave
$v$ unused or add $v$ to $U$ and to $Q$ as an isolated
vertex. In the latter case, we either designate $v$ as a
subdivision vertex or extend $\beta$ by assigning to $v$
an unused branch label $x\in V(F)$ satisfying $v\in L(x)$.
The table value remains unchanged.
These choices are exhaustive since $v$ cannot be incident
with any selected edge at this stage.

\smallskip
\noindent\textbf{Join.}
Let $J_1,J_2$ be two induced subgraphs with common boundary $T=V(J_1)\cap V(J_2)$ and no edges between their interiors.
Consider two states $\sigma_i=(U_i,B_i,\beta_i,Q_i)$ of $\mathrm{Tab}_{J_i,T}$, for $i\in\{1,2\}$.
We require
$$
    U_1=U_2,\qquad
    \beta_1=\beta_2,\qquad
    B_1\cap B_2=\emptyset.
$$
Let $Q$ be obtained from the disjoint union of $Q_1$ and $Q_2$ by identifying the two copies of each vertex of $U_1$.
We reject the combination if this creates parallel edges.
Otherwise, the resulting state is $(U_1,B_1\cup B_2,\beta_1,Q)$ and its candidate value is the sum of the two table entries.

Indeed, the two realizations have disjoint interiors and agree on the roles and labels of their boundary vertices.
Their union therefore realizes the resulting state, and their contributions to the objective are additive.
Conversely, every representing path of a realization in $J_1\cup J_2$ lies entirely in one of the two subgraphs, since its internal vertices avoid $T$.
Restricting the realization to each subgraph, while retaining all used boundary vertices, thus yields two compatible states whose combination recovers the original state. 
Both restrictions are valid since any subdivision of $F$ witnessing the validity of the original state also witnesses their validity.

\smallskip
\noindent\textbf{Forget.}
Suppose that we are given $\mathrm{Tab}_{J,T}$ and wish to compute $\mathrm{Tab}_{J,T\setminus\{v\}}$ for some $v\in T$.
The edges that become available are precisely the edges of $J[T]$ incident with $v$.

Consider a state $\sigma=(U,B,\beta,Q)$.
If $v\notin U$, retain the state and its value. Otherwise, enumerate every subset
$$
    E_v\subseteq
    \{vu\in E(J):u\in U\setminus\{v\}\}
$$
and add the edges of $E_v$ to $Q$, rejecting choices that create parallel edges.
We then distinguish two cases.
\begin{itemize}
    \item If $\beta(v)$ is defined, let $x=\beta(v)$. Require $\deg_Q(v)=\deg_F(x)$, replace $v$ by the formal vertex $b_x$, add $x$ to $B$, and remove $v$ from the domain of $\beta$.
    \item Otherwise, require $\deg_Q(v)=2$ and suppress $v$, rejecting the transition if this creates a loop or parallel edges.
\end{itemize}
In both cases, remove $v$ from $U$ and increase the table value by one.

The degree requirements are necessary since $v$ becomes an interior vertex and cannot acquire further incident edges. 
Suppressing a subdivision vertex corresponds to concatenating its two incident representing paths.
Conversely, given a realization after forgetting $v$, distinguish $v$ as a boundary vertex if it is used, subdividing its representing edge if necessary, and remove the selected edges between $v$ and $T\setminus\{v\}$. 
This yields a realization of a child state considered by the transition. 
Hence the transition computes the correct optimum.

\smallskip
\noindent\textbf{Combining the tables.}
For each $i\in[m]$, introduce the vertices of $R\setminus S_i$ into $\mathrm{Tab}_{H_i,S_i}$,
obtaining a table on boundary $R$. 
These introductions are valid since $N_H(C_i)\subseteq S_i$.
Successively join the resulting tables, and finally forget the vertices of $R\setminus S$ in arbitrary order.
If $m=0$, start directly with the table on $(H[R],R)$, whose finite entries are precisely the valid states with $B=\emptyset$ and $E(Q)=\emptyset$, all of value zero.
This computes $\mathrm{Tab}_{H,S}$.

Every intermediate boundary has size at most $|R|$.
Each transition considers at most $2^{O((h+|R|)^2)}$ states or pairs of states, and the additional enumeration in a forget transition contributes a factor of at most $2^{|R|}$.
Including validity testing and the polynomial number of transitions gives the claimed running time.
\end{proof}

\paragraph{The FPT algorithm.}
We now use the two lemmas above in the decompose-and-solve framework.

\begin{theorem}\label{thm:MaximumListTMAlphaLeaf}
\textnormal{\textsc{Maximum List TM-Embedding}} is fixed-parameter tractable
parameterized by $\alw(G)+h$, where $h=|V(F)|+|E(F)|$.
More precisely, writing $k=\max\{1,\alw(G)\}$, it can be solved in time
$$
    2^{(h+k+1)^{O(k)}(k+1)^{O(k^2)}}n^{O(1)}.
$$
\end{theorem}
\begin{proof}
Handle the empty host directly and fix a trial value $k\geq 1$.
The procedure $\texttt{DecomposeAndSolve}(W,S)$ maintains
$S\subseteq W\subseteq V(G)$, $|S|\leq 3k$, and $N_G(W\setminus S)\subseteq S$.
It returns $\mathrm{Tab}_{G[W],S}$ or correctly concludes that $\alw(G)>k$.
We propagate any such conclusion from a recursive call.
In every case we apply Lemma~\ref{lemma:CombineTMEmbedding} to $H=G[W]$
with the indicated bag $R$ and child tables.

\smallskip
If $|W|\leq 3k$, take $R=W$ with no children.
The lemma simply enumerates the choices inside $W$ and forgets $W\setminus S$.
Otherwise, if $|S|<3k$, choose $v\in W\setminus S$ and set $R=S\cup\{v\}$.
Use the recursive call on $(W,R)$ as the only child.
The available bag edges are precisely the edges from $v$ to $S$.

\smallskip
When $|S|=3k$, apply Lemma~\ref{lemma:separatorfpt} to $H,S,k$.
If it returns a separator $Z$, set $R=S\cup Z$.
For each component $C_i$ of $H-R$, let $S_i=N_G(C_i)$ and recurse on
$(C_i\cup S_i,S_i)$. Indeed, if $D_i$ is the component of $H-Z$ containing
$C_i$, then $S_i\subseteq Z\cup(S\cap D_i)$ by the invariant.
Thus $S_i\subseteq R$ and $|S_i|\leq k+|S|/2<3k$.

\smallskip
If no such separator exists, apply Lemma~\ref{lemma:leafseparationfpt}
to $H,S,k$ with the oracle of Lemma~\ref{lemma:OracleTMEmbedding}.
For fixed $F$ its time bound is nondecreasing in the threshold and boundary size.
If $\alw(H)>k$ is certified, then $\alw(G)>k$ by induced-subgraph monotonicity.
Otherwise let $(A,B)$ be the returned separation and put
$$
    Z=A\cap B,\qquad R=S\cup Z,\qquad T_A=A\cap R,\qquad T_B=B\cap R.
$$
The lemma supplies $\mathrm{Tab}_{G[A],T_A}$.
Recurse only on $(B,T_B)$, since $|T_B|\leq |S|/2+k<3k$ and
$N_G(B\setminus T_B)\subseteq T_B$.
The two tables meet the hypotheses of Lemma~\ref{lemma:CombineTMEmbedding}:
their interiors $A\setminus R$ and $B\setminus R$ partition $W\setminus R$
and have no edges between them.

\smallskip
Induction on the recursion now gives the claimed guarantee.
The recursion is the same as for \textsc{2-Subcoloring} and has polynomially
many calls. In each call $|R|\leq 4k$. Leaf extraction invokes the oracle
with $a=2k$ and $|T|\leq 4k$, so $d\leq 6k+1$ and $p\leq h+4k$.
The resulting bound
$2^{(h+k+1)^{O(k)}(k+1)^{O(k^2)}}n^{O(1)}$
absorbs the $2^{O(k)}$ factor for leaf extraction and the costs of finding
separators and combining tables.

Run the procedure on $(V(G),\emptyset)$ for $k=1,2,\ldots$ until it returns
a table. This happens by $k=\alw(G)$. Accept exactly when
$\mathrm{Tab}_{G,\emptyset}[\sigma_F]\geq\ell$.
Summing over the trial values preserves the stated running time.
\end{proof}

\section{Stable Vertex \texorpdfstring{$(s,t)$-Cutset}{(s,t)-Cutset}}
\label{sec:StableVertexCutset}

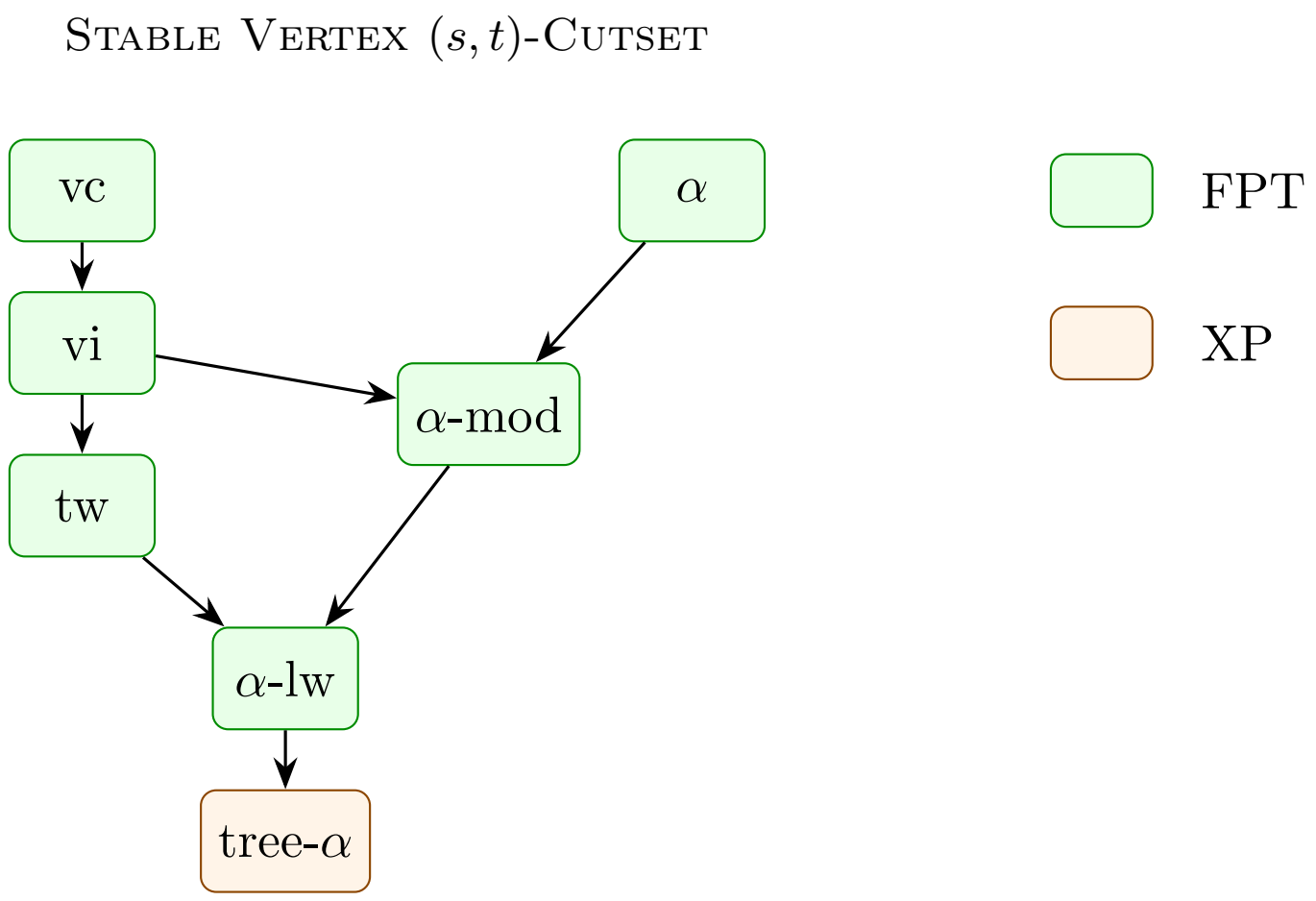
\begin{figure}[tbp]
\centering
\begin{tikzpicture}[
     param/.style={draw=black!65,rounded corners=3pt,fill=black!3,minimum width=10mm,minimum height=7mm,font=\normalsize},
     FPT/.style={param,fill=green!9,draw=green!55!black},
     XP/.style={param,fill=orange!9,draw=orange!55!black},
     NPHard/.style={param,fill=red!9,draw=red!55!black},
     arr/.style={-{Stealth[length=2.2mm]},semithick},
     lab/.style={font=\scriptsize,fill=white,inner sep=2pt},
     scale=0.7]
    \begin{scope}
        \node[FPT] (vc) at (-3,0) {$\vc$};
        \node[FPT] (alpha) at (3,0) {$\alpha$};
        \node[FPT] (vi) at (-3,-1.5) {$\vi$};
        \node[FPT] (tw) at (-3,-3.1) {$\tw$};
        \node[FPT] (amod) at (1,-2.2) {$\amod$};
        \node[FPT] (alw) at (-1,-4.8) {$\alw$};
        \node[XP] (ta) at (-1,-6.4) {$\ta$};
        \draw[arr] (vc)-- (vi);
        \draw[arr] (vi)-- (tw);
        \draw[arr] (vi)--(amod);
        \draw[arr] (alpha)-- (amod);
        \draw[arr] (tw)-- (alw);
        \draw[arr] (amod)-- (alw);
        \draw[arr] (alw)-- (ta);
        
        \node[draw = none] at (0,1.5) {\small \textsc{Stable Vertex $(s,t)$-Cutset}};
    \end{scope}
    \begin{scope}[xshift = 200]
        \node[FPT, minimum width=7mm,minimum height=5mm] () at (0,0) {};
        \node[anchor=west] () at (0.8,0) {FPT};
        \node[XP, minimum width=7mm,minimum height=5mm] () at (0,-1.5) {};
        \node[anchor=west] () at (0.8,-1.5) {XP};
    \end{scope}
\end{tikzpicture}
\caption{Parameterized complexity landscape for \textsc{Stable Vertex $(s,t)$-Cutset}. }
\label{fig:SVCCompelxity}
\end{figure}

The problems studied in Section~\ref{sec:FPT} share the same complexity landscape: they are FPT parameterized by $\alpha$-leaf width, but para-NP-hard parameterized by tree-independence number.
We now exhibit a different behavior with \textsc{Stable Vertex $(s,t)$-Cutset}.
This problem remains fixed-parameter tractable parameterized by $\alpha$-leaf width, whereas it belongs to XP and is W[1]-hard parameterized by tree-independence number. The complexity landscape is illustrated in Figure~\ref{fig:SVCCompelxity}.

\problemdef{Stable Vertex $(s,t)$-Cutset}{
    A connected graph $G$, and two distinct vertices $s,t\in V(G)$.
}{
    Does there exist an independent set $S\subseteq V(G)$ such that $s$ and $t$ belong to distinct connected components of $G-S$?
}

Equivalently, the problem asks whether $V(G)$ admits a partition $(S,A,B)$ such that $S$ is independent, $s\in A$ and $t\in B$ are nonempty, and no edge joins $A$ and $B$.

Rauch et al.~\cite{rauch2025exact} developed an algorithm for \textsc{Independent Cutset} using refined tree decompositions, a framework that captures both treewidth and tree-independence number.
Unlike \textsc{Stable Vertex $(s,t)$-Cutset}, this problem asks whether the input graph has an independent vertex cutset, without prescribing two vertices that must be separated.
An \emph{$\ell$-refined tree decomposition} consists of a tree decomposition $(T,\{X_t\}_{t\in V(T)})$ together with a distinguished set $U_t\subseteq X_t$ of size at most $\ell$ for every node $t$.
Its \emph{residual independence number} is $\max_{t\in V(T)}\alpha(G[X_t\setminus U_t])$.
Given a nice $\ell$-refined tree decomposition of residual independence number at most $k$, their algorithm solves \textsc{Independent Cutset} in time $O^*(3^\ell(2n)^k)$.
Their dynamic programming algorithm extends directly to \textsc{Stable Vertex $(s,t)$-Cutset}. Indeed, add $s$ and $t$ to every bag and every distinguished set, obtaining an $(\ell+2)$-refined tree decomposition whose residual independence number is still at most $k$.
Retain only states placing $s$ on the $A$-side and $t$ on the $B$-side, thereby excluding both terminals from the cutset.
The transitions remain unchanged, with $s$ and $t$ retained throughout the computation.
The resulting running time is $O^*(3^{\ell+2}(2n)^k)=O^*(3^\ell(2n)^k)$.
This result has two immediate consequences.
Given a tree decomposition of width $w$, taking $U_t=X_t$ yields an $O^*(3^{w+1})$-time algorithm.
Together with an FPT algorithm for constructing a decomposition of width $O(\mathrm{tw}(G))$, this establishes fixed-parameter tractability parameterized by treewidth.
Alternatively, given a tree decomposition of independence number at most $k$, taking $U_t=\emptyset$ yields an $O^*((2n)^k)$-time algorithm.
Combining this with the decomposition approximation algorithm of Dallard et al.~\cite{dallard2025computing} gives an algorithm running in time $2^{O(\ta(G)^2)}n^{O(\ta(G))}$ without requiring a decomposition as input.
Thus, \textsc{Stable Vertex $(s,t)$-Cutset} belongs to XP parameterized by tree-independence number.

In the next subsection, we prove that the problem is W[1]-hard parameterized by tree-independence number.
Consequently, its XP classification cannot be improved to fixed-parameter tractability unless $\mathrm{FPT}=\mathrm{W[1]}$.
We then apply our decompose-and-solve framework to obtain an algorithm running in time $2^{O(\alw(G))}n^{O(1)}$, without requiring a decomposition as input.

\subsection{W[1]-hardness parameterized by the tree independence number}

We reduce from the following standard W[1]-hard problem, parameterized by the number of color classes; see Cygan et al.~\cite{Cygan}.
We may assume that every color class induces a clique, since adding edges within a color class does not affect the existence of a multicolored independent set.

\paraproblemdef{Multicolored Independent Set}{$k$}{
    A graph $G$ together with a partition of $V(G)$ into $k$ nonempty cliques $V_1,\ldots,V_k$.
}{
    Does $G$ contain an independent set containing exactly one vertex from each $V_i$?
}

\begin{theorem}\label{thm:W[1]-hard-Cutset}
    The \textsc{Stable Vertex $(s,t)$-Cutset} problem is W[1]-hard parameterized by tree-independence number.
\end{theorem}

\begin{figure}[ht]
    \centering
    \begin{tikzpicture}[
        scale=0.85,
        font=\small,
        vertex/.style={
            circle,
            draw=black!65,
            fill=white,
            minimum size=6mm,
            inner sep=0pt,
            line width=0.6pt
        },
        outline/.style={
            draw=black!55,
            line width=0.7pt
        },
        edge/.style={
            draw=black!65,
            line width=0.65pt
        },
        completejoin/.style={
            fill=gray!12,
            draw=none
        }
    ]

    \fill[gray!15]
        (0,4) -- (-1,0) -- (1,0) -- cycle;
    \draw[gray!55]
        (-1,0) -- (0,4) -- (1,0);
    
    \fill[gray!15]
        (3,-4) -- (2.2,0) -- (3.8,0) -- cycle;
    \draw[gray!55]
        (2.2,0) -- (3,-4) -- (3.8,0);
    
    \draw[outline,fill=purple!5]
        (0,0) ellipse[x radius=1, y radius=2.6];
    \draw[outline,fill=blue!5]
        (3,0) ellipse[x radius=0.8, y radius=2.6];
    
    \node[vertex,fill=purple!12] (s) at (0,4) {$s$};
    \node[vertex,fill=blue!12] (t) at (3,-4) {$t$};

        \foreach \i in {1,...,5}{
            \coordinate (v\i) at (0,{3-\i});
            \coordinate (y\i) at (3,{3-\i});
            \coordinate (z\i) at (6,{3-\i});
        }

        \foreach \i/\j in {1/2,2/3,3/4,4/5}{
            \draw[edge] (v\i) -- (v\j);
        }
        \draw[edge](v1) .. controls (-1,2) and (-1,-2) .. (v5);
        \draw[edge](v1).. controls (-0.75,1) and (-0.75,0) ..(v4);
        \draw[edge](v1).. controls (-0.5,1)  ..(v3);
        \draw[edge](v2).. controls (-0.75,0) and (-0.75,-1) ..(v5);
        \draw[edge](v2).. controls (-0.5,0)  ..(v4);
        \draw[edge](v3).. controls (-0.5,-1)  ..(v5);

        \foreach \i in {1,...,5}{
            \draw[edge] (v\i) -- (y\i) -- (z\i);
        }
        \foreach \i/\ip in {1/2,2/3,3/4,4/5}{
            \draw[edge] (z\i) -- (z\ip);
        }
        \draw[edge] (s) -- (z1);
        \draw[edge] (z5) -- (t);

        \foreach \i in {1,3,4,5}{
            \node[vertex, fill=purple!12]
                at (v\i) {$v_{\i}$};
            \node[vertex, fill=orange!24]
                at (y\i) {$y_{\i}$};
        }
        \foreach \i in {2}{
            \node[vertex, fill=orange!24]
                at (v\i) {$v_{\i}$};
            \node[vertex, fill=blue!12]
                at (y\i) {$y_{\i}$};
            \node[vertex, fill = orange!24]
                at (z\i) {$z_{\i}$};
        }
        \node[vertex, fill = purple!12] at (z1) {$z_{1}$};
        \node[vertex, fill= blue!12] at (z3) {$z_{3}$};
        \node[vertex, fill= blue!12] at (z4) {$z_{4}$};
        \node[vertex, fill = blue!12] at (z5) {$z_{5}$};

        \node at (-0.6,-2.6) {$V_i$};
        \node at (2.4,-2.6) {$Y_i$};
        \node at (6.5,-2.6) {$Z_i$};

    \end{tikzpicture}

    \caption{The gadget associated with a color class $V_i$ in the reduction of Theorem~\ref{thm:W[1]-hard-Cutset}. Orange vertices illustrate the independent $(s,t)$-cutset corresponding to the selection of one vertex of $V_i$. Gray shaded regions indicate that $s$ is complete to $V_i$ and $t$ is complete to $Y_i$.}
    \label{fig:StableVertexCut}
\end{figure}
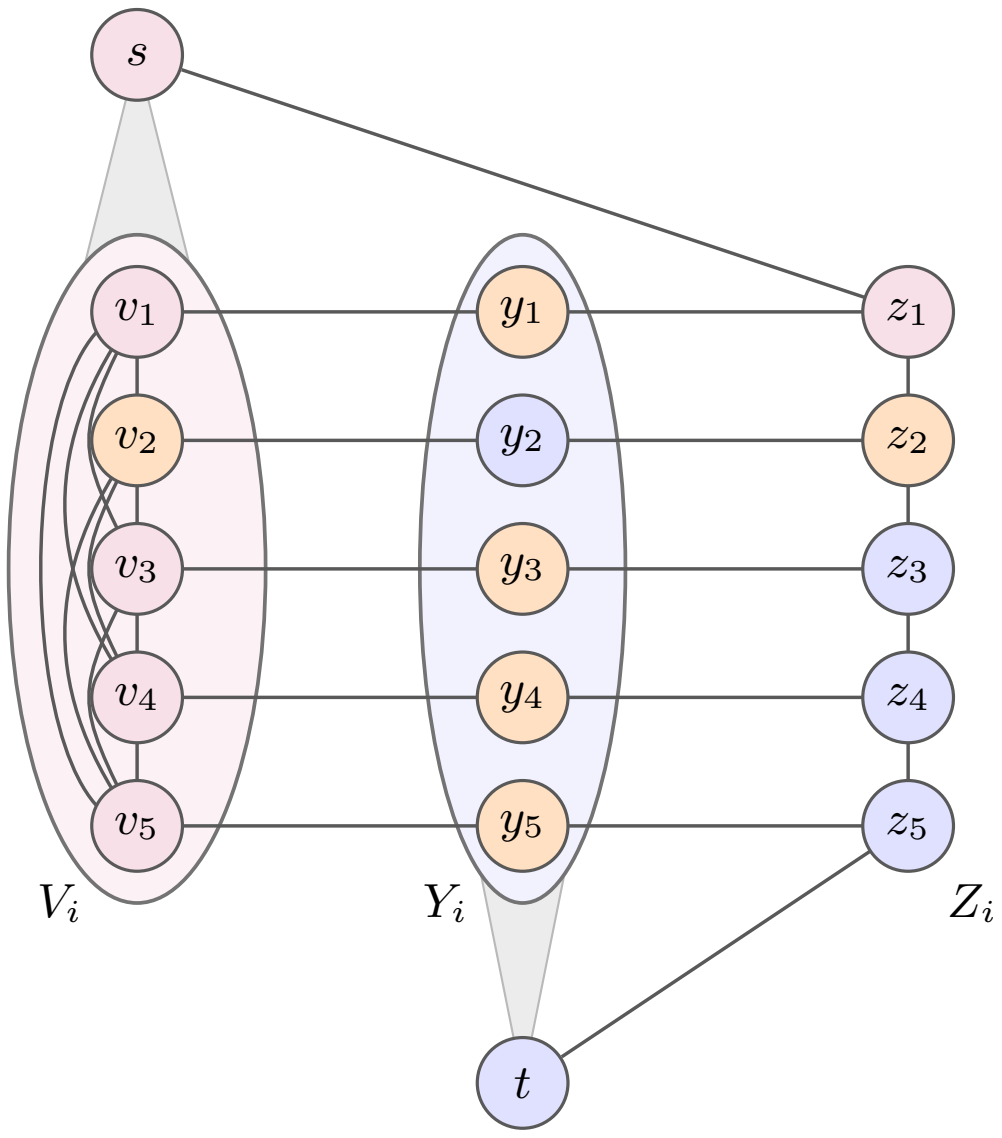

\begin{proof}
We reduce from \textsc{Multicolored Independent Set}, parameterized by $k$.
Let $(G,V_1,\ldots,V_k)$ be an instance.
For every $1\leq i\leq k$, write $V_i=\{v_{i,1},\ldots,v_{i,h_i}\}$.

We construct a graph $H$ as follows.
Start with a copy of $G$ and add two nonadjacent vertices $s$ and $t$.
Make $s$ adjacent to every vertex of $G$.
For every $1\leq i\leq k$, add an independent set $Y_i=\{y_{i,1},\ldots,y_{i,h_i}\}$ and a path $Z_i=z_{i,1}\cdots z_{i,h_i}$.
For each $1\leq j\leq h_i$, add the edges $v_{i,j}y_{i,j}$ and $y_{i,j}z_{i,j}$.
Finally, make $t$ adjacent to every vertex of $Y_i$ and add the edges $sz_{i,1}$ and $z_{i,h_i}t$. No other edges are added.
An illustration of the sets $V_i,Y_i$ and $Z_i$ is given in Figure~\ref{fig:StableVertexCut}.

We prove that $G$ has a multicolored independent set if and only if $H$ has an independent vertex $(s,t)$-cutset.

Suppose first that $G$ has a multicolored independent set $S$.
Define
$$
    X_S =S \cup
    \{z_{i,j}\mid v_{i,j}\in S\}\cup
    \{y_{i,j}\mid v_{i,j}\notin S\}.
$$
The set $X_S$ is independent.
Indeed, $S$ is independent, exactly one vertex of each path $Z_i$ belongs to $X_S$, and no matching edge between $V_i$ and $Y_i$ or between $Y_i$ and $Z_i$ has both endpoints in $X_S$.

We now show that $X_S$ separates $s$ from $t$.
For every edge $v_{i,j}y_{i,j}$, exactly one endpoint belongs to $X_S$.
Consequently, in $H-X_S$, no edge joins $V(G)$ to any $Y_i$.
Moreover, whenever $y_{i,j}$ survives, we have $v_{i,j}\in S$, so $z_{i,j}\in X_S$.
Thus, no edge between $Y_i$ and $Z_i$ survives either.
It follows that any $s$--$t$ path in $H-X_S$ would have to traverse one of the paths $Z_i$ from its first vertex to its last vertex.
However, each $Z_i$ contains a vertex of $X_S$.
Therefore, $s$ and $t$ lie in different connected components of $H-X_S$.

Conversely, suppose that $H$ has an independent vertex $(s,t)$-cutset $X$.
By definition, $X\cap\{s,t\}=\emptyset$.
We show that $X\cap V_i\neq\emptyset$ for every $1\leq i\leq k$.
Suppose for a contradiction that $X\cap V_i=\emptyset$ for some $i$.
If $y_{i,j}\notin X$ for some $j$, then $s,v_{i,j},y_{i,j},t$ form an $s$--$t$ path in $H-X$.
Hence $Y_i\subseteq X$.
Since $X$ is independent and $y_{i,j}z_{i,j}\in E(H)$ for every $j$, no vertex of $Z_i$ belongs to $X$.
Consequently, $s,z_{i,1},\ldots,z_{i,h_i},t$ form an $s$--$t$ path in $H-X$, a contradiction.
Thus, $X$ intersects every $V_i$.
Since each $V_i$ is a clique and $X$ is independent, it contains exactly one vertex from each $V_i$.
Therefore, $X\cap V(G)$ is a multicolored independent set of $G$.

It remains to bound the tree-independence number of $H$.
Let $R=V(G)\cup\{s,t\}$.
Construct a tree decomposition with a central bag $R$.
For every $1\leq i\leq k$, attach to the central node a path of bags $B_{i,1},\ldots,B_{i,h_i}$, where
$$
    B_{i,j}=
    \begin{cases}
        R\cup\{y_{i,j},z_{i,j},z_{i,j+1}\},
            & \text{if }j<h_i,\\
        R\cup\{y_{i,h_i},z_{i,h_i}\},
            & \text{if }j=h_i.
    \end{cases}
$$
This is a tree decomposition of $H$.
Indeed, every edge is covered, every vertex of $R$ occurs in all bags, each vertex $y_{i,j}$ occurs in one bag, and each vertex $z_{i,j}$ occurs in one or two consecutive bags.

Since $V(G)$ is partitioned into $k$ cliques, we have $\alpha(G)\leq k$.
Every bag contains at most five vertices outside $V(G)$, so its independence number is at most $k+5$.
Therefore, $\ta(H)\leq k+5$.

The construction takes polynomial time, and the output parameter is bounded by a function of $k$.
This proves the claimed W[1]-hardness.
\end{proof}

\subsection{FPT parameterized by \texorpdfstring{$\alpha$-leaf width}{alpha-leaf width}}

We apply the framework described in Section~\ref{sec:FPT}.

\paragraph{States and oracle.}
Let $H$ be a graph and let $T\subseteq V(H)$ be a boundary. We always assume that $\{s,t\} \subseteq T$.
A state is a tuple $(S',A',B')$, where $(S',A',B')$ is a partition of $T$.
The entry $\mathrm{Tab}_{H,T}[S',A',B']$ is true if and only if there exists a partition $(S,A,B)$ of $V(H)$ satisfying the following conditions:
\begin{enumerate}
    \item $S$ is independent and no edge joins $A$ and $B$;
    \item $S\cap T=S'$, $A\cap T=A'$, and $B\cap T=B'$;
    \item $s\in A'$ and $t\in B'$.
\end{enumerate}
There are at most $3^{|T|}$ states.

\begin{lemma}[Oracle for Stable Vertex $(s,t)$-Cutset]
\label{lemma:OracleStableCutset}
There exists an algorithm which, given an $n$-vertex graph $H$, a boundary $T\subseteq V(H)$ with $\{s,t\}\subseteq T$, and an integer $a\geq1$, runs in time $2^{O(a+|T|)}n^{O(1)}$ and either:
\begin{enumerate}
    \item computes the complete, correct table $\mathrm{Tab}_{H,T}$; or
    \item returns an independent set of size $a+1$ in $H$.
\end{enumerate}
In particular, if $\alpha(H)\leq a$, the algorithm necessarily computes the table.
\end{lemma}

\begin{proof}
Compute a maximal independent set $D$ greedily.
If $|D|>a$, return any $a+1$ vertices of $D$.
Otherwise, $|D|\leq a$, and maximality implies that $D$ dominates $H$.

Fix a boundary state $(S',A',B')$ such that $s\in A'$ and $t\in B'$.
We use the labels $\mathsf{s},\mathsf{a},\mathsf{b}$ to indicate membership in the three parts of a prospective partition. 
Every vertex $v\in S'$ receives the unique label $\mathsf{s}$, and similarly, every vertex $v\in A'$ (resp.\ $B'$) receives the label $\mathsf{a}$ (resp.\ $\mathsf{b}$).
Enumerate all assignments of these labels to the vertices of $D$, retaining only those consistent with the prescribed labels on $D\cap T$.
There are at most $3^a$ assignments.

For each choice, let $C$ be the set of vertices whose labels have been prescribed.
In particular, $D\cup T\subseteq C$.
Reject the choice if a vertex receives conflicting prescriptions, two adjacent prescribed vertices both have label $\mathsf{s}$, or an edge joins prescribed vertices with labels $\mathsf{a}$ and $\mathsf{b}$.
For every uncolored vertex $v\in V(H)\setminus C$, let $L(v)$ be the set of labels compatible with its prescribed neighbors.
More explicitly, a prescribed neighbor with label $\mathsf{s}$ forbids $\mathsf{s}$, one with label $\mathsf{a}$ forbids $\mathsf{b}$, and one with label $\mathsf{b}$ forbids $\mathsf{a}$.
If $L(v)=\emptyset$, reject the current choice.
Since $D$ dominates $H$ and all its vertices are prescribed, every uncolored vertex has a prescribed neighbor.
Consequently, $|L(v)|\leq2$ for every uncolored vertex $v$.
We can therefore encode the remaining choices by a \textsc{2-Sat} formula.

For every uncolored vertex $v$ with two available labels $(c, d)$, introduce a Boolean variable $x_v$ selecting one of them. In other words, either $x_v=c$ or $x_v=d$.
For every edge $uv$ with both endpoints uncolored, forbid the label pairs $(\mathsf{s},\mathsf{s})$, $(\mathsf{a},\mathsf{b})$ and $(\mathsf{b},\mathsf{a})$. For each forbidden pair $(c,d)$ with $c\in L(u)$ and $d\in L(v)$, add the clause $(u\neq c)\lor(v\neq d)$. Each expression in this clause is a Boolean literal or a constant, so the resulting formula is a \textsc{2-Sat} instance.

A satisfying assignment gives a partition $(S,A,B)$ extending all prescribed labels.
The clauses ensure that $S$ is independent and that no edge joins $A$ and $B$. In addition, the forbidden labels are respected.
Thus, every satisfying assignment witnesses that the considered table entry is true.
Conversely, suppose that the table entry is true, and fix a witnessing partition $(S,A,B)$.
One enumerated assignment agrees with this partition on $D$.
For these choices, every vertex retains its label from the witnessing partition among its available labels.
The corresponding Boolean assignment satisfies all clauses.
Therefore, the algorithm sets the entry to true if and only if it is realizable.

Finally, there are $3^{|T|}$ states, at most $3^a$ assignments to $D$ for each state.
Every resulting \textsc{2-Sat} instance can be constructed and solved in polynomial time.
The total running time is therefore $2^{O(a+|T|)}n^{O(1)}$.
\end{proof}

\paragraph{Main algorithm.}
We apply the decompose-and-solve framework using the preceding oracle.

\begin{theorem}
The \textsc{Stable Vertex $(s,t)$-Cutset} problem can be solved in time $2^{O(\alw(G))}n^{O(1)}$.
\end{theorem}

\begin{proof}
Fix a trial value $k\geq1$.
We use the procedure $\texttt{DecomposeAndSolve}(W,S)$, maintaining $S\subseteq W\subseteq V(G)$, $|S|\leq3k$, and $N_G(W\setminus S)\subseteq S$. Similarly to the \textsc{Steiner Tree} problem,  we put $W^+ = W\cup \{s,t\}$ and $S^+ = S\cup \{s,t\}$.
The procedure either correctly concludes that $\alw(G)>k$ or computes the complete table $\mathrm{Tab}_{G[W^+],S^+}$. 

If $|W|\leq3k$, compute the table by enumerating all partitions of $W^+$ into three parts.
Otherwise, if $|S|<3k$, choose a vertex $v\in W\setminus S$, recursively process $(W,S\cup\{v\})$, and obtain the desired table by forgetting $v$.

Now suppose that $|S|=3k$.
First, search for a separator $Z\subseteq W$ of size at most $k$ such that every component $D$ of $G[W]-Z$ satisfies $|D\cap S|\leq |S|/2$.
If such a separator exists, set $Q=S\cup Z$.
For every component $C_i$ of $G[W]-Q$, recursively process $(C_i\cup S_i,S_i)$, where $S_i=N_G(C_i)$.
As in the general framework, $|S_i|\leq k+3k/2<3k$.
We combine the tables on $Q$ using the introduce, forget, and join transitions for \textsc{Independent Cutset} described by Rauch et al.~\cite{rauch2025exact}.
Finally, forget the vertices of $Q\setminus S$.

If no such separator exists, apply Lemma~\ref{lemma:leafseparationfpt} with the oracle of Lemma~\ref{lemma:OracleStableCutset} on the sets $W^+$.
The lemma either correctly concludes that $\alw(G[W^+])>k$, and hence $\alw(G)>k$, or returns a separation $(A,B)$ together with the complete table for $G[A\cup \{s,t\}]$ on the boundary $T_A=(S\cap A)\cup(A\cap B)\cup \{s,t\}$.
In the latter case, set $Z=A\cap B$ and $T_B=(S\cap B)\cup Z\cup \{s,t\}$.
The guarantees of the separation lemma imply that $|T_B\setminus \{s,t\}|<3k/2+k<3k$.
Recursively process $(B\cup \{s,t\},T_B\cup \{s,t\})$ and combine its table with the returned table for $G[A\cup \{s,t\}]$ on the bag $S\cup Z\cup \{s,t\}$.
Forgetting the vertices of $Z\setminus S$ then gives $\mathrm{Tab}_{G[W^+],S^+}$.

The correctness follows by induction over the recursive calls.
All boundaries, combination bags, and oracle thresholds have size $O(k)$.
Consequently, each call takes time $2^{O(k)}n^{O(1)}$.
The recursion has polynomially many calls, as established for the general framework.
Run the procedure on $(V(G),\emptyset)$ for successive values $k=1,2,\ldots$, stopping when a table is returned.
For a nonempty graph, this happens no later than $k=\alw(G)$.
The graph admits a Stable Vertex $(s,t)$-Cutset if and only if the returned entry indexed by $(\emptyset,\{s\},\{t\})$ is true.
\end{proof}

\section{Further research}

We introduced $\alpha$-leaf width, a graph parameter lying between treewidth and tree-independence number, and established a range of algorithmic and hardness results for this parameter and $\alpha$-modulator number. Our results identify several distinct tractability boundaries and suggest the following directions for further research.

\paragraph{Algorithmic meta-theorems.}
A natural next step is to develop algorithmic meta-theorems for $\alpha$-leaf width.
In particular, can one identify a exact logic that guarantees FPT or XP algorithms parameterized by $\alpha$-leaf width?
Courcelle's theorem provides such a sufficient condition for bounded treewidth through monadic second-order logic~\cite{Courcelle1990}.
For bounded tree-independence number, Lima et al.~\cite{LimaEtAl2024} established a meta-theorem for finding maximum-weight induced subgraphs of bounded treewidth satisfying a fixed $\mathrm{CMSO}_2$ property.
For $\alpha$-leaf width, a promising direction is to identify logical conditions that yield both suitable boundary states and the local table oracles required by our decompose-and-solve framework.

\paragraph{Completing the complexity landscape.}
Our results separate $\alpha$-modulator number from $\alpha$-leaf width through \textsc{Non-Uniform $k$-Center}, which is XP in the former parameter but paraNP-hard in the latter.
A finer separation remains open: is there a natural graph problem that is FPT parameterized by $\alpha$-modulator number, but XP and W[1]-hard parameterized by $\alpha$-leaf width?
Among the problems considered in this paper, every problem shown to be FPT parameterized by $\alpha$-modulator number is also FPT parameterized by $\alpha$-leaf width.

\paragraph{Improving the running times.}
Our algorithm for \textsc{Maximum List TM-Embedding} has a doubly exponential dependence on $\alpha$-leaf width, even for a fixed pattern graph.
This dependence is inherited from the algorithm of Fomin et al.~\cite{FGSS} parameterized by independence number and pattern size.
Can the dependence on independence number be reduced to single exponential for every fixed pattern?
More precisely, for each fixed pattern graph $F$, is there an algorithm running in time $2^{O_F(\alpha(G))}n^{O(1)}$?
The question is already interesting for \textsc{Hamiltonian Path} and \textsc{Hamiltonian Cycle}.
For applications to our framework, it would also be useful to obtain comparable improvements for the corresponding boundary-table oracles.

\bibliographystyle{plain}
\bibliography{biblio}

\appendix

\section{AI methodology}\label{app:AI}

This section documents the use of artificial intelligence in the development and writing of this manuscript.

\paragraph{Topic selection.}
This research began in 2025, when the author defined $\alpha$-leaf width and proved that \textsc{2-Subcoloring} is FPT parameterized by $\alpha$-leaf width when a corresponding decomposition is supplied.
AI was not used to define the parameter or to formulate the initial research direction.

\paragraph{Writing and editing.}
ChatGPT-Astra was used to assist with drafting and revising the manuscript, particularly to improve the English, reformulate passages, and clarify the presentation.
This assistance also included editing proofs originally developed by the author.

\paragraph{Proof development.}
The proof of Theorem~\ref{thm:XP-recognition} was developed without AI assistance.
ChatGPT-Astra subsequently suggested minor revisions, primarily to the wording and presentation.
An initial proof of Theorem~\ref{thm:amod-Sigma2} was also developed without AI assistance, by adapting the original proof of $\Sigma_2^P$-hardness for \textsc{Clique-Free Vertex Deletion}.
The more direct proof presented in this paper was generated by ChatGPT-Astra through exchanges with the author.
The proof of Theorem~\ref{thm:alw-Sigma2}, establishing the $\Sigma_2^P$-completeness of deciding whether $\alw(G)\leq k$, was generated entirely by ChatGPT-Astra.
The author subsequently developed the proof of the corresponding result for tree-independence number by adapting that construction.

The proofs of the XP algorithms for domination and covering problems were developed by the author.
ChatGPT-Astra was used in subsequent discussions to improve their readability and presentation.

For the FPT algorithms, the author proposed the central idea of constructing a decomposition and computing dynamic programming tables simultaneously, by adapting the balanced-separator approach of Robertson and Seymour.
Lemmas~\ref{lemma:SmallSepVersusLeaf}, \ref{lemma:separatorfpt}, and \ref{lemma:leafseparationfpt} were developed through discussions between the author and ChatGPT-Astra.
ChatGPT-Astra proposed using universal sets to improve the running time in Lemma~\ref{lemma:leafseparationfpt}.
This improvement was crucial to obtaining the robust algorithm for \textsc{2-Subcoloring} with the subexponential running time in geometric intersection graphs addressing the question of Marin and Watrigant. 
ChatGPT-Astra was also used to define formally the state tables for the dynamic programming of \textsc{List TM-Embedding}.

The key gadget of Theorem~\ref{thm:W[1]-hard-Cutset} was obtained by ChatGPT-Astra after discussion with the author. 

Finally, the reduction underlying Theorem~\ref{thm:ISReconf-NP-hard} was devised without AI assistance.
ChatGPT-Astra was subsequently used for minor revisions to its wording and presentation.

\paragraph{Verification and responsibility.}
The author independently checked all proofs and references, including those proposed or revised by ChatGPT-Astra, and takes responsibility for the correctness and content of the manuscript.

\section{Shortest Independent Set Reconfiguration}\label{sec:Reconfig}

In this section, we study the shortest independent set reconfiguration problem under the token-jumping rule.
A token-jumping move replaces one vertex of the current independent set by a vertex outside that set, while preserving independence.
Thus, two independent sets $I$ and $I'$ are related by one token-jumping move if $|I\setminus I'|=|I'\setminus I|=1$.

\problemdef{Shortest-ISReconf-TJ}{
    A graph $G$, two independent sets $S,T\subseteq V(G)$ of equal cardinality, and a nonnegative integer $\ell$ encoded in unary.
}{
    Does there exist a sequence of independent sets $I_0,\ldots,I_p$, where $p\leq \ell$, $I_0=S$, $I_p=T$, and each consecutive pair differs by one token-jumping move?
}

We prove that this problem remains NP-complete even when the $\alpha$-modulator number is bounded by a constant.
In particular, it is para-NP-hard parameterized by $\amod(G)$.

\begin{theorem}\label{thm:ISReconf-NP-hard}
The problem \textsc{Shortest-ISReconf-TJ} is NP-complete even on graphs of $\alpha$-modulator number at most $4$.
\end{theorem}

To prove this theorem, we first establish the NP-completeness of a bounded-length intersection problem for symmetric deterministic finite automata.
\smallskip

\begin{figure}[tbp]
\centering
\begin{tikzpicture}[
     param/.style={draw=black!65,rounded corners=3pt,fill=black!3,minimum width=10mm,minimum height=7mm,font=\normalsize},
     FPT/.style={param,fill=green!9,draw=green!55!black},
     XP/.style={param,fill=orange!9,draw=orange!55!black},
     NPHard/.style={param,fill=red!9,draw=red!55!black},
     arr/.style={-{Stealth[length=2.2mm]},semithick},
     lab/.style={font=\scriptsize,fill=white,inner sep=2pt},
     scale=0.7]
    \begin{scope}
        \node[FPT] (vc) at (-3,0) {$\vc$};
        \node[XP] (alpha) at (3,0) {$\alpha$};
        \node[param] (vi) at (-3,-1.5) {$\vi$};
        \node[param] (tw) at (-3,-3.1) {$\tw$};
        \node[NPHard] (amod) at (1,-2.2) {$\amod$};
        \node[NPHard] (alw) at (-1,-4.8) {$\alw$};
        \node[NPHard] (ta) at (-1,-6.4) {$\ta$};
        \draw[arr] (vc)-- (vi);
        \draw[arr] (vi)-- (tw);
        \draw[arr] (vi)--(amod);
        \draw[arr] (alpha)-- (amod);
        \draw[arr] (tw)-- (alw);
        \draw[arr] (amod)-- (alw);
        \draw[arr] (alw)-- (ta);
        
        \node[draw = none] at (0,1.5) {\small \textsc{Shortest-ISReconf-TJ}};
    \end{scope}
    \begin{scope}[xshift = 200]
        \node[FPT, minimum width=7mm,minimum height=5mm] () at (0,0) {};
        \node[anchor=west] () at (0.8,0) {FPT};
        \node[XP, minimum width=7mm,minimum height=5mm] () at (0,-1.5) {};
        \node[anchor=west] () at (0.8,-1.5) {XP};
        \node[NPHard, minimum width=7mm,minimum height=5mm] () at (0,-3) {};
        \node[anchor=west] () at (0.8,-3) {paraNP-hard};
    \end{scope}
\end{tikzpicture}
\caption{Parameterized complexity landscape for \textsc{Shortest-ISReconf-TJ}. The exact complexity for treewidth and vertex integrity is unknown.}
\label{fig:Reconfcomplexity}
\end{figure}
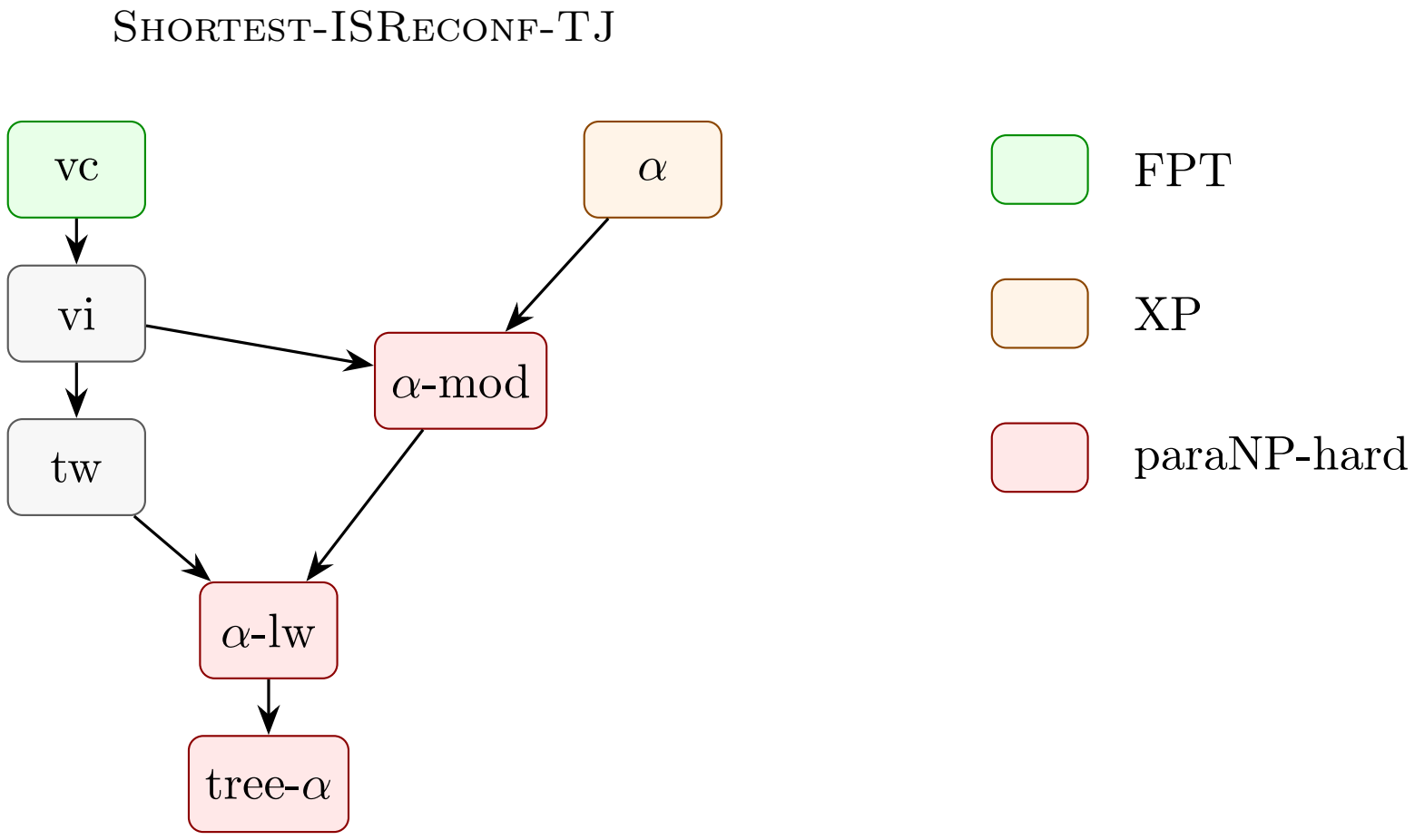

The problem \textsc{Shortest-ISReconf-TJ} belongs to XP parameterized by the independence number.
Indeed, writing $k=|S|=|T|\leq\alpha(G)$, its reconfiguration graph contains at most $\binom{n}{k}\leq n^{\alpha(G)}$ configurations, and breadth-first search solves the problem in time $n^{O(\alpha(G))}$.
Moreover, the problem is fixed-parameter tractable parameterized by the vertex cover number, by the shortest-sequence algorithm of Gima et al.~\cite{GimaIKO2024}.
Determining whether the problem is FPT or XP parameterized by vertex integrity or by treewidth lies beyond the scope of this paper, and we leave these questions for future work. The parameterized complexity landscape is illustrated in Figure~\ref{fig:Reconfcomplexity}.

\subsection{An intermediate problem}

A \emph{deterministic finite automaton} (DFA) is a tuple $\mathcal{A}=(Q,\Sigma,\delta,q_0,F)$, where $Q$ is a finite set of states, $\Sigma$ is a finite alphabet, $\delta:Q\times\Sigma\rightarrow Q$ is the transition function, $q_0\in Q$ is the initial state, and $F\subseteq Q$ is the set of accepting states.
The language $\mathcal{L}(\mathcal{A})$ consists of the words whose computation from $q_0$ ends in a state of $F$.
We call $\mathcal{A}$ \emph{symmetric} if $\delta(q,a)=q'$ implies $\delta(q',a)=q$ for every $q,q'\in Q$ and $a\in\Sigma$.
Equivalently, each letter acts as an involution on $Q$.
Self-loops are permitted.

Kozen~\cite{Kozen1977} proved that deciding whether the languages of a collection of DFAs have a nonempty intersection is PSPACE-complete.
Here, we consider a bounded-length version and prove that it remains NP-complete for symmetric DFAs over a fixed four-letter alphabet.

\problemdef{Shortest Inter SDFA}{
    A collection of symmetric DFAs $\mathcal{A}_1,\ldots,\mathcal{A}_m$ over the common alphabet $\Sigma=\{0,1,\#,\$\}$ with one accepting state, and a nonnegative integer $\ell$ encoded in unary.
}{
    Does there exist a word $w\in\bigcap_{i=1}^m\mathcal{L}(\mathcal{A}_i)$ with $|w|\leq\ell$?
}

\begin{theorem}\label{thm:ShortestInterSDFA}
The problem \textsc{Shortest Inter SDFA} is NP-complete.
\end{theorem}

\begin{proof}
The problem belongs to NP.
Indeed, since $\ell$ is encoded in unary, a word of length at most $\ell$ has polynomial size, and its acceptance by every input automaton can be checked in polynomial time.

We prove NP-hardness by a reduction from \textsc{Positive 1-in-3-SAT}.
Let $\Phi=C_1\wedge\cdots\wedge C_m$ be a $3$-CNF formula over variables $x_1,\ldots,x_n$, where $n\geq 1$ and each clause contains three literals on distinct variables.
We construct one control automaton $\mathcal{A}_c$ and one clause automaton $\mathcal{A}_j$ for every clause $C_j$.
All automata use the alphabet $\Sigma=\{0,1,\#,\$\}$, and we set $\ell=2n$.

Throughout the construction, the notation $p\xleftrightarrow{a}q$ specifies both $\delta(p,a)=q$ and $\delta(q,a)=p$.
After specifying these bidirectional transitions, we add a self-loop for every state-letter pair whose transition is still unspecified.
We verify below that no state receives two different transitions with the same label.

\paragraph{The control automaton.}
The state set of $\mathcal{A}_c$ is $Q_c=\{f\}\cup\bigcup_{i=1}^n\{q_i,u_i^0,u_i^1\}$.
Its initial state is $q_1$, and its unique accepting state is $f$.
For every $i\in[n]$, let $r_i=q_{i+1}$ if $i<n$, and let $r_n=f$.
Define $\beta(0)=\$$ and $\beta(1)=\#$.

For every $i\in[n]$ and $b\in\{0,1\}$, add the transitions
\[
    q_i\xleftrightarrow{b}u_i^b
    \qquad\text{and}\qquad
    u_i^b\xleftrightarrow{\beta(b)}r_i.
\]
At each state, the specified transitions have distinct labels.
Completing the remaining transitions with self-loops therefore yields a symmetric DFA.

To characterize its shortest accepted words, assign level $2i-2$ to $q_i$, level $2i-1$ to $u_i^0$ and $u_i^1$, and level $2n$ to $f$.
Every transition changes the level by at most one.
Consequently, every accepted word has length at least $2n$.
Moreover, an accepted word of length at most $2n$ must increase the level at every step.
Such words are therefore precisely the words
\[
    w=a_1\beta(a_1)a_2\beta(a_2)\cdots a_n\beta(a_n),
    \qquad a_i\in\{0,1\}.
\]
We interpret this word as the assignment $\mu(x_i)=a_i$. The control automaton is illustrated in Figure~\ref{fig:ControlAutomaton}.

\begin{figure}
    \centering
    \begin{tikzpicture}[
        state/.style={
            circle,
            draw,
            minimum size=7mm,
            text width=4mm,
            align=center,
            inner sep=0pt,
            font=\small
        },
        transition/.style={
            {Stealth[length=2mm]}-{Stealth[length=2mm]},
            semithick
        },
        transition label/.style={
            fill=white,
            inner sep=1.5pt,
            font=\small
        }
    ]
        \foreach \i/\b in {1/1,2/0,3/1,4/1,5/0}{
            \node[state,draw=red]
                (q-\i) at ({3*(\i-1)},0) {$q_{\i}$};
    
            \foreach \a in {0,1}{
                \ifnum\a=\b
                    \def\branchcolor{red}
                \else
                    \def\branchcolor{black}
                \fi
                \node[state,draw=\branchcolor]
                    (u-\i-\a)
                    at ({3*(\i-1)+1.5},{1.15*(1-2*\a)})
                    {$u_{\i}^{\a}$};
            }
        }
    
        \node[state,draw=red,text=red]
            (q-6) at (15,0) {$f$};
        \draw[red, -{Stealth[length=2mm]},
            semithick] (q-6) -- ++(0.5,0.5); 
        
        \foreach \i/\b in {1/1,2/0,3/1,4/1,5/0}{
            \pgfmathtruncatemacro{\next}{\i+1}
    
            \foreach \a in {0,1}{
                \ifnum\a=\b
                    \def\branchcolor{red}
                \else
                    \def\branchcolor{black}
                \fi
    
                \draw[transition,draw=\branchcolor]
                    (q-\i) --
                    node[transition label,text=\branchcolor] {$\a$}
                    (u-\i-\a);
    
                \ifnum\a=0
                    \draw[transition,draw=\branchcolor]
                        (u-\i-\a) --
                        node[transition label,text=\branchcolor] {$\$$}
                        (q-\next);
                \else
                    \draw[transition,draw=\branchcolor]
                        (u-\i-\a) --
                        node[transition label,text=\branchcolor] {$\#$}
                        (q-\next);
                \fi
            }
        }
    
    \end{tikzpicture}
    \caption{The control automaton $\mathcal{A}_c$ for five variables. The red states and transitions highlight the accepting computation corresponding to the assignment $(x_1,x_2,x_3,x_4,x_5)=(1,0,1,1,0)$ and the word $w=1\#0\$1\#1\#0\$$. Unspecified self-loops are omitted.}
    \label{fig:ControlAutomaton}
\end{figure}
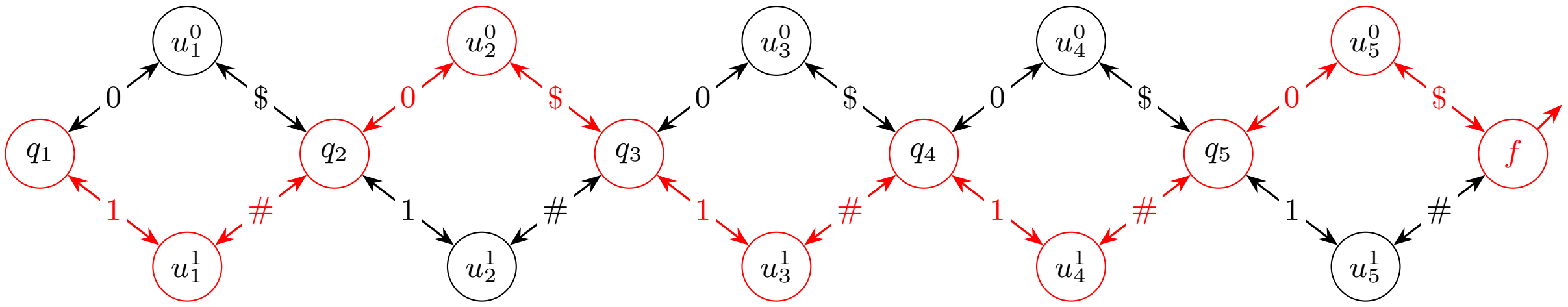

\paragraph{The clause automata.}
Fix a clause $C_j$.
For $i\in[n]$ and $b\in\{0,1\}$, let $\varepsilon_j(i,b)=1$ if assigning $x_i=b$ satisfies a literal of $C_j$, and let $\varepsilon_j(i,b)=0$ otherwise.
Explicitly, $\varepsilon_j(i,1)=1$ if $x_i$ occurs positively in $C_j$, and $\varepsilon_j(i,0)=1$ if $\overline{x_i}$ occurs in $C_j$.

The automaton $\mathcal{A}_j$ has state set $Q_j=Q_c\times\mathbb{Z}_4$, where arithmetic in the second coordinate is performed modulo four.
Its initial state is $(q_1,0)$, and its accepting state is $(f,1)$.
For every $i\in[n]$, $b\in\{0,1\}$, and $c\in\mathbb{Z}_4$, add the transitions
$$
    (q_i,c)\xleftrightarrow{b}(u_i^b,c)
    \qquad\text{and}\qquad
    (u_i^b,c)\xleftrightarrow{\beta(b)}
    (r_i,c+\varepsilon_j(i,b)).
$$
Finally, complete all unspecified transitions with self-loops.

We verify that $\mathcal{A}_j$ is a symmetric DFA.
For fixed $i$ and $b$, the map $c\mapsto c+\varepsilon_j(i,b)$ is a bijection of $\mathbb{Z}_4$.
Thus, the transitions labelled $\beta(b)$ match the states $(u_i^b,c)$ bijectively with the states $(r_i,c)$.
Since $\beta(0)$ and $\beta(1)$ are distinct and neither belongs to $\{0,1\}$, no two specified transitions conflict.
All specified transitions are bidirectional, and the remaining transitions are self-loops, so the automaton is symmetric.

Consider a word $w=a_1\beta(a_1)\cdots a_n\beta(a_n)$ accepted by the control automaton.
An induction on $i$ shows that, after reading the first $i$ blocks, the second coordinate of the state reached in $\mathcal{A}_j$ is $\sum_{p=1}^i\varepsilon_j(p,a_p)$ modulo four.
Consequently, its final state is
$$
    \left(f,\sum_{i=1}^n\varepsilon_j(i,a_i)\bmod 4\right).
$$
Because $C_j$ contains three literals on distinct variables, this sum is exactly the number of literals of $C_j$ satisfied by the assignment $\mu(x_i)=a_i$.
It belongs to $\{0,1,2,3\}$, so reduction modulo four does not change its value.
Therefore, $\mathcal{A}_j$ accepts $w$ if and only if  $C_j$ contains exactly one true variable given by $\mu$.

\paragraph{Correctness of the reduction.}
Suppose first that $\Phi$ admits a satisfying assignment $\mu$ such that each clause contains exactly one true literal.
The word $w=\mu(x_1)\beta(\mu(x_1))\cdots\mu(x_n)\beta(\mu(x_n))$ has length $2n$ and is accepted by $\mathcal{A}_c$.
Since $\mu$ satisfies every clause, the characterization above implies that every $\mathcal{A}_j$ also accepts $w$.
Hence the constructed instance is positive.

Conversely, suppose that a word $w$ of length at most $2n$ is accepted by all the constructed automata.
Since $\mathcal{A}_c$ accepts $w$, it has the form $w=a_1\beta(a_1)\cdots a_n\beta(a_n)$ for some $a_1,\ldots,a_n\in\{0,1\}$.
Define $\mu(x_i)=a_i$ for every $i\in[n]$.
For each clause $C_j$, acceptance by $\mathcal{A}_j$ implies that exactly one literal of $C_j$ is satisfied by $\mu$.
Thus, $\mu$ satisfies $\Phi$.

The control automaton has $3n+1$ states, and each clause automaton has $4(3n+1)$ states.
Since the alphabet has constant size and $\ell=2n$ is encoded in unary, the entire construction has polynomial size and can be performed in polynomial time.
This proves NP-hardness and completes the proof.
\end{proof}

\subsection{Proof of Hardness}

\begin{proof}[Proof of Theorem~\ref{thm:ISReconf-NP-hard}]
The problem belongs to NP because the length bound is encoded in unary.
Indeed, a reconfiguration sequence of the prescribed length has polynomial size, and we can verify in polynomial time that every configuration is independent and that every move is a token jump.

For NP-hardness, we use a restricted family of instances of \textsc{Shortest Inter SDFA}.
We first explain how to obtain the additional properties needed by our reduction.

\paragraph{Restricted automata instances.}
We modify the control template to force the prefix $0\$$ and the suffix $1\#$.
More precisely, add four new states $s,d,e,t$ and the bidirectional transitions $s\xleftrightarrow{0}d\xleftrightarrow{\$}q_1$ and $f\xleftrightarrow{1}e\xleftrightarrow{\#}t$.
The initial and accepting states of the control automaton are now $s$ and $t$, respectively.
Apply the same four-copy construction to this extended template for every clause automaton, without changing the counter on the new transitions.
The initial state of a clause automaton is $(s,0)$, and its unique accepting state is $(t,1)$.
As before, complete all unspecified transitions with self-loops.

Let $L=2n+4$.
Assign levels $0$ and $1$ to $s$ and $d$, increase the original levels by two, and assign levels $L-1$ and $L$ to $e$ and $t$.
In the clause automata, every copy of a state inherits its level.
Every non-loop transition joins states whose levels differ by exactly one.

Thus, the resulting family $\mathcal{A}_1,\ldots,\mathcal{A}_M$, including the control automaton, satisfies the following properties:
\begin{enumerate}
    \item Each automaton $\mathcal{A}_j$ has an initial state $s_j$, a unique accepting state $f_j$, and a level function $\lambda_j:Q_j\rightarrow\{0,\ldots,L\}$ with $\lambda_j(s_j)=0$ and $\lambda_j(f_j)=L$.
    \item Every non-loop transition changes the level by exactly one.
    \item Every common accepted word of length at most $L$ has length exactly $L$ and has the form $$0\$\,a_1\beta(a_1)\cdots a_n\beta(a_n)\,1\#.$$
    \item Such a common accepted word exists if and only if the original \textsc{Positive 1-in-3-SAT} instance is satisfiable.
\end{enumerate}
In particular, every such word starts with $0$, ends with $\#$, and has distinct consecutive letters.
The construction remains polynomial.
We reduce from this restricted family of instances.

\paragraph{Construction of the graph.}
For each automaton $\mathcal{A}_j$, construct a graph $D_j$ as follows.
For every non-loop bidirectional transition $q\xleftrightarrow{a}q'$, introduce two private vertices $u_e,v_e$ and the path $q-u_e-v_e-q'$, where $e$ identifies this labelled transition.
We call $a$ the label of both $u_e$ and $v_e$.
For every state $q$, also introduce a private vertex $p_q$ adjacent only to $q$.
Self-loop transitions do not contribute edges to $D_j$.

Let $H_j=\overline{D_j}$.
The graph $D_j$ is triangle-free, so $\alpha(H_j)\leq 2$.
Moreover, a two-vertex independent set of $H_j$ is precisely an edge of $D_j$.
We call $\{q,p_q\}$ the \emph{waiting configuration} associated with state $q$.

Take the disjoint union of $H_1,\ldots,H_M$, and add a clique $K=\{c_a:a\in\Sigma\}$ of four control vertices.
For every $a\in\Sigma$, make $c_a$ adjacent to every subdivision vertex whose label differs from $a$, in every graph $H_j$.
The control vertices have no neighbors among the state vertices or their private vertices $p_q$.
There are no edges between distinct graphs $H_j$.
Let $G$ be the resulting graph.

Define the initial and target independent sets by
$$
    I_{\mathrm{start}}
    =
    \{c_0\}\cup\bigcup_{j=1}^{M}\{s_j,p_{s_j}\},
    \qquad
    I_{\mathrm{target}}
    =
    \{c_{\#}\}\cup\bigcup_{j=1}^{M}\{f_j,p_{f_j}\}.
$$
Both sets are independent and have cardinality $2M+1$.
Finally, set the reconfiguration budget to $B=4ML+L-1$, encoded in unary.

Deleting $K$ leaves the disjoint union of the graphs $H_j$.
Since each $H_j$ has independence number at most two, every connected component of $G-K$ has independence number at most two.
Consequently, $\amod(G)\leq 4$.

\paragraph{Properties of the construction.}
Every independent set of $G$ contains at most two vertices from each $H_j$ and at most one vertex from $K$.
Therefore, every independent set of cardinality $2M+1$ contains exactly two vertices from each $H_j$ and exactly one vertex from $K$.
In particular, every token-jumping move takes place entirely within one graph $H_j$ or entirely within $K$.
We refer to the unique token in $K$ as the control token.

When the control token occupies $c_a$, all occupied subdivision vertices must have label $a$.
The available vertices of $H_j$ therefore correspond, in $D_j$, to the state vertices, their private neighbors, and the subdivision vertices of the $a$-transitions.
Since $\mathcal{A}_j$ is symmetric and deterministic, its non-loop $a$-transitions form a matching on the state set.
Consequently, the graph induced by these available vertices in $D_j$ is a disjoint union of paths of the form $p_q-q-u_e-v_e-q'-p_{q'}$ and edges $qp_q$.

A token jump between two independent pairs of $H_j$ corresponds to replacing an edge of $D_j$ by another edge sharing an endpoint.
It follows that, while $c_a$ remains occupied, a sequence starting in the waiting configuration of $q$ can reach another waiting configuration only at $\delta_j(q,a)$.
If this state differs from $q$, reaching its waiting configuration requires at least four moves.
Exactly four moves suffice, as witnessed by
$$
    \{q,p_q\}
    \longrightarrow
    \{q,u_e\}
    \longrightarrow
    \{u_e,v_e\}
    \longrightarrow
    \{v_e,q'\}
    \longrightarrow
    \{q',p_{q'}\}.
$$

Furthermore, whenever the control token moves from $c_a$ to $c_b$, where $a\neq b$, no subdivision vertex can be occupied.
Indeed, an occupied subdivision vertex would have to have label $a$ before the move and label $b$ after the move.
Thus, at every control-token move, the two tokens of each $H_j$ form a waiting configuration.

\paragraph{Forward implication.}
Suppose that the automata admit a common accepted word $w=a_1\cdots a_L$ of length at most $L$.
By the properties of the restricted instances, its length is exactly $L$, its first letter is $0$, its last letter is $\#$, and consecutive letters are distinct.

In every automaton, the computation on $w$ increases the level at every step.
Indeed, it starts at level zero, ends at level $L$, and consists of $L$ transitions, each increasing the level by at most one.
In particular, none of these transitions is a self-loop.

Starting from $I_{\mathrm{start}}$, process the letters of $w$ in order.
While the control token occupies $c_{a_i}$, move the two tokens in every $H_j$ along the corresponding transition using the four-move sequence described above.
These moves are valid because the subdivision vertices used all have label $a_i$.
After processing this letter, every automaton is again in a waiting configuration.
If $i<L$, move the control token to $c_{a_{i+1}}$.

After processing all letters, the resulting configuration is $I_{\mathrm{target}}$.
The automaton gadgets require $4ML$ moves in total, and the control token requires $L-1$ moves.
Hence the sequence has length $B$.

\paragraph{Reverse implication.}
Conversely, suppose that there is a reconfiguration sequence from $I_{\mathrm{start}}$ to $I_{\mathrm{target}}$ of length at most $B$.
Let $r$ be the number of control-token moves.
These moves divide the sequence into $r+1$ phases, during each of which the control token remains on one fixed vertex.
A phase may contain no moves.

Every automaton is in a waiting configuration at the beginning and end of each phase.
This follows from the definitions of the initial and target configurations and from the property established above for control-token moves.

During a phase with selected letter $a$, the waiting state of automaton $\mathcal{A}_j$ can only remain unchanged or change from $q$ to $\delta_j(q,a)$.
Its level therefore increases by at most one during that phase.
Since its initial and final levels are zero and $L$, respectively, there must be at least $L$ phases.
Thus, $r\geq L-1$.

For every $j$, the waiting state of $\mathcal{A}_j$ must change during at least $L$ phases, since each such change increases its level by at most one.
Each change requires at least four token jumps within $H_j$.
Consequently, the sequence contains at least $4ML$ moves within the automaton gadgets.
The length bound therefore gives $4ML+r\leq B=4ML+L-1$, and hence $r\leq L-1$.

It follows that $r=L-1$, so the sequence has exactly $L$ phases.
For each automaton, its level must increase by exactly one in every phase.
In particular, no automaton can remain at the same waiting state during a phase.

Let $a_1,\ldots,a_L$ be the selected letters of these phases.
During phase $i$, every automaton changes its waiting state according to its transition labelled $a_i$.
Since the sequence starts at the initial states and ends at the accepting states, the word $a_1\cdots a_L$ is accepted by every automaton.
The restricted instance of \textsc{Shortest Inter SDFA} is therefore positive.

The graph and the unary budget have polynomial size and can be constructed in polynomial time.
This proves NP-hardness on graphs with $\alpha$-modulator number at most $4$.
Together with membership in NP, this completes the proof.
\end{proof}

\section{Problem definitions}\label{app:problems}

For convenience, we collect the formal definitions of the problems considered in this paper.

\problemdef{Clique-Free Vertex Deletion}{
    A graph $G$ and two nonnegative integers $r$ and $\ell$.
}{
    Does there exist a set $W\subseteq V(G)$ with $|W|\leq\ell$ such that $\omega(G-W)\leq r$?
}

\problemdef{Graph Burning}{
    A graph $G$ and a positive integer $k$.
}{
    Do there exist vertices $v_1,\ldots,v_k\in V(G)$ such that
    $V(G)=\bigcup_{i=1}^{k} B_G(v_i,i-1)$?
}
\problemdef{Hamiltonian Cycle}{
    A graph $G$.
}{
    Does $G$ contain a cycle visiting every vertex exactly once?
}

\problemdef{Hamiltonian Path}{
    A graph $G$.
}{
    Does $G$ contain a path visiting every vertex exactly once?
}

\problemdef{Maximum List TM-Embedding}{
    A host graph $G$, a pattern graph $F$, a list assignment $L:V(F)\rightarrow 2^{V(G)}$, and an integer $\ell$.
}{
    Does $G$ contain a list TM-embedding of $F$ of size at least $\ell$?
}

\problemdef{Minimum $r$-Dominating Set}{
An unweighted graph $G$, a positive integer $r$, and a nonnegative integer $k$.
}{
Does there exist an $r$-dominating set $D\subseteq V(G)$ with $|D|\leq k$?
}

\problemdef{Non-Uniform $k$-Center}{
    A graph $G$ and nonnegative integers $r_1,\ldots,r_k$.
}{
    Do there exist vertices $v_1,\ldots,v_k\in V(G)$ such that
    $$
        V(G)=\bigcup_{i=1}^{k} B_G(v_i,r_i)?
    $$
}

\problemdef{Path Cover}{
    A graph $G$ and a nonnegative integer $p$.
}{
    Do there exist at most $p$ pairwise vertex-disjoint paths whose vertex sets partition $V(G)$?
    Paths consisting of a single vertex are allowed, and the paths need not be induced.
}

\paraproblemdef{Red-Blue Dominating Set}{k}{
A graph $G=(R\mathbin{\dot\cup}B,E)$, where both $R$ and $B$ induce cliques, and a nonnegative integer $k$.
}{
Does there exist $D\subseteq R$ with $|D|\leq k$ such that every vertex of $B$ has a neighbor in $D$?
}

\problemdef{Shortest Inter SDFA}{
    A collection of symmetric DFAs $\mathcal{A}_1,\ldots,\mathcal{A}_m$ over the common alphabet $\Sigma=\{0,1,\#,\$\}$ with one accepting state, and a nonnegative integer $\ell$ encoded in unary.
}{
    Does there exist a word $w\in\bigcap_{i=1}^m\mathcal{L}(\mathcal{A}_i)$ with $|w|\leq\ell$?
}

\problemdef{Shortest-ISReconf-TJ}{
    A graph $G$, two independent sets $S,T\subseteq V(G)$ of equal cardinality, and a nonnegative integer $\ell$ encoded in unary.
}{
    Does there exist a sequence of independent sets $I_0,\ldots,I_p$, where $p\leq \ell$, $I_0=S$, $I_p=T$, and each consecutive pair differs by one token-jumping move?
}

\problemdef{Stable-free Exact Vertex Deletion}{A graph $G$ and two nonnegative integers $r$ and $s$}{ Does there exist $W\subseteq V(G)$ such that $|S|=s$ and $\alpha(G[S])\leq r$?}

\problemdef{Stable Vertex $(s,t)$-Cutset}{
    A connected graph $G$, and two distinct vertices $s,t\in V(G)$.
}{
    Does there exist an independent set $S\subseteq V(G)$ such that $s$ and $t$ belong to distinct connected components of $G-S$?
}

\problemdef{Steiner Tree}{
    A graph $G$, a set of terminals $K\subseteq V(G)$, and a nonnegative integer $\ell$.
}{
    Does $G$ contain a tree spanning $K$ with at most $\ell$ edges?
}

\problemdef{2-Subcoloring}{
    A graph $G$.
}{
    Does there exist a coloring $\mu:V(G)\rightarrow\{0,1\}$ such that each color class induces a disjoint union of cliques?
}

\end{document}